\documentclass[floats,floatfix,amssymb,prl,twocolumn,superscriptaddress,nofootinbib,preprintnumbers]{revtex4-1}
\usepackage{subcaption,ragged2e}
\usepackage{float}
\DeclareCaptionJustification{justified}{\justifying}
\usepackage{amssymb,amsmath,verbatim,mathtools,needspace,enumitem,etoolbox,graphicx,microtype,afterpage,bm}
\usepackage{xcolor}
\usepackage{tikz}
\usetikzlibrary{shapes.misc, positioning, arrows.meta}
\usepackage{framed}

\usepackage{hyperref}
\definecolor{linkcolor}{rgb}{0.0, 0.47, 0.75}
\definecolor{citecolor}{rgb}{1.0, 0.5, 0.0}
\hypersetup{
  linkcolor  = linkcolor,
  citecolor  = linkcolor,
  urlcolor   = linkcolor,
  colorlinks = true
}
\usepackage{multirow,pifont,lmodern,tabularx,booktabs}
\usepackage[all]{hypcap}
\usepackage[T1]{fontenc}
\usepackage[utf8]{inputenc}
\usepackage{cleveref}
\usepackage{algpseudocode}

\newfloat{alg}{htbp}{loa}
\newenvironment{algorithm*}[1][htbp]{%
    \begin{figure*}[#1]%
    \addtocounter{figure}{-1}
    \refstepcounter{alg}%
    \captionsetup{
        name=ALG.,
        labelsep=colon
    }%
    \hrule height 0.8pt \kern\medskipamount % TOP LINE
}{%
\kern\medskipamount \hrule height 0.8pt % BOTTOM LINE
\end{figure*}%
}

\allowdisplaybreaks
\begin{document}
\title{What's the speed limit for classical gravitational wave inference?}

\author{James Alvey}
\email{jbga2@cam.ac.uk}
\thanks{ORCID: \href{https://orcid.org/0000-0003-2020-0803}{0000-0003-2020-0803}}
\affiliation{Institute of Astronomy, University of Cambridge, Madingley Road, Cambridge CB3 0HA, United Kingdom}
\affiliation{Kavli Institute for Cosmology Cambridge, Madingley Road, Cambridge CB3 0HA, United Kingdom}

\author{Lawrence Berry}
\affiliation{Institute of Astronomy, University of Cambridge, Madingley Road, Cambridge CB3 0HA, United Kingdom}
\affiliation{Kavli Institute for Cosmology Cambridge, Madingley Road, Cambridge CB3 0HA, United Kingdom}

\author{Chiara Cecchini}
\affiliation{Instituto de Estructura de la Materia (IEM), CSIC, Serrano 121, 28006 Madrid, Spain}

\author{Robin Chan}
\affiliation{Royal Observatory of Belgium, Avenue Circulaire, 3, 1180 Uccle, Belgium}
\affiliation{Department of Physics \& Astronomy, Ghent University, Proeftuinstraat 86, 9000 Ghent, Belgium}

\author{Iman Faisal}
\affiliation{Independent Researcher}

\author{Will Handley}
\affiliation{Institute of Astronomy, University of Cambridge, Madingley Road, Cambridge CB3 0HA, United Kingdom}
\affiliation{Kavli Institute for Cosmology Cambridge, Madingley Road, Cambridge CB3 0HA, United Kingdom}

\author{Toby Lovick}
\affiliation{Institute of Astronomy, University of Cambridge, Madingley Road, Cambridge CB3 0HA, United Kingdom}
\affiliation{Kavli Institute for Cosmology Cambridge, Madingley Road, Cambridge CB3 0HA, United Kingdom}

\author{Harsh Narola}
\affiliation{Institute for Gravitational and Subatomic Physics (GRASP), Utrecht University, Princetonplein 1, 3584 CC Utrecht, The Netherlands}
\affiliation{Nikhef, Science Park 105, 1098 XG Amsterdam, The Netherlands}

\author{Thomas C. K. Ng}
\affiliation{Nikhef, Science Park 105, 1098 XG Amsterdam, The Netherlands}
\affiliation{Institute for Gravitational and Subatomic Physics (GRASP), Utrecht University, Princetonplein 1, 3584 CC Utrecht, The Netherlands}

\author{Mauro Pieroni}
\affiliation{Instituto de Estructura de la Materia (IEM), CSIC, Serrano 121, 28006 Madrid, Spain}

\author{Metha Prathaban}
\affiliation{School of Mathematical Sciences, University of Southampton, Southampton SO17 1BJ, United Kingdom}

\author{Nikhil Sarin}
\affiliation{Institute of Astronomy, University of Cambridge, Madingley Road, Cambridge CB3 0HA, United Kingdom}
\affiliation{Kavli Institute for Cosmology Cambridge, Madingley Road, Cambridge CB3 0HA, United Kingdom}

\author{Farah Wallauer}
\affiliation{Institute of Astronomy, University of Cambridge, Madingley Road, Cambridge CB3 0HA, United Kingdom}
\affiliation{Kavli Institute for Cosmology Cambridge, Madingley Road, Cambridge CB3 0HA, United Kingdom}

\author{Isaac C. F. Wong}
\affiliation{Leuven Gravity Institute, KU Leuven, Celestijnenlaan 200D box 2415, 3001 Leuven, Belgium}
\affiliation{KU Leuven, Department of Electrical Engineering (ESAT), STADIUS Center for Dynamical Systems, Signal Processing and Data Analytics, B-3001 Leuven, Belgium}

\author{Thibeau Wouters}
\affiliation{Institute for Gravitational and Subatomic Physics (GRASP), Utrecht University, Princetonplein 1, 3584 CC Utrecht, The Netherlands}
\affiliation{Nikhef, Science Park 105, 1098 XG Amsterdam, The Netherlands}

\author{David Yallup}
\affiliation{Institute of Astronomy, University of Cambridge, Madingley Road, Cambridge CB3 0HA, United Kingdom}
\affiliation{Kavli Institute for Cosmology Cambridge, Madingley Road, Cambridge CB3 0HA, United Kingdom}

\begin{abstract}
\noindent Parameter estimation and model comparison underpin many of the results in gravitational wave (GW) astronomy. As sensitivity improves, new detectors promise to come online, and catalogues grow, these techniques are pushed to their limits. Classical stochastic sampling methods remain a standard tool for this task, but are commonly thought of as computationally expensive. On the other hand, amortised simulation-based inference methods have set a definitive benchmark of seconds per event. In this work, we show that combining algorithmic development, hardware optimisation, and an adaptive inference pipeline finally brings full fidelity, flexible GW inference with classical sampling back in line with this machine learning frontier.
\end{abstract}

\maketitle

\begin{figure*}[t]
    \centering
    \includegraphics[width=\textwidth]{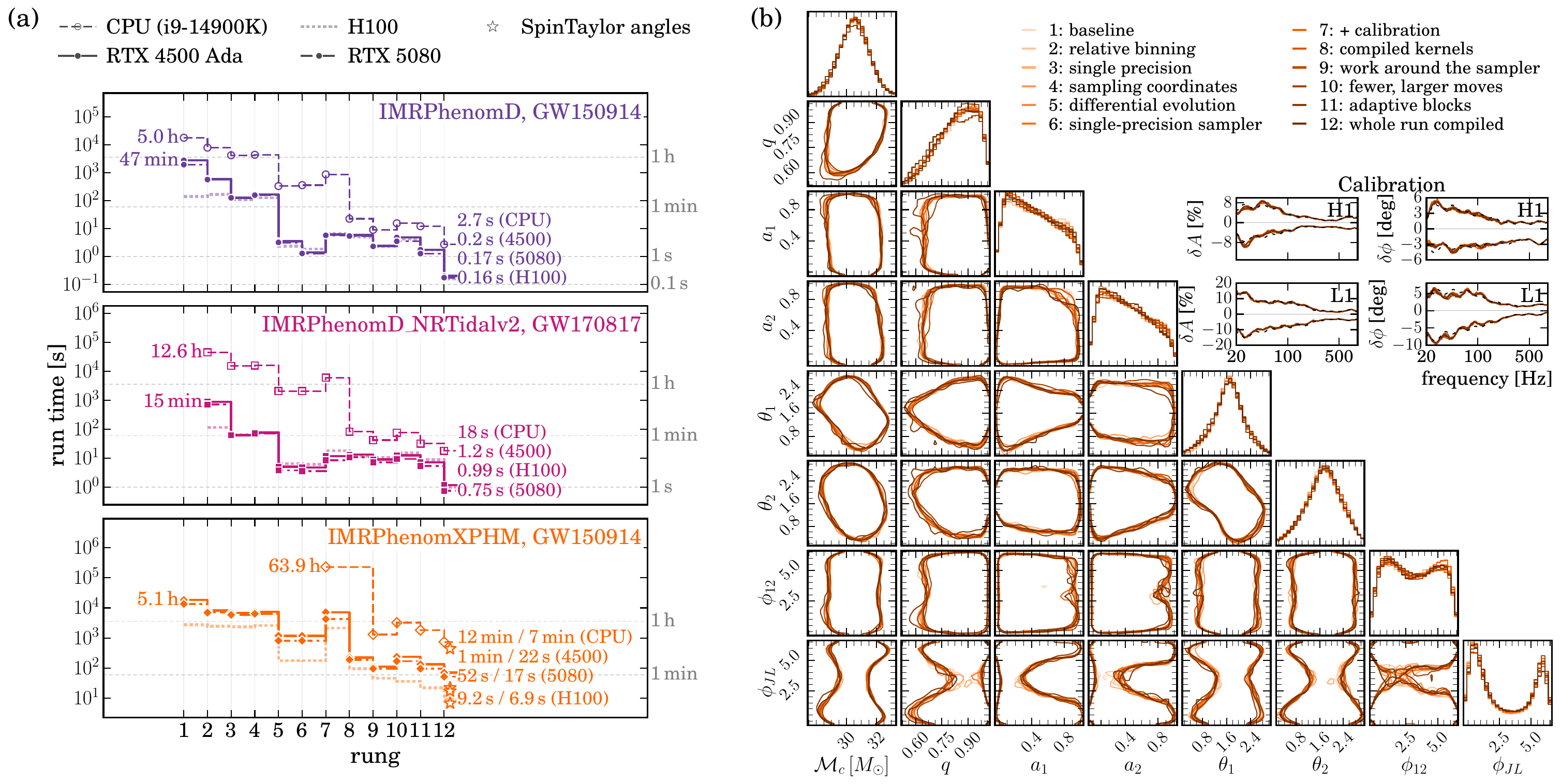}
    \caption{The ``ladder''. (a) The run time of three single-event analyses as each optimisation is switched on, one rung at a time, from an uncompressed, double-precision baseline (rung 1) to the final pipeline (rung 12). From top to bottom, \texttt{IMRPhenomD} on GW150914, \texttt{IMRPhenomD\_NRTidalv2} on GW170817 and \texttt{IMRPhenomXPHM} on GW150914. Solid lines show the run time on a single RTX 4500 Ada, dash-dotted lines on an RTX 5080, dotted lines on an H100, and dashed lines on a desktop CPU (i9-14900K), in each case the median over seeds, from strain to posterior, excluding data loading and compilation. Each line starts at the first rung that was run on that device. In the bottom panel, the open stars show the final pipeline with \texttt{IMRPhenomXPHM-SpinTaylor}, the model used for the catalogue in Fig.~\ref{fig:catalogue}, and the labels give the final times with MSA / \texttt{SpinTaylor} precession. (b) The $90\%$ credible regions and one-dimensional marginal posteriors of the intrinsic parameters (chirp mass, mass ratio, spin magnitudes and tilts, and the two precession angles) for every rung of the \texttt{IMRPhenomXPHM} ladder on GW150914, from light (baseline) to dark (final pipeline). Inset: the $90\%$ region of the amplitude and phase calibration posteriors in H1 and L1 for the rungs that include calibration (7--12), with the prior dashed.}
    \label{fig:ladder}
\end{figure*}

\noindent\emph{Introduction.}--- The ability to carry out parameter estimation and model comparison is a core driver of many results in gravitational wave (GW) astronomy. For example, population studies~\cite{LIGOScientific:2018jsj,LIGOScientific:2026ctl}, tests of general relativity~\cite{LIGOScientific:2016lio,LIGOScientific:2026oim} and measurements of the expansion rate of the Universe~\cite{LIGOScientific:2017adf,LIGOScientific:2026uyd} are all built from the per-event posterior distributions over the source parameters of each detected compact binary. The number of such events is now growing rapidly. Indeed, the first part of the fourth LIGO-Virgo-KAGRA observing run (O4a) alone more than doubled the size of the catalogue~\cite{LIGOScientific:2025slb}. With the second part (O4b), the cumulative catalogue reached 390 candidates~\cite{LIGOScientific:2026wfs}, and with the third and final part (O4c), it now contains 490~\cite{Authors:2026fov}. Looking forward, the planned and proposed upgrades of the current network~\cite{KAGRA:2013rdx,Kiendrebeogo:2023hzf,LIGO:2026gzb} and next generation observatories, such as the Einstein Telescope~\cite{ET:2025xjr} and Cosmic Explorer~\cite{Reitze:2019iox,Evans:2021gyd}, will increase the event rates by orders of magnitude, while keeping signals in band for much longer. To deliver results at scale, we must optimise established classical and machine learning-based inference algorithms or develop new, innovative strategies.

One of the standard strategies for this task is to use classical stochastic sampling methods. For example, nested sampling~\cite{Skilling:2004pqw,Skilling:2006gxv} and Markov chain Monte Carlo (MCMC)~\cite{Ashton:2022grj}, as implemented in, e.g., \texttt{LALInference}~\cite{Veitch:2014wba}, \texttt{PyCBC Inference}~\cite{Biwer:2018osg}, \texttt{RIFT}~\cite{Lange:2018pyp} and \texttt{bilby}~\cite{Ashton:2018jfp,Romero-Shaw:2020owr,Smith:2019ucc} with \texttt{dynesty}~\cite{Speagle:2019ivv}, \texttt{nessai}~\cite{Williams:2021qyt,Williams:2023ppp}, \texttt{bilby-mcmc}~\cite{Ashton:2021anp}, or \texttt{pocoMC}~\cite{Karamanis:2022ksp,Karamanis:2022alw} have been used to analyse the full range of observed events to date~\cite{LIGOScientific:2018mvr,LIGOScientific:2020ibl,KAGRA:2021vkt,LIGOScientific:2025slb,LIGOScientific:2026wfs}. Whilst these methods have delivered robust inference results, there is a common lore that has developed that classical sampling in GWs is computationally expensive. For instance, even with the reduced order quadrature (ROQ) bases used for low-latency analyses in O4, full parameter estimation of a binary neutron star (BNS) signal still takes hours, and a precessing binary black hole (BBH) analysis takes around $200$ minutes~\cite{Morisaki:2023kuq}. Likelihood compression in its various forms, ROQ~\cite{Canizares:2014fya,Smith:2016qas,Morisaki:2023kuq}, relative binning or heterodyning~\cite{Cornish:2010kf,Zackay:2018qdy,Cornish:2021lje,Leslie:2021ssu,Krishna:2023bug,Narola:2023men} and multibanding~\cite{Vinciguerra:2017ngf,Morisaki:2021ngj} have all been crucial innovations in cutting the cost of these analyses, alongside fast marginalisation over, or factorisation of, parts of the parameter space~\cite{Islam:2022afg,Roulet:2024hwz,Nitz:2024nhj,Mushkin:2025yks}, and meshfree approximations of the likelihood~\cite{Pathak:2022iar,Pathak:2023ixb,Sharma:2025uva}. As we discuss later, though, reducing the cost of a single likelihood is only one source of optimisation for these algorithms.

Another strategy is to use machine learning-based inference, and in particular amortised simulation-based inference (SBI)~\cite{Cranmer:2019eaq,sbireview}, which has been applied to GW inference in many forms~\cite{Gabbard:2019rde,Bhardwaj:2023xph,Chatterjee:2024pbj,Roulet:2026mzz}. A prominent example is the \texttt{DINGO} framework~\cite{Green:2020hst,Green:2020dnx,Dax:2021tsq,Dax:2021myb,Dax:2022pxd,Wildberger:2022agw,Dax:2024mcn,Kofler:2025dux}, which was used to analyse candidates in GWTC-5.0~\cite{LIGOScientific:2026ifv,LIGOScientific:2026wfs}. In this case, once a neural posterior estimator has been trained, the method can be used to analyse a BBH in around $20$ seconds~\cite{Dax:2021tsq}, and its extension to BNS signals performs complete inference in around one second on a single GPU~\cite{Dax:2024mcn}. These represent the current state-of-the-art in terms of run time, and therefore set a clear benchmark for any other inference methodology. Beyond speed, SBI also allows inference when the likelihood is intractable (where it offers essentially the only approach) or poorly modelled, for example in the presence of non-Gaussian noise and glitches~\cite{Legin:2024gid,Emma:2026urt}. Of course, this speed comes at a cost that is paid upfront, since training a single network takes around $10$ days on an A100 GPU~\cite{Dax:2021tsq}. A trained network is also tied to specific analysis choices such as the waveform model or the noise modelling assumptions. It should be noted, however, that recent work has gone a long way towards making a single network flexible to the latter~\cite{Wildberger:2022agw,Kofler:2025dux}. In addition to the raw network output, an importance sampling step is typically used to correct the network output~\cite{Dax:2022pxd} or apply, e.g., calibration corrections~\cite{Payne:2020myg}. The core question raised in the present work is: can we approach this state-of-the-art performance using classical algorithms?

From one perspective, this seems like a formidable task. Indeed, even with recent advances in the development of native GPU algorithms~\cite{Wysocki:2019grj,Talbot:2019okv,Edwards:2023sak,Chan:2026tlx,Wong:2023lgb,Wouters:2024oxj,Prathaban:2025qgg,Lin:2026igb,Yallup:2026wnr,Purrer:2026wgp,Mascioli:2026uzi,Ng:2026msf}, or new innovations in the core sampling techniques~\cite{Prathaban:2024rmu,Williams:2025szm,Prathaban:2026kft,Demasi:2026ltw,Yallup2026swig,Yallup:2026nqc}, state-of-the-art runtimes still land two to three orders of magnitude too slow. We demonstrate that we can: a) bridge this gap, bringing classical sampling down to $\mathcal{O}(\mathrm{sec})$ runtimes; b) do so with a small set of repeatable development principles, centred on fast iteration, hardware optimisation and what we term ``adaptive inference''; and c) deliver robust inference at catalogue scale, including precession, higher modes, neutron stars and detector calibration uncertainty.

\begin{figure*}[t]
    \centering
    \includegraphics[width=\textwidth]{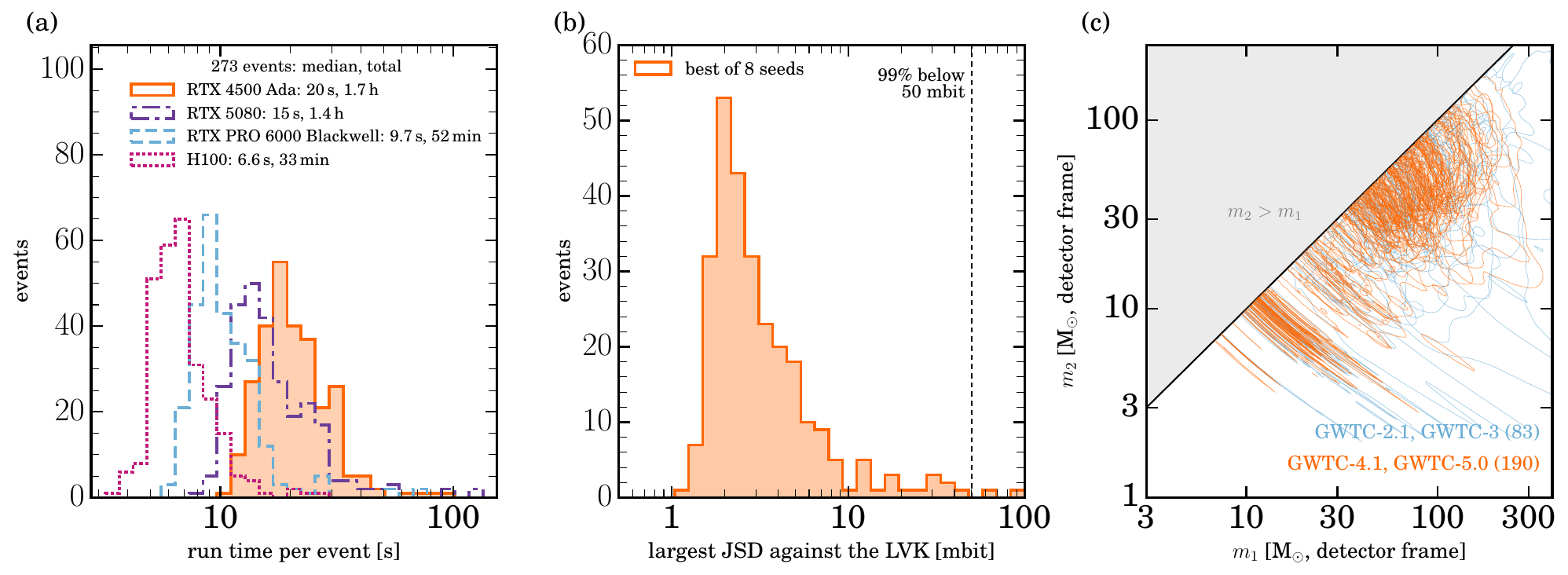}
    \caption{The catalogue: \texttt{IMRPhenomXPHM-SpinTaylor} analyses of all $273$ confident BBH events from GWTC-2.1 to GWTC-5.0. (a) The run time per event, from strain to posterior, on each of four GPUs, for the same first-pass runs (one seed at the default settings), with the median and total for each. (b) The largest Jensen--Shannon divergence (JSD) over the headline parameters between our posterior and the LVK release, reweighted to our prior, for the best of $8$ seeds of each event on the RTX 4500 Ada. The dashed line marks $50$\,mbit, below which $99\%$ of events lie. (c) The $90\%$ credible region of every event in the detector-frame component masses, coloured by catalogue, with the number of events in brackets.}
    \label{fig:catalogue}
\end{figure*}

\emph{Optimisation tensions in sampler design.}--- At the highest level of abstraction, a stochastic sampler is a loop of guided likelihood evaluations: at each step it decides where to look next in parameter space, and then evaluates the likelihood there. The total run time can then be written as $T = N_\mathcal{L}/R$, where $N_\mathcal{L}$ is the total number of likelihood evaluations, and $R$ is the effective rate at which they are carried out, accounting for parallelism, batching, and everything that the sampler does in between. Any optimisation can then be seen as targeting one, or both, of these factors. The number of evaluations is set by the meta-algorithm (and its implementation), the parameterisation of the problem~\cite{Roulet:2022kot}, and the sampler settings, such as the number of live points. On given hardware, the rate is limited in two ways. Firstly, the likelihood may batch poorly, such that evaluating many points at once gives lower throughput than the hardware could provide, even if a single call is fast. Previous GPU nested sampling analyses of GW data ran into exactly this limit, with the likelihood saturating the parallel throughput of the GPU, and identified rewriting it to be more parallelism-friendly as the most efficient, but challenging, solution~\cite{Prathaban:2025qgg}. Secondly, there is the overhead of choosing new points, which on a GPU includes launching each step of the sampler, moving data between steps, and waiting on any part of the loop that runs sequentially. Importantly, these two limits are coupled. As described by Amdahl's law~\cite{Amdahl:1967validity}, the speed-up from accelerating one part of a computation is bounded by the time spent in the rest, such that making the likelihood a hundred times faster immediately brings the overhead of the sampler into focus, even if it was previously negligible, and the same holds in reverse. As a result, reaching the highest performance often required us to re-implement standard tools so that every component fits this optimised loop, rather than simply speeding up the slowest one.

\begin{figure*}[t]
    \centering
    \includegraphics[width=\textwidth]{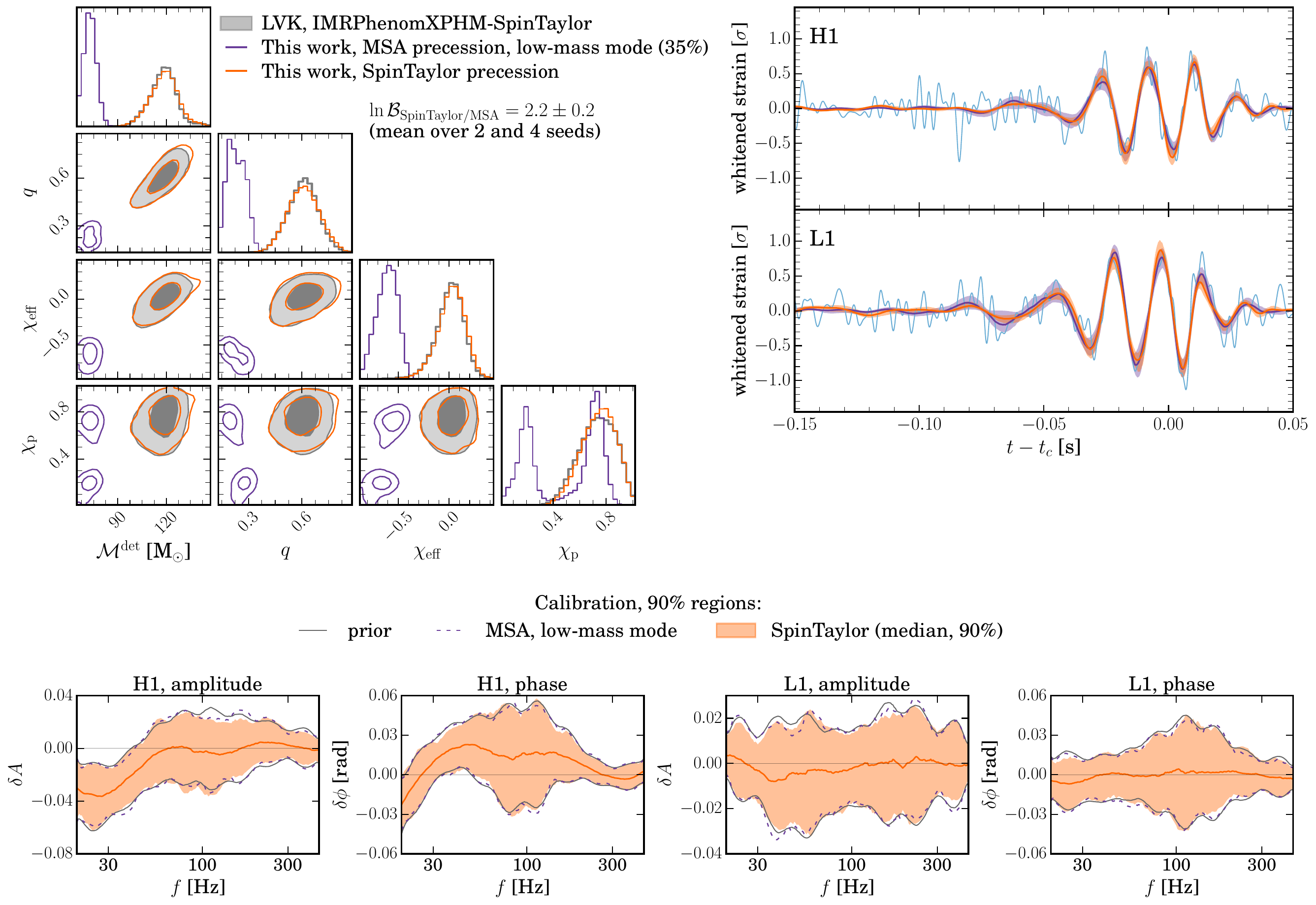}
    \caption{GW231123, one of the most extreme events in the catalogue. \emph{Top left:} the posteriors of the detector-frame chirp mass, the mass ratio, and the effective and precession spins, from the LVK's \texttt{IMRPhenomXPHM-SpinTaylor} analysis reweighted to our prior (grey), and from our analyses with the \texttt{SpinTaylor} (orange) and MSA (purple) treatments of precession. For clarity, the MSA posterior is shown by its low-mass mode alone, which carries $35\%$ of its weight. The log Bayes factor between the two analyses is averaged over the seeds of each. \emph{Top right:} the whitened H1 and L1 data, band-passed to $20$--$300$\,Hz, with the median and $90\%$ region of the whitened signal from $200$ posterior draws of each analysis. \emph{Bottom:} the $90\%$ regions of the amplitude and phase calibration corrections in each detector, for the prior and for the posteriors recovered after each run.}
    \label{fig:gw231123}
\end{figure*}

\emph{How to find a factor of a thousand.}--- The optimisations that deliver this factor follow from a small number of development principles, which are not specific to our implementation, and which we expect to transfer to other inference problems. Before describing them, it is helpful to outline the final pipeline, which is shown in full for GW150914 in Fig.~\ref{fig:pipeline}. Starting from the strain, noise spectra and calibration model of the LVK analysis, a quick reference fit first matches the data against a coarse \texttt{IMRPhenomD} template bank. Since the event and its data segment are taken from the LVK analysis, this is not a search in the detection sense, but simply locates the signal in time and chirp mass. The best template then seeds a short, three-stage aligned-spin \texttt{IMRPhenomD}~\cite{Husa:2015iqa,Khan:2015jqa} analysis, which provides the reference waveform for relative binning. Only then is the expensive precessing model, \texttt{IMRPhenomXPHM}~\cite{Pratten:2020fqn,Garcia-Quiros:2020qpx,Pratten:2020ceb}, switched on for two further stages of nested sampling using generalised latent slice sampling (GLSS) moves~\cite{tamogashev2026generalised}, after which the samples are reweighted to the exact likelihood. For GW150914, these steps take $3$\,ms, $0.37$\,s and $22$\,s respectively, such that almost all of the time is spent where the full model is actually needed.

The first principle, which this structure reflects, is what we term ``adaptive inference''~\cite{Sarin:2026ytb}: each step of the analysis should only do the work that its current decision needs. For example, a final posterior requires the full model at full accuracy, but most of the intermediate steps along the way are answering much coarser questions, such as where the signal is, or whether a proposed point beats the current likelihood threshold. In GW inference, a natural example is the reference waveform needed for relative binning~\cite{Cornish:2010kf,Zackay:2018qdy,Leslie:2021ssu,Narola:2023men}, which in our pipeline is found from the data by the reference fit and the aligned-spin stages, rather than taken from an external analysis. Between stages, the reference waveform is refit to the best live points, such that each stage of sampling starts from a better approximation than the last. The same idea applies to numerical precision. The reference fit only needs to rank templates, and running it in single precision makes it around $20$ times faster while leaving the posteriors identical, whereas the reference waveform, the refits and the final reweighting are kept in double precision. Importantly, adaptive inference targets both factors in $T = N_\mathcal{L}/R$: cheap stages reduce the number of expensive likelihood calls, and cheap arithmetic raises the rate of the remaining ones.

The second principle is to reuse what has not changed. Each quantity in an analysis has a natural lifetime, and should be computed once per lifetime, rather than once per likelihood call. Relative binning is again an example of this: the summary data, which carry all the information from the strain and noise spectra, are built once per reference waveform and then reused for every likelihood call until the next refit. The same logic can be applied to the waveform itself. Within a run, the frequency grid is fixed, while the masses and spins change at every call. In our \texttt{IMRPhenomD} kernels, we therefore store the powers and logarithms of each bin-edge frequency in advance, and fold the mass dependence into the coefficients of the phase and amplitude, which removes most of the transcendental function calls from the waveform. The same logic underlies the Slice-within-Gibbs kernels of previous work~\cite{Yallup2026swig,Yallup:2026nqc}, which exploit the split between slow intrinsic and fast extrinsic parameters, since a move in, e.g., the sky position or the distance does not require the waveform to be recomputed. At the other end of the scale, delivering catalogue-scale analyses requires design decisions such as building compilable programs that are flexible enough for every event. These sound like trivial details; however, at this latency, they become severe bottlenecks. For instance, in early development of our pipeline, compilation actually accounted for $77\%$ of the GPU hours. Paying this cost once per catalogue rather than once per event is the difference between a catalogue that takes hours and one that takes a day. More generally, when running a catalogue, handling the different data shapes of each event, such as the detectors, the segment length and the frequency band, without recompiling is a non-trivial problem in its own right. 

The third principle is to optimise to the shape of the problem, which is set by both the inference task and the hardware it runs on. A fixed amount of work can be arranged to be wide, with many independent evaluations at once, or tall, with a long chain of dependent steps, and which arrangement is fastest depends on both. Slice sampling~\cite{Neal2003_slice} is a clear example. Each slice move is a short sequence of likelihood calls whose length is not known in advance, which suits a CPU, but leaves a GPU waiting on every step --- a general difficulty for the control flow of MCMC on accelerators~\cite{Dance:2025efficiently}. Instead, the stepping-out positions can be evaluated in a single batched call, and the shrinkage steps can be evaluated speculatively, such that several candidates are computed at once, and the first accepted one is kept. This produces identical points to the sequential algorithm, but is $3.4$ times faster for \texttt{IMRPhenomD}. This counterintuitive idea is the same as pre-fetching in parallel MCMC~\cite{Brockwell:2006parallel} and speculative decoding in large language models~\cite{Leviathan:2022fast}: there is more total work, but less waiting. The adaptive spin evolution of \texttt{IMRPhenomXPHM-SpinTaylor} is another example: every source takes a different number of steps, which suits a thread per source rather than a batched array program, as for large ensembles of small ordinary differential equations more generally~\cite{Berry:2026dzf}. The same is true at the hardware level. On a consumer-grade RTX 4500 Ada, double-precision arithmetic runs at $1/64$ of the single-precision rate, whereas a data-centre H100 loses only a factor of two. As a result, our double-precision \texttt{IMRPhenomD} baseline runs $20$ times faster on the H100, but once the sampling moves into single-precision kernels, the much cheaper card comes within $25\%$ of it for both aligned-spin models (see Fig.~\ref{fig:ladder} and Appendix~\ref{app:batch}). The transferable point is that the implementation should follow the actual workload, rather than a fixed notion of which hardware or algorithm is fastest.

The fourth principle has a culinary analogue in ``mise en place'' -- or everything in its place. Data should be kept where they are used, common inputs should be shared as a single copy, and intermediate values should be produced where they are consumed. In GW inference, the key observation is that the quantity of interest is the likelihood, not the waveform. A waveform computed on its own is written out to memory at every frequency, only to be read straight back and reduced to a single number. Computing the prior, the waveform, the heterodyne and the likelihood in a single call to the GPU, such that each frequency bin is consumed as soon as it is produced, reduced the time per sampling stage of our \texttt{IMRPhenomXPHM} analysis by a factor of seven on the RTX 4500 Ada. This is precisely the rewrite anticipated in Ref.~\cite{Prathaban:2025qgg}, and a similar fusion of the waveform and the likelihood within a single GPU kernel was used for massive black hole binaries in the LISA global fit of Ref.~\cite{Katz:2024oqg}. The same applies to everything around the likelihood. When we profiled the refit of the reference waveform, only around $5$\,ms of its roughly one second was arithmetic, and the rest was spent sending operations to the GPU one at a time. Compiling the refit into a few programs that stay on the device brought the full \texttt{IMRPhenomD} analysis at that stage of the ladder from $3.1$\,s to $0.67$\,s. In our fastest kernels, this is taken to its conclusion, with each walker's entire chain of moves staying resident on a single multiprocessor of the GPU, rather than returning to memory after every step.

The final principle is simply to experiment. The best configuration is rarely obvious in advance, and many of the choices that matter most, such as the number of live points, the number of points deleted per iteration, or the length of each chain, interact in ways that are hard to predict. Therefore, we treat the sampler settings as something to be searched, rather than fixed. For \texttt{IMRPhenomD}, for example, we ran a grid of $24$ settings with $8$ seeds each, and selected the cheapest setting whose posterior and evidence agreed with the reference analysis to within its seed scatter. Crucially, every experiment has to measure both factors in $T = N_\mathcal{L}/R$, as well as the accuracy. A good example is the arrival time. Marginalising over it, as is common in \texttt{bilby} analyses~\cite{Romero-Shaw:2020owr}, reduced the number of sampler iterations in our pipeline by $21\%$, but made each likelihood call more expensive, such that the full analysis at that stage took $1.2$\,s instead of $0.73$\,s. Sampling in coordinates that decorrelate the arrival time from the other parameters~\cite{Roulet:2022kot} was the faster option. Equally, a change that gives no speed-up in isolation is not necessarily a bad idea, since the bottleneck may simply sit elsewhere, and the same change can pay off once a different part of the pipeline has been made cheap. As such, each of the optimisations that we describe next was switched on one at a time, and only kept once both the speed and the accuracy of the inference had been measured against a reference analysis.

The result of applying these principles is shown in Fig.~\ref{fig:ladder}, which we refer to as the ``ladder''. We consider three single-event analyses, \texttt{IMRPhenomD} on GW150914~\cite{LIGOScientific:2016aoc,LIGOScientific:2016vlm}, \texttt{IMRPhenomD\_NRTidalv2}~\cite{Dietrich:2019kaq} on GW170817~\cite{LIGOScientific:2017vwq} and \texttt{IMRPhenomXPHM} on GW150914, each starting from an uncompressed, double-precision analysis with a standard GPU nested sampler~\cite{jax2018github,cabezas2024blackjax,Yallup:2025sty}, and adding one change per rung. On a single RTX 4500 Ada, the \texttt{IMRPhenomD} analysis goes from $47$ minutes to $0.2$\,s, the BNS analysis from $15$ minutes to $1.2$\,s, and the precessing analysis from $5.1$ hours to $70$\,s, or $22$\,s with the \texttt{SpinTaylor} treatment of precession that we use for the catalogue, all measured from strain to posterior. No single change is responsible for this. For \texttt{IMRPhenomD}, relative binning and single precision each give a factor of around five, the differential evolution nested sampler~\cite{Storn:1997uea,DE2,PH:nestde} with searched settings a further factor of around $50$. The remaining rungs, which move the sampler, the refits and finally the whole run into compiled GPU programs, provide the rest, with each step applying one or more of the principles above. Some steps, such as changing the sampling coordinates~\cite{Roulet:2022kot}, give no speed-up on their own, or even a small slow-down, but make the sampling problem fundamentally easier for everything that follows. For example, a change of the masses shifts the waveform in time, such that the arrival time and the chirp mass are strongly correlated; sampling instead a ``linear-free'' arrival time, from which this shift is removed (Appendix~\ref{app:setup}), turns this narrow ridge into a nearly uncorrelated posterior, along which the differential evolution moves of the next rung can propose efficiently. Equally, including the calibration uncertainty (rung 7) costs time, which the later rungs recover. For \texttt{IMRPhenomXPHM}, once the sampler is efficient, the waveform dominates the cost, and the largest single step is instead the move to compiled kernels that fuse the waveform with the likelihood (rung 8), a factor of $30$. Importantly, the gains are mostly algorithmic. The same pipelines, fully optimised for a $16$-thread desktop CPU, take $2.7$\,s, $18$\,s and $7$ minutes (\texttt{SpinTaylor}) respectively, such that the CPU at the top of the ladder (rung 12) is faster than the GPU at its start in every case. Equally, the hardware matters. For the BNS analysis, the consumer-grade RTX 5080 ends faster than a data-centre H100, and the RTX 4500 Ada within $20\%$ of it ($0.75$\,s and $1.2$\,s, against $0.99$\,s), whereas the precessing analysis remains around three times faster on the H100 ($6.9$\,s against $22$\,s for \texttt{SpinTaylor}). The final rung on each of the devices we tested is given in Table~\ref{tab:hardware}.

Crucially, this speed does not come at the cost of accuracy. Every rung of every ladder is checked against the uncompressed analysis at its start, using the Kolmogorov--Smirnov distance between the one-dimensional marginal posteriors, and the difference in evidence relative to its seed-to-seed scatter. As shown in panel (b) of Fig.~\ref{fig:ladder} for \texttt{IMRPhenomXPHM}, the posteriors of all rungs are extremely consistent. Indeed, the whole point of this work is to implement optimised versions of algorithms, rather than achieve speed-ups via methodological simplification. In addition, the final pipelines pass injection tests~\cite{cook2006validation,Talts:2018zdk} with $100$ injections each, including the calibration uncertainty of each detector, with Fisher-combined $p$-values of $0.74$, $0.80$ and $0.61$ for \texttt{IMRPhenomD}, \texttt{IMRPhenomD\_NRTidalv2} and \texttt{IMRPhenomXPHM-SpinTaylor} (see Appendix~\ref{app:pp}).

All of these analyses, from rung 7 on, also include the uncertainty in the detector calibration~\cite{Vitale:2011wu,Sun:2020wke,Payne:2020myg}. Standard analyses sample the amplitude and phase corrections at $10$ spline nodes per detector, adding up to $60$ parameters to the sampling problem for a three-detector network. Instead, we marginalise over them analytically in every likelihood call, by folding the median correction into the data and noise spectra exactly, and expanding the likelihood to second order in the remaining fluctuations, which can then be integrated in closed form (see Appendix~\ref{app:calibration}, and Refs.~\cite{Essick:2022vzl,Dzingeleski:2026emj} for related analytic treatments). This agrees with a Monte Carlo marginalisation over the same calibration model to around $0.01$ in $\ln\mathcal{L}$, removes the calibration parameters from the sampler entirely, and still allows the calibration posterior to be recovered after the run (see Fig.~\ref{fig:gw231123}).

\emph{Large scale catalogue analysis.}--- The real test of these principles is a full catalogue (see also Ref.~\cite{Ng:2026msf}). We analyse all $273$ confident BBH events with published LVK parameter estimation, from GWTC-2.1 to GWTC-5.0~\cite{LIGOScientific:2021usb,KAGRA:2021vkt,LIGOScientific:2025slb,LIGOScientific:2026wfs}, in the public strain data~\cite{LIGOScientific:2019lzm,KAGRA:2023pio,LIGOScientific:2025snk,LIGOScientific:2026jgl} of the Advanced LIGO~\cite{LIGOScientific:2014pky,Capote:2024rmo} and Advanced Virgo~\cite{VIRGO:2014yos,VIRGO:2026okv} detectors, using the precessing, higher-mode \texttt{IMRPhenomXPHM-SpinTaylor} model~\cite{Pratten:2020ceb,Colleoni:2024knd}, which evolves the spins numerically, and which was used in the LVK's own O4 analyses. For each event, we use the LVK's own prior and follow the settings of its analysis~\cite{LIGOScientific:2025zdk,LIGOScientific:2026ifv}, including the detectors, the frequency band, the noise spectra and the calibration prior (see Appendix~\ref{app:setup}). On a single RTX 4500 Ada, the median time per event is $20$\,s, with $90\%$ of events finishing within $34$\,s. The whole catalogue takes $2.6$ hours, including the $14$ events whose analysis was escalated to more conservative settings after two seeds disagreed (see Fig.~\ref{fig:catalogue} and Appendix~\ref{app:catalogue}). The same runs, at the default settings, take a median of $15$\,s on a consumer-grade RTX 5080, $9.7$\,s on an RTX PRO 6000 Blackwell and $6.6$\,s on an H100, which analyses the whole catalogue in $33$ minutes. Even without a GPU, the catalogue is within reach: the final pipeline on a $16$-thread desktop CPU is around $20$ times slower than on the RTX 4500 Ada for GW150914 (Fig.~\ref{fig:ladder}), such that the whole catalogue would take around two days, or a few minutes per event.

Across the catalogue, our posteriors agree closely with the published results. Compared with the LVK release, reweighted to our prior~\cite{Thrane:2018qnx,Payne:2019wmy}, the median over events of the largest Jensen--Shannon divergence among eight headline parameters is $4$\,mbit, and only $5$ of the $273$ events exceed $50$\,mbit. Since every event was run with eight seeds, we can also take the closest of them, for which the median falls to $3$\,mbit and only $2$ events exceed $50$\,mbit (Fig.~\ref{fig:catalogue}).

The speed also changes what can be asked of a catalogue. When a full precessing analysis costs tens of seconds, every event can be analysed with every available waveform model and analysis setting, such that studies of systematics, which have so far been restricted to a handful of exceptional events, can be carried out across the full catalogue. Fig.~\ref{fig:gw231123} illustrates this for GW231123~\cite{LIGOScientific:2025rsn}, for which the LVK found large differences in the inferred parameters between waveform models. Repeating our analysis with the MSA treatment of precession~\cite{Chatziioannou:2017tdw}, rather than \texttt{SpinTaylor}, gives a posterior with a separate low-mass mode, far from the LVK result, whereas our \texttt{SpinTaylor} analysis reproduces the LVK posterior closely. The evidence favours \texttt{SpinTaylor}, with $\ln\mathcal{B} = 2.2 \pm 0.2$, averaged over seeds. Crucially, this comparison is not specific to GW231123: at this cost, it can be repeated for every event in the catalogue, and for every waveform model, as a matter of routine.

\emph{Outlook and conclusions.}--- In this work, we have shown that classical stochastic sampling can deliver full-fidelity GW inference, including precession, higher modes and calibration uncertainty, in seconds to tens of seconds per event, without any upfront training. However, we want to stress that the most interesting consequence of this speed is not necessarily that current analyses can be delivered faster, but that it opens up analyses that were previously out of reach. When a full precessing analysis costs half a minute, an entire catalogue can be reanalysed with every available waveform model~\cite{Fernando:2024zcd,Xu:2025ajj,Williams:2025aar}, every event can be run with several seeds to obtain honest error bars on the evidence~\cite{Higson_Errors,Fowlie:2020mzs,Klinger:2022yzm}, and injection campaigns with thousands of signals become routine. Questions that were previously only asked of a handful of exceptional events, such as the waveform systematics of GW231123~\cite{LIGOScientific:2025rsn} (see Fig.~\ref{fig:gw231123}), can now be asked of every event, and new analysis choices can be explored in minutes, rather than over weeks of compute. Equally, parametrised tests of general relativity~\cite{Agathos:2013upa,Mehta:2022pcn,LIGOScientific:2026oim} and joint analyses of candidate strongly lensed pairs~\cite{Haris:2018vmn,Janquart:2021qov,Ezquiaga:2023xfe,LIGOScientific:2023bwz}, which are currently restricted to selected events, can be extended to the whole catalogue. Looking further ahead, the long signals and high event rates of next-generation detectors~\cite{ET:2025xjr,Evans:2021gyd}, including overlapping signals~\cite{Janquart:2022fzz,Alvey:2023naa}, will turn this kind of throughput from a convenience into a necessity~\cite{Hu:2024mvn,Baker:2025taj,Sengupta:2026hif,Guttman:2026fpc,OShaughnessy:2026kkf}.

These gains did not come from a single algorithmic breakthrough. Instead, they came from reformulating each part of the analysis and reimplementing it for the specific hardware that it runs on, following the principles that we have laid out. Crucially, this was made much easier by building on extremely strong validation tools. Mature reference codes such as \texttt{LALSuite}~\cite{Collaboration:2018ligo}, \texttt{bilby}~\cite{Ashton:2018jfp,Romero-Shaw:2020owr}, \texttt{dynesty}~\cite{Speagle:2019ivv} and \texttt{jim}~\cite{Wong:2023lgb,Wouters:2024oxj} with \texttt{ripple}~\cite{Edwards:2023sak,Chan:2026tlx}, the public data and posterior releases of the LVK~\cite{LIGOScientific:2019lzm,KAGRA:2023pio,LIGOScientific:2025snk,LIGOScientific:2026jgl,LIGOScientific:2021usb,KAGRA:2021vkt,LIGOScientific:2025slb,LIGOScientific:2026wfs}, and standard injection tests meant that every optimisation could be checked against a trusted answer as soon as it was made, which is what allowed us to iterate both quickly and aggressively. Equally, once sampling is no longer a bottleneck, the limiting factors move elsewhere, namely to waveform systematics and to the modelling of the noise, including glitches that must be modelled and subtracted~\cite{Cornish:2014kda,Davis:2022ird}. Developing more accurate forward models~\cite{Purrer:2019jcp,Hamilton:2025xru,Purrer:2026wgp} and characterising the detectors~\cite{LIGO:2021ppb,Virgo:2022ysc,LIGO:2024kkz} will therefore remain core drivers of GW science, and fast inference makes it much cheaper to quantify their impact.

Finally, and more speculatively, we note that the likelihoods that we arrive at are small, fixed and fused programs, and that a consumer-grade GPU already performs comparably to data-centre hardware once the implementation is tailored to it. This suggests that custom hardware, designed around the structure of the GW likelihood, could be a very promising direction, as is already being explored for low-latency detection~\cite{Que:2021cqo,Martins:2024rsj}. Equally, once the sampling problem is this well conditioned, simpler meta-algorithms may become faster still. For example, sequential Monte Carlo~\cite{Williams:2025szm,Demasi:2026ltw} with a fixed temperature schedule, calibrated once on pilot runs across the catalogue, would be a natural next step. Wherever the speed limit for classical GW inference eventually lies, our results suggest that we are probably not there yet.

\medskip\noindent\emph{Code availability and development.}--- The analyses in this work were carried out with \texttt{gwsl}, which is available at \url{https://github.com/speed-limits/gw-speed-limit}. This code would not exist without the libraries that the GW community has built over many years, which provided both the inspiration for this work and the reference implementations that we check against, in particular \texttt{LALSuite}, \texttt{bilby}, \texttt{jim}, \texttt{ripple}, \texttt{gwpy} and \texttt{BlackJAX}. Where we have reimplemented parts of these libraries, it is because this was the only way to compile and run every step of the analysis together on the same device, rather than because of any shortcoming in the original implementations. We believe strongly in the value of software that is reviewed, tested and maintained by a community, which matters even more now that a significant amount of new code is written with the help of AI. Our goal is therefore for \texttt{gwsl} to become smaller over time: as we find ways to retain its performance, we would encourage and support moving its core pieces back into the community packages, such as the compiled waveforms into \texttt{ripple}, or the sampling pipeline into \texttt{bilby}, keeping only what is specific to this work.

In this context, AI coding agents, predominantly Claude Opus 5.5, Google Neon and the latest GPT Codex model, were crucial to this work. They allowed us to experiment and to reimplement components quickly, to move to low-level implementations with far less effort, to test a much wider range of settings than would otherwise have been feasible, and to deliver the results in a more complete form. However, this was followed by a significant amount of human review, by human development of the low-level kernels, and by a full redesign of the research code into the current public package, to make it more usable and extensible. Reaching these speeds still required implementations that are specific to the waveform models and the hardware, and these come with sharp edges: changing the waveform model, the detector network or the hardware generally requires further development and validation. We stress, however, that the aim of this work is to show that this level of performance is achievable at all, and we expect its most useful outcome to be the principles that we have described, rather than any specific implementation.

\emph{Data availability.}--- This work uses only publicly released data products of the LIGO Scientific, Virgo and KAGRA Collaborations: the strain data from the Gravitational Wave Open Science Center (GWOSC)~\cite{LIGOScientific:2019lzm,KAGRA:2023pio,LIGOScientific:2025snk,LIGOScientific:2026jgl}, and the noise spectra, calibration envelopes, posterior samples and analysis settings of each event from the public data releases that accompany the LVK catalogues~\cite{LIGOScientific:2021usb,KAGRA:2021vkt,LIGOScientific:2025slb,LIGOScientific:2026wfs}, on Zenodo and the public LIGO Document Control Center. The injection studies use simulated Gaussian noise coloured by the public Advanced LIGO and Advanced Virgo design sensitivity curves~\cite{aLIGO:T1800044,KAGRA:2013rdx}. The inputs for every event are assembled from these original sources by a script that will be made public at \url{https://github.com/speed-limits/lvk-catalogue}, such that every analysis can be reproduced in full without re-releasing the LVK data products. All of the data products of this work, including the posterior samples, evidences and run records for every event, injection and ladder rung, are available on Hugging Face at \url{https://huggingface.co/speed-limits}.

\section*{Acknowledgments}

\noindent JA and NS are supported by fellowships from the Kavli Foundation. DY and WH are supported by the UKRI Frontier Research Guarantee [EP/X035344/1]. TCKN acknowledges support by the research program of the Netherlands Organization for Scientific Research (NWO). TW is supported by the research program of the Netherlands Organization for Scientific Research (NWO) under grant number OCENW.XL21.XL21.038. 
% TODO: \tbd{MP: new funding at Southampton, to be added.} 
MP (Prathaban) is supported by the UK Research and Innovation (UKRI) grant UKRI4517.
FW is supported by an HS Chau Foundation studentship from Newnham College. JA, NS, LB, FW, TL, DY and WH were supported by the research environment and infrastructure of the Handley Lab at the University of Cambridge. LB is supported by an STFC Doctoral Training Award. The work of CC and MP (Pieroni) is supported by the Comunidad de Madrid under the Programa de Atracción de Talento Investigador with number 2024-T1TEC-31343 and by the Spanish Ministerio de Ciencia, Innovación y Universidades (MICIU) / Agencia Estatal de Investigación (AEI) under project PID2025-173920NA-C22. ICFW is supported by the Research Foundation Flanders (FWO) research project G086722N and FWO International Research Infrastructure (IRI) projects I002123N and I000725N. RC is supported by the Royal Observatory of Belgium and FWO research project G0A5E24N and the FWO IRI project I000725N.

This work used the DiRAC Extreme Scaling service Tursa at the University of Edinburgh, managed by the Edinburgh Parallel Computing Centre on behalf of the STFC DiRAC HPC Facility (www.dirac.ac.uk). The DiRAC service at Edinburgh was funded by BEIS, UKRI and STFC capital funding and STFC operations grants. DiRAC is part of the UKRI Digital Research Infrastructure.
% TODO: \tbd{DiRAC project/grant number for account dp429.}
This work used the Dutch national e-infrastructure with the support of the SURF Cooperative using grant no.~EINF-19565.

This research has made use of data or software obtained from the Gravitational Wave Open Science Center~\cite{LIGOScientific:2019lzm}, a service of the LIGO Scientific Collaboration, the Virgo Collaboration, and KAGRA. This material is based upon work supported by NSF's LIGO Laboratory which is a major facility fully funded by the National Science Foundation, as well as the Science and Technology Facilities Council (STFC) of the United Kingdom, the Max-Planck-Society (MPS), and the State of Niedersachsen/Germany for support of the construction of Advanced LIGO and construction and operation of the GEO600 detector. Additional support for Advanced LIGO was provided by the Australian Research Council. Virgo is funded, through the European Gravitational Observatory (EGO), by the French Centre National de Recherche Scientifique (CNRS), the Italian Istituto Nazionale di Fisica Nucleare (INFN) and the Dutch Nikhef, with contributions by institutions from Belgium, Germany, Greece, Hungary, Ireland, Japan, Monaco, Poland, Portugal, Spain. KAGRA is supported by Ministry of Education, Culture, Sports, Science and Technology (MEXT), Japan Society for the Promotion of Science (JSPS) in Japan; National Research Foundation (NRF) and Ministry of Science and ICT (MSIT) in Korea; Academia Sinica (AS) and National Science and Technology Council (NSTC) in Taiwan.

\bibliography{refs}

\begin{thebibliography}{166}%
\makeatletter
\providecommand \@ifxundefined [1]{%
 \@ifx{#1\undefined}
}%
\providecommand \@ifnum [1]{%
 \ifnum #1\expandafter \@firstoftwo
 \else \expandafter \@secondoftwo
 \fi
}%
\providecommand \@ifx [1]{%
 \ifx #1\expandafter \@firstoftwo
 \else \expandafter \@secondoftwo
 \fi
}%
\providecommand \natexlab [1]{#1}%
\providecommand \enquote  [1]{``#1''}%
\providecommand \bibnamefont  [1]{#1}%
\providecommand \bibfnamefont [1]{#1}%
\providecommand \citenamefont [1]{#1}%
\providecommand \href@noop [0]{\@secondoftwo}%
\providecommand \href [0]{\begingroup \@sanitize@url \@href}%
\providecommand \@href[1]{\@@startlink{#1}\@@href}%
\providecommand \@@href[1]{\endgroup#1\@@endlink}%
\providecommand \@sanitize@url [0]{\catcode `\\12\catcode `\$12\catcode
  `\&12\catcode `\#12\catcode `\^12\catcode `\_12\catcode `\%12\relax}%
\providecommand \@@startlink[1]{}%
\providecommand \@@endlink[0]{}%
\providecommand \url  [0]{\begingroup\@sanitize@url \@url }%
\providecommand \@url [1]{\endgroup\@href {#1}{\urlprefix }}%
\providecommand \urlprefix  [0]{URL }%
\providecommand \Eprint [0]{\href }%
\providecommand \doibase [0]{http://dx.doi.org/}%
\providecommand \selectlanguage [0]{\@gobble}%
\providecommand \bibinfo  [0]{\@secondoftwo}%
\providecommand \bibfield  [0]{\@secondoftwo}%
\providecommand \translation [1]{[#1]}%
\providecommand \BibitemOpen [0]{}%
\providecommand \bibitemStop [0]{}%
\providecommand \bibitemNoStop [0]{.\EOS\space}%
\providecommand \EOS [0]{\spacefactor3000\relax}%
\providecommand \BibitemShut  [1]{\csname bibitem#1\endcsname}%
\let\auto@bib@innerbib\@empty
%</preamble>
\bibitem [{\citenamefont {Abbott}\ \emph
  {et~al.}(2019{\natexlab{a}})\citenamefont {Abbott} \emph
  {et~al.}}]{LIGOScientific:2018jsj}%
  \BibitemOpen
  \bibfield  {author} {\bibinfo {author} {\bibfnamefont {B.~P.}\ \bibnamefont
  {Abbott}} \emph {et~al.} (\bibinfo {collaboration} {LIGO Scientific,
  Virgo}),\ }\href {\doibase 10.3847/2041-8213/ab3800} {\bibfield  {journal}
  {\bibinfo  {journal} {Astrophys. J. Lett.}\ }\textbf {\bibinfo {volume}
  {882}},\ \bibinfo {pages} {L24} (\bibinfo {year} {2019}{\natexlab{a}})},\
  \Eprint {http://arxiv.org/abs/1811.12940} {arXiv:1811.12940 [astro-ph.HE]}
  \BibitemShut {NoStop}%
\bibitem [{\citenamefont {Abac}\ \emph
  {et~al.}(2026{\natexlab{a}})\citenamefont {Abac} \emph
  {et~al.}}]{LIGOScientific:2026ctl}%
  \BibitemOpen
  \bibfield  {author} {\bibinfo {author} {\bibfnamefont {A.~G.}\ \bibnamefont
  {Abac}} \emph {et~al.} (\bibinfo {collaboration} {LIGO Scientific, Virgo,
  KAGRA}),\ }\href@noop {} {\  (\bibinfo {year} {2026}{\natexlab{a}})},\
  \Eprint {http://arxiv.org/abs/2605.27226} {arXiv:2605.27226 [astro-ph.HE]}
  \BibitemShut {NoStop}%
\bibitem [{\citenamefont {Abbott}\ \emph
  {et~al.}(2016{\natexlab{a}})\citenamefont {Abbott} \emph
  {et~al.}}]{LIGOScientific:2016lio}%
  \BibitemOpen
  \bibfield  {author} {\bibinfo {author} {\bibfnamefont {B.~P.}\ \bibnamefont
  {Abbott}} \emph {et~al.} (\bibinfo {collaboration} {LIGO Scientific,
  Virgo}),\ }\href {\doibase 10.1103/PhysRevLett.116.221101} {\bibfield
  {journal} {\bibinfo  {journal} {Phys. Rev. Lett.}\ }\textbf {\bibinfo
  {volume} {116}},\ \bibinfo {pages} {221101} (\bibinfo {year}
  {2016}{\natexlab{a}})},\ \bibinfo {note} {[Erratum: Phys.Rev.Lett. 121,
  129902 (2018)]},\ \Eprint {http://arxiv.org/abs/1602.03841} {arXiv:1602.03841
  [gr-qc]} \BibitemShut {NoStop}%
\bibitem [{\citenamefont {Abac}\ \emph
  {et~al.}(2026{\natexlab{b}})\citenamefont {Abac} \emph
  {et~al.}}]{LIGOScientific:2026oim}%
  \BibitemOpen
  \bibfield  {author} {\bibinfo {author} {\bibfnamefont {A.~G.}\ \bibnamefont
  {Abac}} \emph {et~al.} (\bibinfo {collaboration} {LIGO Scientific, Virgo,
  KAGRA}),\ }\href@noop {} {\  (\bibinfo {year} {2026}{\natexlab{b}})},\
  \Eprint {http://arxiv.org/abs/2607.19293} {arXiv:2607.19293 [gr-qc]}
  \BibitemShut {NoStop}%
\bibitem [{\citenamefont {Abbott}\ \emph
  {et~al.}(2017{\natexlab{a}})\citenamefont {Abbott} \emph
  {et~al.}}]{LIGOScientific:2017adf}%
  \BibitemOpen
  \bibfield  {author} {\bibinfo {author} {\bibfnamefont {B.~P.}\ \bibnamefont
  {Abbott}} \emph {et~al.} (\bibinfo {collaboration} {LIGO Scientific, Virgo,
  1M2H, Dark Energy Camera GW-E, DES, DLT40, Las Cumbres Observatory, VINROUGE,
  MASTER}),\ }\href {\doibase 10.1038/nature24471} {\bibfield  {journal}
  {\bibinfo  {journal} {Nature}\ }\textbf {\bibinfo {volume} {551}},\ \bibinfo
  {pages} {85} (\bibinfo {year} {2017}{\natexlab{a}})},\ \Eprint
  {http://arxiv.org/abs/1710.05835} {arXiv:1710.05835 [astro-ph.CO]}
  \BibitemShut {NoStop}%
\bibitem [{\citenamefont {Abac}\ \emph
  {et~al.}(2026{\natexlab{c}})\citenamefont {Abac} \emph
  {et~al.}}]{LIGOScientific:2026uyd}%
  \BibitemOpen
  \bibfield  {author} {\bibinfo {author} {\bibfnamefont {A.~G.}\ \bibnamefont
  {Abac}} \emph {et~al.} (\bibinfo {collaboration} {LIGO Scientific, Virgo,
  KAGRA}),\ }\href@noop {} {\  (\bibinfo {year} {2026}{\natexlab{c}})},\
  \Eprint {http://arxiv.org/abs/2605.27227} {arXiv:2605.27227 [astro-ph.CO]}
  \BibitemShut {NoStop}%
\bibitem [{\citenamefont {Abac}\ \emph
  {et~al.}(2026{\natexlab{d}})\citenamefont {Abac} \emph
  {et~al.}}]{LIGOScientific:2025slb}%
  \BibitemOpen
  \bibfield  {author} {\bibinfo {author} {\bibfnamefont {A.~G.}\ \bibnamefont
  {Abac}} \emph {et~al.} (\bibinfo {collaboration} {LIGO Scientific, Virgo,
  KAGRA}),\ }\href {\doibase 10.3847/2041-8213/ae2c74} {\bibfield  {journal}
  {\bibinfo  {journal} {Astrophys. J. Lett.}\ }\textbf {\bibinfo {volume}
  {1004}},\ \bibinfo {pages} {L22} (\bibinfo {year} {2026}{\natexlab{d}})},\
  \Eprint {http://arxiv.org/abs/2508.18082} {arXiv:2508.18082 [gr-qc]}
  \BibitemShut {NoStop}%
\bibitem [{\citenamefont {Abac}\ \emph
  {et~al.}(2026{\natexlab{e}})\citenamefont {Abac} \emph
  {et~al.}}]{LIGOScientific:2026wfs}%
  \BibitemOpen
  \bibfield  {author} {\bibinfo {author} {\bibfnamefont {A.~G.}\ \bibnamefont
  {Abac}} \emph {et~al.} (\bibinfo {collaboration} {LIGO Scientific, Virgo,
  KAGRA}),\ }\href@noop {} {\  (\bibinfo {year} {2026}{\natexlab{e}})},\
  \Eprint {http://arxiv.org/abs/2605.27225} {arXiv:2605.27225 [gr-qc]}
  \BibitemShut {NoStop}%
\bibitem [{\citenamefont {{LIGO Scientific, Virgo and KAGRA
  Collaborations}}(2026)}]{Authors:2026fov}%
  \BibitemOpen
  \bibfield  {author} {\bibinfo {author} {\bibnamefont {{LIGO Scientific, Virgo
  and KAGRA Collaborations}}},\ }\href@noop {} {\  (\bibinfo {year} {2026})},\
  \Eprint {http://arxiv.org/abs/2612.23563} {arXiv:2612.23563 [gr-qc]}
  \BibitemShut {NoStop}%
\bibitem [{\citenamefont {Abbott}\ \emph
  {et~al.}(2016{\natexlab{b}})\citenamefont {Abbott} \emph
  {et~al.}}]{KAGRA:2013rdx}%
  \BibitemOpen
  \bibfield  {author} {\bibinfo {author} {\bibfnamefont {B.~P.}\ \bibnamefont
  {Abbott}} \emph {et~al.} (\bibinfo {collaboration} {KAGRA, LIGO Scientific,
  Virgo}),\ }\href {\doibase 10.1007/s41114-020-00026-9} {\bibfield  {journal}
  {\bibinfo  {journal} {Living Rev. Rel.}\ }\textbf {\bibinfo {volume} {19}},\
  \bibinfo {pages} {1} (\bibinfo {year} {2016}{\natexlab{b}})},\ \Eprint
  {http://arxiv.org/abs/1304.0670} {arXiv:1304.0670 [gr-qc]} \BibitemShut
  {NoStop}%
\bibitem [{\citenamefont {Kiendrebeogo}\ \emph {et~al.}(2023)\citenamefont
  {Kiendrebeogo} \emph {et~al.}}]{Kiendrebeogo:2023hzf}%
  \BibitemOpen
  \bibfield  {author} {\bibinfo {author} {\bibfnamefont {R.~W.}\ \bibnamefont
  {Kiendrebeogo}} \emph {et~al.},\ }\href {\doibase 10.3847/1538-4357/acfcb1}
  {\bibfield  {journal} {\bibinfo  {journal} {Astrophys. J.}\ }\textbf
  {\bibinfo {volume} {958}},\ \bibinfo {pages} {158} (\bibinfo {year}
  {2023})},\ \Eprint {http://arxiv.org/abs/2306.09234} {arXiv:2306.09234
  [astro-ph.HE]} \BibitemShut {NoStop}%
\bibitem [{\citenamefont {Sun}\ \emph {et~al.}(2026)\citenamefont {Sun} \emph
  {et~al.}}]{LIGO:2026gzb}%
  \BibitemOpen
  \bibfield  {author} {\bibinfo {author} {\bibfnamefont {L.}~\bibnamefont
  {Sun}} \emph {et~al.} (\bibinfo {collaboration} {LIGO}),\ }\href@noop {} {\
  (\bibinfo {year} {2026})},\ \Eprint {http://arxiv.org/abs/2608.11673}
  {arXiv:2608.11673 [astro-ph.IM]} \BibitemShut {NoStop}%
\bibitem [{\citenamefont {Abac}\ \emph
  {et~al.}(2026{\natexlab{f}})\citenamefont {Abac} \emph
  {et~al.}}]{ET:2025xjr}%
  \BibitemOpen
  \bibfield  {author} {\bibinfo {author} {\bibfnamefont {A.}~\bibnamefont
  {Abac}} \emph {et~al.} (\bibinfo {collaboration} {ET}),\ }\href {\doibase
  10.1088/1475-7516/2026/03/081} {\bibfield  {journal} {\bibinfo  {journal}
  {JCAP}\ }\textbf {\bibinfo {volume} {03}},\ \bibinfo {pages} {081} (\bibinfo
  {year} {2026}{\natexlab{f}})},\ \Eprint {http://arxiv.org/abs/2503.12263}
  {arXiv:2503.12263 [gr-qc]} \BibitemShut {NoStop}%
\bibitem [{\citenamefont {Reitze}\ \emph {et~al.}(2019)\citenamefont {Reitze}
  \emph {et~al.}}]{Reitze:2019iox}%
  \BibitemOpen
  \bibfield  {author} {\bibinfo {author} {\bibfnamefont {D.}~\bibnamefont
  {Reitze}} \emph {et~al.},\ }\href@noop {} {\bibfield  {journal} {\bibinfo
  {journal} {Bull. Am. Astron. Soc.}\ }\textbf {\bibinfo {volume} {51}},\
  \bibinfo {pages} {035} (\bibinfo {year} {2019})},\ \Eprint
  {http://arxiv.org/abs/1907.04833} {arXiv:1907.04833 [astro-ph.IM]}
  \BibitemShut {NoStop}%
\bibitem [{\citenamefont {Evans}\ \emph {et~al.}(2021)\citenamefont {Evans}
  \emph {et~al.}}]{Evans:2021gyd}%
  \BibitemOpen
  \bibfield  {author} {\bibinfo {author} {\bibfnamefont {M.}~\bibnamefont
  {Evans}} \emph {et~al.},\ }\href@noop {} {\  (\bibinfo {year} {2021})},\
  \Eprint {http://arxiv.org/abs/2109.09882} {arXiv:2109.09882 [astro-ph.IM]}
  \BibitemShut {NoStop}%
\bibitem [{\citenamefont {Skilling}(2004)}]{Skilling:2004pqw}%
  \BibitemOpen
  \bibfield  {author} {\bibinfo {author} {\bibfnamefont {J.}~\bibnamefont
  {Skilling}},\ }\href {\doibase 10.1063/1.1835238} {\bibfield  {journal}
  {\bibinfo  {journal} {AIP Conf. Proc.}\ }\textbf {\bibinfo {volume} {735}},\
  \bibinfo {pages} {395} (\bibinfo {year} {2004})}\BibitemShut {NoStop}%
\bibitem [{\citenamefont {Skilling}(2006)}]{Skilling:2006gxv}%
  \BibitemOpen
  \bibfield  {author} {\bibinfo {author} {\bibfnamefont {J.}~\bibnamefont
  {Skilling}},\ }\href {\doibase 10.1214/06-BA127} {\bibfield  {journal}
  {\bibinfo  {journal} {Bayesian Analysis}\ }\textbf {\bibinfo {volume} {1}},\
  \bibinfo {pages} {833} (\bibinfo {year} {2006})}\BibitemShut {NoStop}%
\bibitem [{\citenamefont {Ashton}\ \emph {et~al.}(2022)\citenamefont {Ashton}
  \emph {et~al.}}]{Ashton:2022grj}%
  \BibitemOpen
  \bibfield  {author} {\bibinfo {author} {\bibfnamefont {G.}~\bibnamefont
  {Ashton}} \emph {et~al.},\ }\href {\doibase 10.1038/s43586-022-00121-x}
  {\bibfield  {journal} {\bibinfo  {journal} {Nature}\ }\textbf {\bibinfo
  {volume} {2}} (\bibinfo {year} {2022}),\ 10.1038/s43586-022-00121-x},\
  \Eprint {http://arxiv.org/abs/2205.15570} {arXiv:2205.15570 [stat.CO]}
  \BibitemShut {NoStop}%
\bibitem [{\citenamefont {Veitch}\ \emph {et~al.}(2015)\citenamefont {Veitch}
  \emph {et~al.}}]{Veitch:2014wba}%
  \BibitemOpen
  \bibfield  {author} {\bibinfo {author} {\bibfnamefont {J.}~\bibnamefont
  {Veitch}} \emph {et~al.},\ }\href {\doibase 10.1103/PhysRevD.91.042003}
  {\bibfield  {journal} {\bibinfo  {journal} {Phys. Rev. D}\ }\textbf {\bibinfo
  {volume} {91}},\ \bibinfo {pages} {042003} (\bibinfo {year} {2015})},\
  \Eprint {http://arxiv.org/abs/1409.7215} {arXiv:1409.7215 [gr-qc]}
  \BibitemShut {NoStop}%
\bibitem [{\citenamefont {Biwer}\ \emph {et~al.}(2019)\citenamefont {Biwer},
  \citenamefont {Capano}, \citenamefont {De}, \citenamefont {Cabero},
  \citenamefont {Brown}, \citenamefont {Nitz},\ and\ \citenamefont
  {Raymond}}]{Biwer:2018osg}%
  \BibitemOpen
  \bibfield  {author} {\bibinfo {author} {\bibfnamefont {C.~M.}\ \bibnamefont
  {Biwer}}, \bibinfo {author} {\bibfnamefont {C.~D.}\ \bibnamefont {Capano}},
  \bibinfo {author} {\bibfnamefont {S.}~\bibnamefont {De}}, \bibinfo {author}
  {\bibfnamefont {M.}~\bibnamefont {Cabero}}, \bibinfo {author} {\bibfnamefont
  {D.~A.}\ \bibnamefont {Brown}}, \bibinfo {author} {\bibfnamefont {A.~H.}\
  \bibnamefont {Nitz}}, \ and\ \bibinfo {author} {\bibfnamefont
  {V.}~\bibnamefont {Raymond}},\ }\href {\doibase 10.1088/1538-3873/aaef0b}
  {\bibfield  {journal} {\bibinfo  {journal} {Publ. Astron. Soc. Pac.}\
  }\textbf {\bibinfo {volume} {131}},\ \bibinfo {pages} {024503} (\bibinfo
  {year} {2019})},\ \Eprint {http://arxiv.org/abs/1807.10312} {arXiv:1807.10312
  [astro-ph.IM]} \BibitemShut {NoStop}%
\bibitem [{\citenamefont {Lange}\ \emph {et~al.}(2018)\citenamefont {Lange},
  \citenamefont {O'Shaughnessy},\ and\ \citenamefont {Rizzo}}]{Lange:2018pyp}%
  \BibitemOpen
  \bibfield  {author} {\bibinfo {author} {\bibfnamefont {J.}~\bibnamefont
  {Lange}}, \bibinfo {author} {\bibfnamefont {R.}~\bibnamefont
  {O'Shaughnessy}}, \ and\ \bibinfo {author} {\bibfnamefont {M.}~\bibnamefont
  {Rizzo}},\ }\href@noop {} {\  (\bibinfo {year} {2018})},\ \Eprint
  {http://arxiv.org/abs/1805.10457} {arXiv:1805.10457 [gr-qc]} \BibitemShut
  {NoStop}%
\bibitem [{\citenamefont {Ashton}\ \emph {et~al.}(2019)\citenamefont {Ashton}
  \emph {et~al.}}]{Ashton:2018jfp}%
  \BibitemOpen
  \bibfield  {author} {\bibinfo {author} {\bibfnamefont {G.}~\bibnamefont
  {Ashton}} \emph {et~al.},\ }\href {\doibase 10.3847/1538-4365/ab06fc}
  {\bibfield  {journal} {\bibinfo  {journal} {Astrophys. J. Suppl.}\ }\textbf
  {\bibinfo {volume} {241}},\ \bibinfo {pages} {27} (\bibinfo {year} {2019})},\
  \Eprint {http://arxiv.org/abs/1811.02042} {arXiv:1811.02042 [astro-ph.IM]}
  \BibitemShut {NoStop}%
\bibitem [{\citenamefont {Romero-Shaw}\ \emph {et~al.}(2020)\citenamefont
  {Romero-Shaw} \emph {et~al.}}]{Romero-Shaw:2020owr}%
  \BibitemOpen
  \bibfield  {author} {\bibinfo {author} {\bibfnamefont {I.~M.}\ \bibnamefont
  {Romero-Shaw}} \emph {et~al.},\ }\href {\doibase 10.1093/mnras/staa2850}
  {\bibfield  {journal} {\bibinfo  {journal} {Mon. Not. Roy. Astron. Soc.}\
  }\textbf {\bibinfo {volume} {499}},\ \bibinfo {pages} {3295} (\bibinfo {year}
  {2020})},\ \Eprint {http://arxiv.org/abs/2006.00714} {arXiv:2006.00714
  [astro-ph.IM]} \BibitemShut {NoStop}%
\bibitem [{\citenamefont {Smith}\ \emph {et~al.}(2020)\citenamefont {Smith},
  \citenamefont {Ashton}, \citenamefont {Vajpeyi},\ and\ \citenamefont
  {Talbot}}]{Smith:2019ucc}%
  \BibitemOpen
  \bibfield  {author} {\bibinfo {author} {\bibfnamefont {R.~J.~E.}\
  \bibnamefont {Smith}}, \bibinfo {author} {\bibfnamefont {G.}~\bibnamefont
  {Ashton}}, \bibinfo {author} {\bibfnamefont {A.}~\bibnamefont {Vajpeyi}}, \
  and\ \bibinfo {author} {\bibfnamefont {C.}~\bibnamefont {Talbot}},\ }\href
  {\doibase 10.1093/mnras/staa2483} {\bibfield  {journal} {\bibinfo  {journal}
  {Mon. Not. Roy. Astron. Soc.}\ }\textbf {\bibinfo {volume} {498}},\ \bibinfo
  {pages} {4492} (\bibinfo {year} {2020})},\ \Eprint
  {http://arxiv.org/abs/1909.11873} {arXiv:1909.11873 [gr-qc]} \BibitemShut
  {NoStop}%
\bibitem [{\citenamefont {Speagle}(2020)}]{Speagle:2019ivv}%
  \BibitemOpen
  \bibfield  {author} {\bibinfo {author} {\bibfnamefont {J.~S.}\ \bibnamefont
  {Speagle}},\ }\href {\doibase 10.1093/mnras/staa278} {\bibfield  {journal}
  {\bibinfo  {journal} {Mon. Not. Roy. Astron. Soc.}\ }\textbf {\bibinfo
  {volume} {493}},\ \bibinfo {pages} {3132} (\bibinfo {year} {2020})},\ \Eprint
  {http://arxiv.org/abs/1904.02180} {arXiv:1904.02180 [astro-ph.IM]}
  \BibitemShut {NoStop}%
\bibitem [{\citenamefont {Williams}\ \emph {et~al.}(2021)\citenamefont
  {Williams}, \citenamefont {Veitch},\ and\ \citenamefont
  {Messenger}}]{Williams:2021qyt}%
  \BibitemOpen
  \bibfield  {author} {\bibinfo {author} {\bibfnamefont {M.~J.}\ \bibnamefont
  {Williams}}, \bibinfo {author} {\bibfnamefont {J.}~\bibnamefont {Veitch}}, \
  and\ \bibinfo {author} {\bibfnamefont {C.}~\bibnamefont {Messenger}},\ }\href
  {\doibase 10.1103/PhysRevD.103.103006} {\bibfield  {journal} {\bibinfo
  {journal} {Phys. Rev. D}\ }\textbf {\bibinfo {volume} {103}},\ \bibinfo
  {pages} {103006} (\bibinfo {year} {2021})},\ \Eprint
  {http://arxiv.org/abs/2102.11056} {arXiv:2102.11056 [gr-qc]} \BibitemShut
  {NoStop}%
\bibitem [{\citenamefont {Williams}\ \emph {et~al.}(2023)\citenamefont
  {Williams}, \citenamefont {Veitch},\ and\ \citenamefont
  {Messenger}}]{Williams:2023ppp}%
  \BibitemOpen
  \bibfield  {author} {\bibinfo {author} {\bibfnamefont {M.~J.}\ \bibnamefont
  {Williams}}, \bibinfo {author} {\bibfnamefont {J.}~\bibnamefont {Veitch}}, \
  and\ \bibinfo {author} {\bibfnamefont {C.}~\bibnamefont {Messenger}},\ }\href
  {\doibase 10.1088/2632-2153/acd5aa} {\bibfield  {journal} {\bibinfo
  {journal} {Mach. Learn. Sci. Tech.}\ }\textbf {\bibinfo {volume} {4}},\
  \bibinfo {pages} {035011} (\bibinfo {year} {2023})},\ \Eprint
  {http://arxiv.org/abs/2302.08526} {arXiv:2302.08526 [astro-ph.IM]}
  \BibitemShut {NoStop}%
\bibitem [{\citenamefont {Ashton}\ and\ \citenamefont
  {Talbot}(2021)}]{Ashton:2021anp}%
  \BibitemOpen
  \bibfield  {author} {\bibinfo {author} {\bibfnamefont {G.}~\bibnamefont
  {Ashton}}\ and\ \bibinfo {author} {\bibfnamefont {C.}~\bibnamefont
  {Talbot}},\ }\href {\doibase 10.1093/mnras/stab2236} {\bibfield  {journal}
  {\bibinfo  {journal} {Mon. Not. Roy. Astron. Soc.}\ }\textbf {\bibinfo
  {volume} {507}},\ \bibinfo {pages} {2037} (\bibinfo {year} {2021})},\ \Eprint
  {http://arxiv.org/abs/2106.08730} {arXiv:2106.08730 [gr-qc]} \BibitemShut
  {NoStop}%
\bibitem [{\citenamefont {Karamanis}\ \emph
  {et~al.}(2022{\natexlab{a}})\citenamefont {Karamanis}, \citenamefont
  {Nabergoj}, \citenamefont {Beutler}, \citenamefont {Peacock},\ and\
  \citenamefont {Seljak}}]{Karamanis:2022ksp}%
  \BibitemOpen
  \bibfield  {author} {\bibinfo {author} {\bibfnamefont {M.}~\bibnamefont
  {Karamanis}}, \bibinfo {author} {\bibfnamefont {D.}~\bibnamefont {Nabergoj}},
  \bibinfo {author} {\bibfnamefont {F.}~\bibnamefont {Beutler}}, \bibinfo
  {author} {\bibfnamefont {J.~A.}\ \bibnamefont {Peacock}}, \ and\ \bibinfo
  {author} {\bibfnamefont {U.}~\bibnamefont {Seljak}},\ }\href {\doibase
  10.21105/joss.04634} {\bibfield  {journal} {\bibinfo  {journal} {J. Open
  Source Softw.}\ }\textbf {\bibinfo {volume} {7}},\ \bibinfo {pages} {4634}
  (\bibinfo {year} {2022}{\natexlab{a}})},\ \Eprint
  {http://arxiv.org/abs/2207.05660} {arXiv:2207.05660 [astro-ph.IM]}
  \BibitemShut {NoStop}%
\bibitem [{\citenamefont {Karamanis}\ \emph
  {et~al.}(2022{\natexlab{b}})\citenamefont {Karamanis}, \citenamefont
  {Beutler}, \citenamefont {Peacock}, \citenamefont {Nabergoj},\ and\
  \citenamefont {Seljak}}]{Karamanis:2022alw}%
  \BibitemOpen
  \bibfield  {author} {\bibinfo {author} {\bibfnamefont {M.}~\bibnamefont
  {Karamanis}}, \bibinfo {author} {\bibfnamefont {F.}~\bibnamefont {Beutler}},
  \bibinfo {author} {\bibfnamefont {J.~A.}\ \bibnamefont {Peacock}}, \bibinfo
  {author} {\bibfnamefont {D.}~\bibnamefont {Nabergoj}}, \ and\ \bibinfo
  {author} {\bibfnamefont {U.}~\bibnamefont {Seljak}},\ }\href {\doibase
  10.1093/mnras/stac2272} {\bibfield  {journal} {\bibinfo  {journal} {Mon. Not.
  Roy. Astron. Soc.}\ }\textbf {\bibinfo {volume} {516}},\ \bibinfo {pages}
  {1644} (\bibinfo {year} {2022}{\natexlab{b}})},\ \Eprint
  {http://arxiv.org/abs/2207.05652} {arXiv:2207.05652 [astro-ph.IM]}
  \BibitemShut {NoStop}%
\bibitem [{\citenamefont {Abbott}\ \emph
  {et~al.}(2019{\natexlab{b}})\citenamefont {Abbott} \emph
  {et~al.}}]{LIGOScientific:2018mvr}%
  \BibitemOpen
  \bibfield  {author} {\bibinfo {author} {\bibfnamefont {B.~P.}\ \bibnamefont
  {Abbott}} \emph {et~al.} (\bibinfo {collaboration} {LIGO Scientific,
  Virgo}),\ }\href {\doibase 10.1103/PhysRevX.9.031040} {\bibfield  {journal}
  {\bibinfo  {journal} {Phys. Rev. X}\ }\textbf {\bibinfo {volume} {9}},\
  \bibinfo {pages} {031040} (\bibinfo {year} {2019}{\natexlab{b}})},\ \Eprint
  {http://arxiv.org/abs/1811.12907} {arXiv:1811.12907 [astro-ph.HE]}
  \BibitemShut {NoStop}%
\bibitem [{\citenamefont {Abbott}\ \emph
  {et~al.}(2021{\natexlab{a}})\citenamefont {Abbott} \emph
  {et~al.}}]{LIGOScientific:2020ibl}%
  \BibitemOpen
  \bibfield  {author} {\bibinfo {author} {\bibfnamefont {R.}~\bibnamefont
  {Abbott}} \emph {et~al.} (\bibinfo {collaboration} {LIGO Scientific,
  Virgo}),\ }\href {\doibase 10.1103/PhysRevX.11.021053} {\bibfield  {journal}
  {\bibinfo  {journal} {Phys. Rev. X}\ }\textbf {\bibinfo {volume} {11}},\
  \bibinfo {pages} {021053} (\bibinfo {year} {2021}{\natexlab{a}})},\ \Eprint
  {http://arxiv.org/abs/2010.14527} {arXiv:2010.14527 [gr-qc]} \BibitemShut
  {NoStop}%
\bibitem [{\citenamefont {Abbott}\ \emph
  {et~al.}(2023{\natexlab{a}})\citenamefont {Abbott} \emph
  {et~al.}}]{KAGRA:2021vkt}%
  \BibitemOpen
  \bibfield  {author} {\bibinfo {author} {\bibfnamefont {R.}~\bibnamefont
  {Abbott}} \emph {et~al.} (\bibinfo {collaboration} {KAGRA, Virgo, LIGO
  Scientific}),\ }\href {\doibase 10.1103/PhysRevX.13.041039} {\bibfield
  {journal} {\bibinfo  {journal} {Phys. Rev. X}\ }\textbf {\bibinfo {volume}
  {13}},\ \bibinfo {pages} {041039} (\bibinfo {year} {2023}{\natexlab{a}})},\
  \Eprint {http://arxiv.org/abs/2111.03606} {arXiv:2111.03606 [gr-qc]}
  \BibitemShut {NoStop}%
\bibitem [{\citenamefont {Morisaki}\ \emph {et~al.}(2023)\citenamefont
  {Morisaki}, \citenamefont {Smith}, \citenamefont {Tsukada}, \citenamefont
  {Sachdev}, \citenamefont {Stevenson}, \citenamefont {Talbot},\ and\
  \citenamefont {Zimmerman}}]{Morisaki:2023kuq}%
  \BibitemOpen
  \bibfield  {author} {\bibinfo {author} {\bibfnamefont {S.}~\bibnamefont
  {Morisaki}}, \bibinfo {author} {\bibfnamefont {R.}~\bibnamefont {Smith}},
  \bibinfo {author} {\bibfnamefont {L.}~\bibnamefont {Tsukada}}, \bibinfo
  {author} {\bibfnamefont {S.}~\bibnamefont {Sachdev}}, \bibinfo {author}
  {\bibfnamefont {S.}~\bibnamefont {Stevenson}}, \bibinfo {author}
  {\bibfnamefont {C.}~\bibnamefont {Talbot}}, \ and\ \bibinfo {author}
  {\bibfnamefont {A.}~\bibnamefont {Zimmerman}},\ }\href {\doibase
  10.1103/PhysRevD.108.123040} {\bibfield  {journal} {\bibinfo  {journal}
  {Phys. Rev. D}\ }\textbf {\bibinfo {volume} {108}},\ \bibinfo {pages}
  {123040} (\bibinfo {year} {2023})},\ \Eprint
  {http://arxiv.org/abs/2307.13380} {arXiv:2307.13380 [gr-qc]} \BibitemShut
  {NoStop}%
\bibitem [{\citenamefont {Canizares}\ \emph {et~al.}(2015)\citenamefont
  {Canizares}, \citenamefont {Field}, \citenamefont {Gair}, \citenamefont
  {Raymond}, \citenamefont {Smith},\ and\ \citenamefont
  {Tiglio}}]{Canizares:2014fya}%
  \BibitemOpen
  \bibfield  {author} {\bibinfo {author} {\bibfnamefont {P.}~\bibnamefont
  {Canizares}}, \bibinfo {author} {\bibfnamefont {S.~E.}\ \bibnamefont
  {Field}}, \bibinfo {author} {\bibfnamefont {J.}~\bibnamefont {Gair}},
  \bibinfo {author} {\bibfnamefont {V.}~\bibnamefont {Raymond}}, \bibinfo
  {author} {\bibfnamefont {R.}~\bibnamefont {Smith}}, \ and\ \bibinfo {author}
  {\bibfnamefont {M.}~\bibnamefont {Tiglio}},\ }\href {\doibase
  10.1103/PhysRevLett.114.071104} {\bibfield  {journal} {\bibinfo  {journal}
  {Phys. Rev. Lett.}\ }\textbf {\bibinfo {volume} {114}},\ \bibinfo {pages}
  {071104} (\bibinfo {year} {2015})},\ \Eprint {http://arxiv.org/abs/1404.6284}
  {arXiv:1404.6284 [gr-qc]} \BibitemShut {NoStop}%
\bibitem [{\citenamefont {Smith}\ \emph {et~al.}(2016)\citenamefont {Smith},
  \citenamefont {Field}, \citenamefont {Blackburn}, \citenamefont {Haster},
  \citenamefont {P{\"u}rrer}, \citenamefont {Raymond},\ and\ \citenamefont
  {Schmidt}}]{Smith:2016qas}%
  \BibitemOpen
  \bibfield  {author} {\bibinfo {author} {\bibfnamefont {R.}~\bibnamefont
  {Smith}}, \bibinfo {author} {\bibfnamefont {S.~E.}\ \bibnamefont {Field}},
  \bibinfo {author} {\bibfnamefont {K.}~\bibnamefont {Blackburn}}, \bibinfo
  {author} {\bibfnamefont {C.-J.}\ \bibnamefont {Haster}}, \bibinfo {author}
  {\bibfnamefont {M.}~\bibnamefont {P{\"u}rrer}}, \bibinfo {author}
  {\bibfnamefont {V.}~\bibnamefont {Raymond}}, \ and\ \bibinfo {author}
  {\bibfnamefont {P.}~\bibnamefont {Schmidt}},\ }\href {\doibase
  10.1103/PhysRevD.94.044031} {\bibfield  {journal} {\bibinfo  {journal} {Phys.
  Rev. D}\ }\textbf {\bibinfo {volume} {94}},\ \bibinfo {pages} {044031}
  (\bibinfo {year} {2016})},\ \Eprint {http://arxiv.org/abs/1604.08253}
  {arXiv:1604.08253 [gr-qc]} \BibitemShut {NoStop}%
\bibitem [{\citenamefont {Cornish}(2010)}]{Cornish:2010kf}%
  \BibitemOpen
  \bibfield  {author} {\bibinfo {author} {\bibfnamefont {N.~J.}\ \bibnamefont
  {Cornish}},\ }\href@noop {} {\  (\bibinfo {year} {2010})},\ \Eprint
  {http://arxiv.org/abs/1007.4820} {arXiv:1007.4820 [gr-qc]} \BibitemShut
  {NoStop}%
\bibitem [{\citenamefont {Zackay}\ \emph {et~al.}(2018)\citenamefont {Zackay},
  \citenamefont {Dai},\ and\ \citenamefont {Venumadhav}}]{Zackay:2018qdy}%
  \BibitemOpen
  \bibfield  {author} {\bibinfo {author} {\bibfnamefont {B.}~\bibnamefont
  {Zackay}}, \bibinfo {author} {\bibfnamefont {L.}~\bibnamefont {Dai}}, \ and\
  \bibinfo {author} {\bibfnamefont {T.}~\bibnamefont {Venumadhav}},\
  }\href@noop {} {\  (\bibinfo {year} {2018})},\ \Eprint
  {http://arxiv.org/abs/1806.08792} {arXiv:1806.08792 [astro-ph.IM]}
  \BibitemShut {NoStop}%
\bibitem [{\citenamefont {Cornish}(2021)}]{Cornish:2021lje}%
  \BibitemOpen
  \bibfield  {author} {\bibinfo {author} {\bibfnamefont {N.~J.}\ \bibnamefont
  {Cornish}},\ }\href {\doibase 10.1103/PhysRevD.104.104054} {\bibfield
  {journal} {\bibinfo  {journal} {Phys. Rev. D}\ }\textbf {\bibinfo {volume}
  {104}},\ \bibinfo {pages} {104054} (\bibinfo {year} {2021})},\ \Eprint
  {http://arxiv.org/abs/2109.02728} {arXiv:2109.02728 [gr-qc]} \BibitemShut
  {NoStop}%
\bibitem [{\citenamefont {Leslie}\ \emph {et~al.}(2021)\citenamefont {Leslie},
  \citenamefont {Dai},\ and\ \citenamefont {Pratten}}]{Leslie:2021ssu}%
  \BibitemOpen
  \bibfield  {author} {\bibinfo {author} {\bibfnamefont {N.}~\bibnamefont
  {Leslie}}, \bibinfo {author} {\bibfnamefont {L.}~\bibnamefont {Dai}}, \ and\
  \bibinfo {author} {\bibfnamefont {G.}~\bibnamefont {Pratten}},\ }\href
  {\doibase 10.1103/PhysRevD.104.123030} {\bibfield  {journal} {\bibinfo
  {journal} {Phys. Rev. D}\ }\textbf {\bibinfo {volume} {104}},\ \bibinfo
  {pages} {123030} (\bibinfo {year} {2021})},\ \Eprint
  {http://arxiv.org/abs/2109.09872} {arXiv:2109.09872 [astro-ph.IM]}
  \BibitemShut {NoStop}%
\bibitem [{\citenamefont {Krishna}\ \emph {et~al.}(2023)\citenamefont
  {Krishna}, \citenamefont {Vijaykumar}, \citenamefont {Ganguly}, \citenamefont
  {Talbot}, \citenamefont {Biscoveanu}, \citenamefont {George}, \citenamefont
  {Williams},\ and\ \citenamefont {Zimmerman}}]{Krishna:2023bug}%
  \BibitemOpen
  \bibfield  {author} {\bibinfo {author} {\bibfnamefont {K.}~\bibnamefont
  {Krishna}}, \bibinfo {author} {\bibfnamefont {A.}~\bibnamefont {Vijaykumar}},
  \bibinfo {author} {\bibfnamefont {A.}~\bibnamefont {Ganguly}}, \bibinfo
  {author} {\bibfnamefont {C.}~\bibnamefont {Talbot}}, \bibinfo {author}
  {\bibfnamefont {S.}~\bibnamefont {Biscoveanu}}, \bibinfo {author}
  {\bibfnamefont {R.~N.}\ \bibnamefont {George}}, \bibinfo {author}
  {\bibfnamefont {N.}~\bibnamefont {Williams}}, \ and\ \bibinfo {author}
  {\bibfnamefont {A.}~\bibnamefont {Zimmerman}},\ }\href@noop {} {\  (\bibinfo
  {year} {2023})},\ \Eprint {http://arxiv.org/abs/2312.06009} {arXiv:2312.06009
  [gr-qc]} \BibitemShut {NoStop}%
\bibitem [{\citenamefont {Narola}\ \emph {et~al.}(2024)\citenamefont {Narola},
  \citenamefont {Janquart}, \citenamefont {Meijer}, \citenamefont {Haris},\
  and\ \citenamefont {Van Den~Broeck}}]{Narola:2023men}%
  \BibitemOpen
  \bibfield  {author} {\bibinfo {author} {\bibfnamefont {H.}~\bibnamefont
  {Narola}}, \bibinfo {author} {\bibfnamefont {J.}~\bibnamefont {Janquart}},
  \bibinfo {author} {\bibfnamefont {Q.}~\bibnamefont {Meijer}}, \bibinfo
  {author} {\bibfnamefont {K.}~\bibnamefont {Haris}}, \ and\ \bibinfo {author}
  {\bibfnamefont {C.}~\bibnamefont {Van Den~Broeck}},\ }\href {\doibase
  10.1103/PhysRevD.110.084085} {\bibfield  {journal} {\bibinfo  {journal}
  {Phys. Rev. D}\ }\textbf {\bibinfo {volume} {110}},\ \bibinfo {pages}
  {084085} (\bibinfo {year} {2024})},\ \Eprint
  {http://arxiv.org/abs/2308.12140} {arXiv:2308.12140 [gr-qc]} \BibitemShut
  {NoStop}%
\bibitem [{\citenamefont {Vinciguerra}\ \emph {et~al.}(2017)\citenamefont
  {Vinciguerra}, \citenamefont {Veitch},\ and\ \citenamefont
  {Mandel}}]{Vinciguerra:2017ngf}%
  \BibitemOpen
  \bibfield  {author} {\bibinfo {author} {\bibfnamefont {S.}~\bibnamefont
  {Vinciguerra}}, \bibinfo {author} {\bibfnamefont {J.}~\bibnamefont {Veitch}},
  \ and\ \bibinfo {author} {\bibfnamefont {I.}~\bibnamefont {Mandel}},\ }\href
  {\doibase 10.1088/1361-6382/aa6d44} {\bibfield  {journal} {\bibinfo
  {journal} {Class. Quant. Grav.}\ }\textbf {\bibinfo {volume} {34}},\ \bibinfo
  {pages} {115006} (\bibinfo {year} {2017})},\ \Eprint
  {http://arxiv.org/abs/1703.02062} {arXiv:1703.02062 [gr-qc]} \BibitemShut
  {NoStop}%
\bibitem [{\citenamefont {Morisaki}(2021)}]{Morisaki:2021ngj}%
  \BibitemOpen
  \bibfield  {author} {\bibinfo {author} {\bibfnamefont {S.}~\bibnamefont
  {Morisaki}},\ }\href {\doibase 10.1103/PhysRevD.104.044062} {\bibfield
  {journal} {\bibinfo  {journal} {Phys. Rev. D}\ }\textbf {\bibinfo {volume}
  {104}},\ \bibinfo {pages} {044062} (\bibinfo {year} {2021})},\ \Eprint
  {http://arxiv.org/abs/2104.07813} {arXiv:2104.07813 [gr-qc]} \BibitemShut
  {NoStop}%
\bibitem [{\citenamefont {Islam}\ \emph {et~al.}(2022)\citenamefont {Islam},
  \citenamefont {Roulet},\ and\ \citenamefont {Venumadhav}}]{Islam:2022afg}%
  \BibitemOpen
  \bibfield  {author} {\bibinfo {author} {\bibfnamefont {T.}~\bibnamefont
  {Islam}}, \bibinfo {author} {\bibfnamefont {J.}~\bibnamefont {Roulet}}, \
  and\ \bibinfo {author} {\bibfnamefont {T.}~\bibnamefont {Venumadhav}},\
  }\href@noop {} {\  (\bibinfo {year} {2022})},\ \Eprint
  {http://arxiv.org/abs/2210.16278} {arXiv:2210.16278 [gr-qc]} \BibitemShut
  {NoStop}%
\bibitem [{\citenamefont {Roulet}\ \emph {et~al.}(2024)\citenamefont {Roulet},
  \citenamefont {Mushkin}, \citenamefont {Wadekar}, \citenamefont {Venumadhav},
  \citenamefont {Zackay},\ and\ \citenamefont {Zaldarriaga}}]{Roulet:2024hwz}%
  \BibitemOpen
  \bibfield  {author} {\bibinfo {author} {\bibfnamefont {J.}~\bibnamefont
  {Roulet}}, \bibinfo {author} {\bibfnamefont {J.}~\bibnamefont {Mushkin}},
  \bibinfo {author} {\bibfnamefont {D.}~\bibnamefont {Wadekar}}, \bibinfo
  {author} {\bibfnamefont {T.}~\bibnamefont {Venumadhav}}, \bibinfo {author}
  {\bibfnamefont {B.}~\bibnamefont {Zackay}}, \ and\ \bibinfo {author}
  {\bibfnamefont {M.}~\bibnamefont {Zaldarriaga}},\ }\href {\doibase
  10.1103/PhysRevD.110.044010} {\bibfield  {journal} {\bibinfo  {journal}
  {Phys. Rev. D}\ }\textbf {\bibinfo {volume} {110}},\ \bibinfo {pages}
  {044010} (\bibinfo {year} {2024})},\ \Eprint
  {http://arxiv.org/abs/2404.02435} {arXiv:2404.02435 [gr-qc]} \BibitemShut
  {NoStop}%
\bibitem [{\citenamefont {Nitz}(2025)}]{Nitz:2024nhj}%
  \BibitemOpen
  \bibfield  {author} {\bibinfo {author} {\bibfnamefont {A.~H.}\ \bibnamefont
  {Nitz}},\ }\href {\doibase 10.1103/rml9-qyw1} {\bibfield  {journal} {\bibinfo
   {journal} {Phys. Rev. D}\ }\textbf {\bibinfo {volume} {112}},\ \bibinfo
  {pages} {023032} (\bibinfo {year} {2025})},\ \Eprint
  {http://arxiv.org/abs/2410.05190} {arXiv:2410.05190 [astro-ph.IM]}
  \BibitemShut {NoStop}%
\bibitem [{\citenamefont {Mushkin}\ \emph {et~al.}(2025)\citenamefont
  {Mushkin}, \citenamefont {Roulet}, \citenamefont {Zackay}, \citenamefont
  {Venumadhav}, \citenamefont {Ivashtenko}, \citenamefont {Wadekar},
  \citenamefont {Mehta},\ and\ \citenamefont {Zaldarriaga}}]{Mushkin:2025yks}%
  \BibitemOpen
  \bibfield  {author} {\bibinfo {author} {\bibfnamefont {J.}~\bibnamefont
  {Mushkin}}, \bibinfo {author} {\bibfnamefont {J.}~\bibnamefont {Roulet}},
  \bibinfo {author} {\bibfnamefont {B.}~\bibnamefont {Zackay}}, \bibinfo
  {author} {\bibfnamefont {T.}~\bibnamefont {Venumadhav}}, \bibinfo {author}
  {\bibfnamefont {O.}~\bibnamefont {Ivashtenko}}, \bibinfo {author}
  {\bibfnamefont {D.}~\bibnamefont {Wadekar}}, \bibinfo {author} {\bibfnamefont
  {A.~K.}\ \bibnamefont {Mehta}}, \ and\ \bibinfo {author} {\bibfnamefont
  {M.}~\bibnamefont {Zaldarriaga}},\ }\href {\doibase 10.1103/vqj2-7qpz}
  {\bibfield  {journal} {\bibinfo  {journal} {Phys. Rev. D}\ }\textbf {\bibinfo
  {volume} {112}},\ \bibinfo {pages} {104025} (\bibinfo {year} {2025})},\
  \Eprint {http://arxiv.org/abs/2507.16022} {arXiv:2507.16022 [gr-qc]}
  \BibitemShut {NoStop}%
\bibitem [{\citenamefont {Pathak}\ \emph {et~al.}(2023)\citenamefont {Pathak},
  \citenamefont {Reza},\ and\ \citenamefont {Sengupta}}]{Pathak:2022iar}%
  \BibitemOpen
  \bibfield  {author} {\bibinfo {author} {\bibfnamefont {L.}~\bibnamefont
  {Pathak}}, \bibinfo {author} {\bibfnamefont {A.}~\bibnamefont {Reza}}, \ and\
  \bibinfo {author} {\bibfnamefont {A.~S.}\ \bibnamefont {Sengupta}},\ }\href
  {\doibase 10.1103/PhysRevD.108.064055} {\bibfield  {journal} {\bibinfo
  {journal} {Phys. Rev. D}\ }\textbf {\bibinfo {volume} {108}},\ \bibinfo
  {pages} {064055} (\bibinfo {year} {2023})},\ \Eprint
  {http://arxiv.org/abs/2210.02706} {arXiv:2210.02706 [gr-qc]} \BibitemShut
  {NoStop}%
\bibitem [{\citenamefont {Pathak}\ \emph {et~al.}(2024)\citenamefont {Pathak},
  \citenamefont {Munishwar}, \citenamefont {Reza},\ and\ \citenamefont
  {Sengupta}}]{Pathak:2023ixb}%
  \BibitemOpen
  \bibfield  {author} {\bibinfo {author} {\bibfnamefont {L.}~\bibnamefont
  {Pathak}}, \bibinfo {author} {\bibfnamefont {S.}~\bibnamefont {Munishwar}},
  \bibinfo {author} {\bibfnamefont {A.}~\bibnamefont {Reza}}, \ and\ \bibinfo
  {author} {\bibfnamefont {A.~S.}\ \bibnamefont {Sengupta}},\ }\href {\doibase
  10.1103/PhysRevD.109.024053} {\bibfield  {journal} {\bibinfo  {journal}
  {Phys. Rev. D}\ }\textbf {\bibinfo {volume} {109}},\ \bibinfo {pages}
  {024053} (\bibinfo {year} {2024})},\ \Eprint
  {http://arxiv.org/abs/2309.07012} {arXiv:2309.07012 [gr-qc]} \BibitemShut
  {NoStop}%
\bibitem [{\citenamefont {Sharma}\ \emph {et~al.}(2026)\citenamefont {Sharma},
  \citenamefont {Pathak}, \citenamefont {Roy},\ and\ \citenamefont
  {Sengupta}}]{Sharma:2025uva}%
  \BibitemOpen
  \bibfield  {author} {\bibinfo {author} {\bibfnamefont {A.}~\bibnamefont
  {Sharma}}, \bibinfo {author} {\bibfnamefont {L.}~\bibnamefont {Pathak}},
  \bibinfo {author} {\bibfnamefont {S.}~\bibnamefont {Roy}}, \ and\ \bibinfo
  {author} {\bibfnamefont {A.~S.}\ \bibnamefont {Sengupta}},\ }\href {\doibase
  10.1103/9xck-m23j} {\bibfield  {journal} {\bibinfo  {journal} {Phys. Rev. D}\
  }\textbf {\bibinfo {volume} {114}},\ \bibinfo {pages} {044043} (\bibinfo
  {year} {2026})},\ \Eprint {http://arxiv.org/abs/2508.04172} {arXiv:2508.04172
  [gr-qc]} \BibitemShut {NoStop}%
\bibitem [{\citenamefont {Cranmer}\ \emph {et~al.}(2020)\citenamefont
  {Cranmer}, \citenamefont {Brehmer},\ and\ \citenamefont
  {Louppe}}]{Cranmer:2019eaq}%
  \BibitemOpen
  \bibfield  {author} {\bibinfo {author} {\bibfnamefont {K.}~\bibnamefont
  {Cranmer}}, \bibinfo {author} {\bibfnamefont {J.}~\bibnamefont {Brehmer}}, \
  and\ \bibinfo {author} {\bibfnamefont {G.}~\bibnamefont {Louppe}},\ }\href
  {\doibase 10.1073/pnas.1912789117} {\bibfield  {journal} {\bibinfo  {journal}
  {Proc. Nat. Acad. Sci.}\ }\textbf {\bibinfo {volume} {117}},\ \bibinfo
  {pages} {30055} (\bibinfo {year} {2020})},\ \Eprint
  {http://arxiv.org/abs/1911.01429} {arXiv:1911.01429 [stat.ML]} \BibitemShut
  {NoStop}%
\bibitem [{\citenamefont {Deistler}\ \emph {et~al.}(2025)\citenamefont
  {Deistler}, \citenamefont {Boelts}, \citenamefont {Steinbach}, \citenamefont
  {Moss}, \citenamefont {Moreau}, \citenamefont {Gloeckler}, \citenamefont
  {Rodrigues}, \citenamefont {Linhart}, \citenamefont {Lappalainen},
  \citenamefont {Miller}, \citenamefont {Gonçalves}, \citenamefont
  {Lueckmann}, \citenamefont {Schröder},\ and\ \citenamefont
  {Macke}}]{sbireview}%
  \BibitemOpen
  \bibfield  {author} {\bibinfo {author} {\bibfnamefont {M.}~\bibnamefont
  {Deistler}}, \bibinfo {author} {\bibfnamefont {J.}~\bibnamefont {Boelts}},
  \bibinfo {author} {\bibfnamefont {P.}~\bibnamefont {Steinbach}}, \bibinfo
  {author} {\bibfnamefont {G.}~\bibnamefont {Moss}}, \bibinfo {author}
  {\bibfnamefont {T.}~\bibnamefont {Moreau}}, \bibinfo {author} {\bibfnamefont
  {M.}~\bibnamefont {Gloeckler}}, \bibinfo {author} {\bibfnamefont {P.~L.~C.}\
  \bibnamefont {Rodrigues}}, \bibinfo {author} {\bibfnamefont {J.}~\bibnamefont
  {Linhart}}, \bibinfo {author} {\bibfnamefont {J.~K.}\ \bibnamefont
  {Lappalainen}}, \bibinfo {author} {\bibfnamefont {B.~K.}\ \bibnamefont
  {Miller}}, \bibinfo {author} {\bibfnamefont {P.~J.}\ \bibnamefont
  {Gonçalves}}, \bibinfo {author} {\bibfnamefont {J.-M.}\ \bibnamefont
  {Lueckmann}}, \bibinfo {author} {\bibfnamefont {C.}~\bibnamefont
  {Schröder}}, \ and\ \bibinfo {author} {\bibfnamefont {J.~H.}\ \bibnamefont
  {Macke}},\ }\href@noop {} {\enquote {\bibinfo {title} {{Simulation-Based
  Inference: A Practical Guide}},}\ } (\bibinfo {year} {2025}),\ \Eprint
  {http://arxiv.org/abs/2508.12939} {arXiv:2508.12939 [stat.ML]} \BibitemShut
  {NoStop}%
\bibitem [{\citenamefont {Gabbard}\ \emph {et~al.}(2022)\citenamefont
  {Gabbard}, \citenamefont {Messenger}, \citenamefont {Heng}, \citenamefont
  {Tonolini},\ and\ \citenamefont {Murray-Smith}}]{Gabbard:2019rde}%
  \BibitemOpen
  \bibfield  {author} {\bibinfo {author} {\bibfnamefont {H.}~\bibnamefont
  {Gabbard}}, \bibinfo {author} {\bibfnamefont {C.}~\bibnamefont {Messenger}},
  \bibinfo {author} {\bibfnamefont {I.~S.}\ \bibnamefont {Heng}}, \bibinfo
  {author} {\bibfnamefont {F.}~\bibnamefont {Tonolini}}, \ and\ \bibinfo
  {author} {\bibfnamefont {R.}~\bibnamefont {Murray-Smith}},\ }\href {\doibase
  10.1038/s41567-021-01425-7} {\bibfield  {journal} {\bibinfo  {journal}
  {Nature Phys.}\ }\textbf {\bibinfo {volume} {18}},\ \bibinfo {pages} {112}
  (\bibinfo {year} {2022})},\ \Eprint {http://arxiv.org/abs/1909.06296}
  {arXiv:1909.06296 [astro-ph.IM]} \BibitemShut {NoStop}%
\bibitem [{\citenamefont {Bhardwaj}\ \emph {et~al.}(2023)\citenamefont
  {Bhardwaj}, \citenamefont {Alvey}, \citenamefont {Miller}, \citenamefont
  {Nissanke},\ and\ \citenamefont {Weniger}}]{Bhardwaj:2023xph}%
  \BibitemOpen
  \bibfield  {author} {\bibinfo {author} {\bibfnamefont {U.}~\bibnamefont
  {Bhardwaj}}, \bibinfo {author} {\bibfnamefont {J.}~\bibnamefont {Alvey}},
  \bibinfo {author} {\bibfnamefont {B.~K.}\ \bibnamefont {Miller}}, \bibinfo
  {author} {\bibfnamefont {S.}~\bibnamefont {Nissanke}}, \ and\ \bibinfo
  {author} {\bibfnamefont {C.}~\bibnamefont {Weniger}},\ }\href {\doibase
  10.1103/PhysRevD.108.042004} {\bibfield  {journal} {\bibinfo  {journal}
  {Phys. Rev. D}\ }\textbf {\bibinfo {volume} {108}},\ \bibinfo {pages}
  {042004} (\bibinfo {year} {2023})},\ \Eprint
  {http://arxiv.org/abs/2304.02035} {arXiv:2304.02035 [gr-qc]} \BibitemShut
  {NoStop}%
\bibitem [{\citenamefont {Chatterjee}\ \emph {et~al.}(2024)\citenamefont
  {Chatterjee} \emph {et~al.}}]{Chatterjee:2024pbj}%
  \BibitemOpen
  \bibfield  {author} {\bibinfo {author} {\bibfnamefont {D.}~\bibnamefont
  {Chatterjee}} \emph {et~al.},\ }\href {\doibase 10.1088/2632-2153/ad8982}
  {\bibfield  {journal} {\bibinfo  {journal} {Mach. Learn. Sci. Tech.}\
  }\textbf {\bibinfo {volume} {5}},\ \bibinfo {pages} {045030} (\bibinfo {year}
  {2024})},\ \Eprint {http://arxiv.org/abs/2407.19048} {arXiv:2407.19048
  [gr-qc]} \BibitemShut {NoStop}%
\bibitem [{\citenamefont {Roulet}\ \emph {et~al.}(2026)\citenamefont {Roulet},
  \citenamefont {Crisostomi}, \citenamefont {Thomas},\ and\ \citenamefont
  {Chatziioannou}}]{Roulet:2026mzz}%
  \BibitemOpen
  \bibfield  {author} {\bibinfo {author} {\bibfnamefont {J.}~\bibnamefont
  {Roulet}}, \bibinfo {author} {\bibfnamefont {M.}~\bibnamefont {Crisostomi}},
  \bibinfo {author} {\bibfnamefont {L.~M.}\ \bibnamefont {Thomas}}, \ and\
  \bibinfo {author} {\bibfnamefont {K.}~\bibnamefont {Chatziioannou}},\ }\href
  {\doibase 10.1103/2l59-vly4} {\bibfield  {journal} {\bibinfo  {journal}
  {Phys. Rev. D}\ }\textbf {\bibinfo {volume} {114}},\ \bibinfo {pages}
  {024080} (\bibinfo {year} {2026})},\ \Eprint
  {http://arxiv.org/abs/2604.08897} {arXiv:2604.08897 [gr-qc]} \BibitemShut
  {NoStop}%
\bibitem [{\citenamefont {Green}\ \emph {et~al.}(2020)\citenamefont {Green},
  \citenamefont {Simpson},\ and\ \citenamefont {Gair}}]{Green:2020hst}%
  \BibitemOpen
  \bibfield  {author} {\bibinfo {author} {\bibfnamefont {S.~R.}\ \bibnamefont
  {Green}}, \bibinfo {author} {\bibfnamefont {C.}~\bibnamefont {Simpson}}, \
  and\ \bibinfo {author} {\bibfnamefont {J.}~\bibnamefont {Gair}},\ }\href
  {\doibase 10.1103/PhysRevD.102.104057} {\bibfield  {journal} {\bibinfo
  {journal} {Phys. Rev. D}\ }\textbf {\bibinfo {volume} {102}},\ \bibinfo
  {pages} {104057} (\bibinfo {year} {2020})},\ \Eprint
  {http://arxiv.org/abs/2002.07656} {arXiv:2002.07656 [astro-ph.IM]}
  \BibitemShut {NoStop}%
\bibitem [{\citenamefont {Green}\ and\ \citenamefont
  {Gair}(2021)}]{Green:2020dnx}%
  \BibitemOpen
  \bibfield  {author} {\bibinfo {author} {\bibfnamefont {S.~R.}\ \bibnamefont
  {Green}}\ and\ \bibinfo {author} {\bibfnamefont {J.}~\bibnamefont {Gair}},\
  }\href {\doibase 10.1088/2632-2153/abfaed} {\bibfield  {journal} {\bibinfo
  {journal} {Mach. Learn. Sci. Tech.}\ }\textbf {\bibinfo {volume} {2}},\
  \bibinfo {pages} {03LT01} (\bibinfo {year} {2021})},\ \Eprint
  {http://arxiv.org/abs/2008.03312} {arXiv:2008.03312 [astro-ph.IM]}
  \BibitemShut {NoStop}%
\bibitem [{\citenamefont {Dax}\ \emph {et~al.}(2021{\natexlab{a}})\citenamefont
  {Dax}, \citenamefont {Green}, \citenamefont {Gair}, \citenamefont {Macke},
  \citenamefont {Buonanno},\ and\ \citenamefont {Sch{\"o}lkopf}}]{Dax:2021tsq}%
  \BibitemOpen
  \bibfield  {author} {\bibinfo {author} {\bibfnamefont {M.}~\bibnamefont
  {Dax}}, \bibinfo {author} {\bibfnamefont {S.~R.}\ \bibnamefont {Green}},
  \bibinfo {author} {\bibfnamefont {J.}~\bibnamefont {Gair}}, \bibinfo {author}
  {\bibfnamefont {J.~H.}\ \bibnamefont {Macke}}, \bibinfo {author}
  {\bibfnamefont {A.}~\bibnamefont {Buonanno}}, \ and\ \bibinfo {author}
  {\bibfnamefont {B.}~\bibnamefont {Sch{\"o}lkopf}},\ }\href {\doibase
  10.1103/PhysRevLett.127.241103} {\bibfield  {journal} {\bibinfo  {journal}
  {Phys. Rev. Lett.}\ }\textbf {\bibinfo {volume} {127}},\ \bibinfo {pages}
  {241103} (\bibinfo {year} {2021}{\natexlab{a}})},\ \Eprint
  {http://arxiv.org/abs/2106.12594} {arXiv:2106.12594 [gr-qc]} \BibitemShut
  {NoStop}%
\bibitem [{\citenamefont {Dax}\ \emph {et~al.}(2021{\natexlab{b}})\citenamefont
  {Dax}, \citenamefont {Green}, \citenamefont {Gair}, \citenamefont {Deistler},
  \citenamefont {Sch{\"o}lkopf},\ and\ \citenamefont {Macke}}]{Dax:2021myb}%
  \BibitemOpen
  \bibfield  {author} {\bibinfo {author} {\bibfnamefont {M.}~\bibnamefont
  {Dax}}, \bibinfo {author} {\bibfnamefont {S.~R.}\ \bibnamefont {Green}},
  \bibinfo {author} {\bibfnamefont {J.}~\bibnamefont {Gair}}, \bibinfo {author}
  {\bibfnamefont {M.}~\bibnamefont {Deistler}}, \bibinfo {author}
  {\bibfnamefont {B.}~\bibnamefont {Sch{\"o}lkopf}}, \ and\ \bibinfo {author}
  {\bibfnamefont {J.~H.}\ \bibnamefont {Macke}},\ }\href@noop {} {\  (\bibinfo
  {year} {2021}{\natexlab{b}})},\ \Eprint {http://arxiv.org/abs/2111.13139}
  {arXiv:2111.13139 [cs.LG]} \BibitemShut {NoStop}%
\bibitem [{\citenamefont {Dax}\ \emph {et~al.}(2023)\citenamefont {Dax},
  \citenamefont {Green}, \citenamefont {Gair}, \citenamefont {P{\"u}rrer},
  \citenamefont {Wildberger}, \citenamefont {Macke}, \citenamefont {Buonanno},\
  and\ \citenamefont {Sch{\"o}lkopf}}]{Dax:2022pxd}%
  \BibitemOpen
  \bibfield  {author} {\bibinfo {author} {\bibfnamefont {M.}~\bibnamefont
  {Dax}}, \bibinfo {author} {\bibfnamefont {S.~R.}\ \bibnamefont {Green}},
  \bibinfo {author} {\bibfnamefont {J.}~\bibnamefont {Gair}}, \bibinfo {author}
  {\bibfnamefont {M.}~\bibnamefont {P{\"u}rrer}}, \bibinfo {author}
  {\bibfnamefont {J.}~\bibnamefont {Wildberger}}, \bibinfo {author}
  {\bibfnamefont {J.~H.}\ \bibnamefont {Macke}}, \bibinfo {author}
  {\bibfnamefont {A.}~\bibnamefont {Buonanno}}, \ and\ \bibinfo {author}
  {\bibfnamefont {B.}~\bibnamefont {Sch{\"o}lkopf}},\ }\href {\doibase
  10.1103/PhysRevLett.130.171403} {\bibfield  {journal} {\bibinfo  {journal}
  {Phys. Rev. Lett.}\ }\textbf {\bibinfo {volume} {130}},\ \bibinfo {pages}
  {171403} (\bibinfo {year} {2023})},\ \Eprint
  {http://arxiv.org/abs/2210.05686} {arXiv:2210.05686 [gr-qc]} \BibitemShut
  {NoStop}%
\bibitem [{\citenamefont {Wildberger}\ \emph {et~al.}(2023)\citenamefont
  {Wildberger}, \citenamefont {Dax}, \citenamefont {Green}, \citenamefont
  {Gair}, \citenamefont {P{\"u}rrer}, \citenamefont {Macke}, \citenamefont
  {Buonanno},\ and\ \citenamefont {Sch{\"o}lkopf}}]{Wildberger:2022agw}%
  \BibitemOpen
  \bibfield  {author} {\bibinfo {author} {\bibfnamefont {J.}~\bibnamefont
  {Wildberger}}, \bibinfo {author} {\bibfnamefont {M.}~\bibnamefont {Dax}},
  \bibinfo {author} {\bibfnamefont {S.~R.}\ \bibnamefont {Green}}, \bibinfo
  {author} {\bibfnamefont {J.}~\bibnamefont {Gair}}, \bibinfo {author}
  {\bibfnamefont {M.}~\bibnamefont {P{\"u}rrer}}, \bibinfo {author}
  {\bibfnamefont {J.~H.}\ \bibnamefont {Macke}}, \bibinfo {author}
  {\bibfnamefont {A.}~\bibnamefont {Buonanno}}, \ and\ \bibinfo {author}
  {\bibfnamefont {B.}~\bibnamefont {Sch{\"o}lkopf}},\ }\href {\doibase
  10.1103/PhysRevD.107.084046} {\bibfield  {journal} {\bibinfo  {journal}
  {Phys. Rev. D}\ }\textbf {\bibinfo {volume} {107}},\ \bibinfo {pages}
  {084046} (\bibinfo {year} {2023})},\ \Eprint
  {http://arxiv.org/abs/2211.08801} {arXiv:2211.08801 [gr-qc]} \BibitemShut
  {NoStop}%
\bibitem [{\citenamefont {Dax}\ \emph {et~al.}(2025)\citenamefont {Dax},
  \citenamefont {Green}, \citenamefont {Gair}, \citenamefont {Gupte},
  \citenamefont {P{\"u}rrer}, \citenamefont {Raymond}, \citenamefont
  {Wildberger}, \citenamefont {Macke}, \citenamefont {Buonanno},\ and\
  \citenamefont {Sch{\"o}lkopf}}]{Dax:2024mcn}%
  \BibitemOpen
  \bibfield  {author} {\bibinfo {author} {\bibfnamefont {M.}~\bibnamefont
  {Dax}}, \bibinfo {author} {\bibfnamefont {S.~R.}\ \bibnamefont {Green}},
  \bibinfo {author} {\bibfnamefont {J.}~\bibnamefont {Gair}}, \bibinfo {author}
  {\bibfnamefont {N.}~\bibnamefont {Gupte}}, \bibinfo {author} {\bibfnamefont
  {M.}~\bibnamefont {P{\"u}rrer}}, \bibinfo {author} {\bibfnamefont
  {V.}~\bibnamefont {Raymond}}, \bibinfo {author} {\bibfnamefont
  {J.}~\bibnamefont {Wildberger}}, \bibinfo {author} {\bibfnamefont {J.~H.}\
  \bibnamefont {Macke}}, \bibinfo {author} {\bibfnamefont {A.}~\bibnamefont
  {Buonanno}}, \ and\ \bibinfo {author} {\bibfnamefont {B.}~\bibnamefont
  {Sch{\"o}lkopf}},\ }\href {\doibase 10.1038/s41586-025-08593-z} {\bibfield
  {journal} {\bibinfo  {journal} {Nature}\ }\textbf {\bibinfo {volume} {639}},\
  \bibinfo {pages} {49} (\bibinfo {year} {2025})},\ \Eprint
  {http://arxiv.org/abs/2407.09602} {arXiv:2407.09602 [gr-qc]} \BibitemShut
  {NoStop}%
\bibitem [{\citenamefont {Kofler}\ \emph {et~al.}(2026)\citenamefont {Kofler},
  \citenamefont {Dax}, \citenamefont {Green}, \citenamefont {Wildberger},
  \citenamefont {Gupte}, \citenamefont {Macke}, \citenamefont {Gair},
  \citenamefont {Buonanno},\ and\ \citenamefont
  {Sch{\"o}lkopf}}]{Kofler:2025dux}%
  \BibitemOpen
  \bibfield  {author} {\bibinfo {author} {\bibfnamefont {A.}~\bibnamefont
  {Kofler}}, \bibinfo {author} {\bibfnamefont {M.}~\bibnamefont {Dax}},
  \bibinfo {author} {\bibfnamefont {S.~R.}\ \bibnamefont {Green}}, \bibinfo
  {author} {\bibfnamefont {J.}~\bibnamefont {Wildberger}}, \bibinfo {author}
  {\bibfnamefont {N.}~\bibnamefont {Gupte}}, \bibinfo {author} {\bibfnamefont
  {J.~H.}\ \bibnamefont {Macke}}, \bibinfo {author} {\bibfnamefont
  {J.}~\bibnamefont {Gair}}, \bibinfo {author} {\bibfnamefont {A.}~\bibnamefont
  {Buonanno}}, \ and\ \bibinfo {author} {\bibfnamefont {B.}~\bibnamefont
  {Sch{\"o}lkopf}},\ }\href {\doibase 10.1103/n3ld-b4wv} {\bibfield  {journal}
  {\bibinfo  {journal} {Phys. Rev. Lett.}\ }\textbf {\bibinfo {volume} {136}},\
  \bibinfo {pages} {251401} (\bibinfo {year} {2026})},\ \Eprint
  {http://arxiv.org/abs/2512.02968} {arXiv:2512.02968 [gr-qc]} \BibitemShut
  {NoStop}%
\bibitem [{\citenamefont {Abac}\ \emph
  {et~al.}(2026{\natexlab{g}})\citenamefont {Abac} \emph
  {et~al.}}]{LIGOScientific:2026ifv}%
  \BibitemOpen
  \bibfield  {author} {\bibinfo {author} {\bibfnamefont {A.~G.}\ \bibnamefont
  {Abac}} \emph {et~al.} (\bibinfo {collaboration} {LIGO Scientific, Virgo,
  KAGRA}),\ }\href@noop {} {\  (\bibinfo {year} {2026}{\natexlab{g}})},\
  \Eprint {http://arxiv.org/abs/2605.27224} {arXiv:2605.27224 [gr-qc]}
  \BibitemShut {NoStop}%
\bibitem [{\citenamefont {Legin}\ \emph {et~al.}(2025)\citenamefont {Legin},
  \citenamefont {Isi}, \citenamefont {Wong}, \citenamefont {Hezaveh},\ and\
  \citenamefont {Perreault-Levasseur}}]{Legin:2024gid}%
  \BibitemOpen
  \bibfield  {author} {\bibinfo {author} {\bibfnamefont {R.}~\bibnamefont
  {Legin}}, \bibinfo {author} {\bibfnamefont {M.}~\bibnamefont {Isi}}, \bibinfo
  {author} {\bibfnamefont {K.~W.~K.}\ \bibnamefont {Wong}}, \bibinfo {author}
  {\bibfnamefont {Y.}~\bibnamefont {Hezaveh}}, \ and\ \bibinfo {author}
  {\bibfnamefont {L.}~\bibnamefont {Perreault-Levasseur}},\ }\href {\doibase
  10.3847/2041-8213/add681} {\bibfield  {journal} {\bibinfo  {journal}
  {Astrophys. J. Lett.}\ }\textbf {\bibinfo {volume} {985}},\ \bibinfo {pages}
  {L46} (\bibinfo {year} {2025})},\ \Eprint {http://arxiv.org/abs/2410.19956}
  {arXiv:2410.19956 [astro-ph.IM]} \BibitemShut {NoStop}%
\bibitem [{\citenamefont {Emma}\ and\ \citenamefont
  {Ashton}(2026)}]{Emma:2026urt}%
  \BibitemOpen
  \bibfield  {author} {\bibinfo {author} {\bibfnamefont {M.}~\bibnamefont
  {Emma}}\ and\ \bibinfo {author} {\bibfnamefont {G.}~\bibnamefont {Ashton}},\
  }\href {\doibase 10.1103/f5df-cxyg} {\bibfield  {journal} {\bibinfo
  {journal} {Phys. Rev. D}\ }\textbf {\bibinfo {volume} {113}},\ \bibinfo
  {pages} {124064} (\bibinfo {year} {2026})},\ \Eprint
  {http://arxiv.org/abs/2601.13857} {arXiv:2601.13857 [gr-qc]} \BibitemShut
  {NoStop}%
\bibitem [{\citenamefont {Payne}\ \emph {et~al.}(2020)\citenamefont {Payne},
  \citenamefont {Talbot}, \citenamefont {Lasky}, \citenamefont {Thrane},\ and\
  \citenamefont {Kissel}}]{Payne:2020myg}%
  \BibitemOpen
  \bibfield  {author} {\bibinfo {author} {\bibfnamefont {E.}~\bibnamefont
  {Payne}}, \bibinfo {author} {\bibfnamefont {C.}~\bibnamefont {Talbot}},
  \bibinfo {author} {\bibfnamefont {P.~D.}\ \bibnamefont {Lasky}}, \bibinfo
  {author} {\bibfnamefont {E.}~\bibnamefont {Thrane}}, \ and\ \bibinfo {author}
  {\bibfnamefont {J.~S.}\ \bibnamefont {Kissel}},\ }\href {\doibase
  10.1103/PhysRevD.102.122004} {\bibfield  {journal} {\bibinfo  {journal}
  {Phys. Rev. D}\ }\textbf {\bibinfo {volume} {102}},\ \bibinfo {pages}
  {122004} (\bibinfo {year} {2020})},\ \Eprint
  {http://arxiv.org/abs/2009.10193} {arXiv:2009.10193 [astro-ph.IM]}
  \BibitemShut {NoStop}%
\bibitem [{\citenamefont {Wysocki}\ \emph {et~al.}(2019)\citenamefont
  {Wysocki}, \citenamefont {O'Shaughnessy}, \citenamefont {Lange},\ and\
  \citenamefont {Fang}}]{Wysocki:2019grj}%
  \BibitemOpen
  \bibfield  {author} {\bibinfo {author} {\bibfnamefont {D.}~\bibnamefont
  {Wysocki}}, \bibinfo {author} {\bibfnamefont {R.}~\bibnamefont
  {O'Shaughnessy}}, \bibinfo {author} {\bibfnamefont {J.}~\bibnamefont
  {Lange}}, \ and\ \bibinfo {author} {\bibfnamefont {Y.-L.~L.}\ \bibnamefont
  {Fang}},\ }\href {\doibase 10.1103/PhysRevD.99.084026} {\bibfield  {journal}
  {\bibinfo  {journal} {Phys. Rev. D}\ }\textbf {\bibinfo {volume} {99}},\
  \bibinfo {pages} {084026} (\bibinfo {year} {2019})},\ \Eprint
  {http://arxiv.org/abs/1902.04934} {arXiv:1902.04934 [astro-ph.IM]}
  \BibitemShut {NoStop}%
\bibitem [{\citenamefont {Talbot}\ \emph {et~al.}(2019)\citenamefont {Talbot},
  \citenamefont {Smith}, \citenamefont {Thrane},\ and\ \citenamefont
  {Poole}}]{Talbot:2019okv}%
  \BibitemOpen
  \bibfield  {author} {\bibinfo {author} {\bibfnamefont {C.}~\bibnamefont
  {Talbot}}, \bibinfo {author} {\bibfnamefont {R.}~\bibnamefont {Smith}},
  \bibinfo {author} {\bibfnamefont {E.}~\bibnamefont {Thrane}}, \ and\ \bibinfo
  {author} {\bibfnamefont {G.~B.}\ \bibnamefont {Poole}},\ }\href {\doibase
  10.1103/PhysRevD.100.043030} {\bibfield  {journal} {\bibinfo  {journal}
  {Phys. Rev. D}\ }\textbf {\bibinfo {volume} {100}},\ \bibinfo {pages}
  {043030} (\bibinfo {year} {2019})},\ \Eprint
  {http://arxiv.org/abs/1904.02863} {arXiv:1904.02863 [astro-ph.IM]}
  \BibitemShut {NoStop}%
\bibitem [{\citenamefont {Edwards}\ \emph {et~al.}(2024)\citenamefont
  {Edwards}, \citenamefont {Wong}, \citenamefont {Lam}, \citenamefont {Coogan},
  \citenamefont {Foreman-Mackey}, \citenamefont {Isi},\ and\ \citenamefont
  {Zimmerman}}]{Edwards:2023sak}%
  \BibitemOpen
  \bibfield  {author} {\bibinfo {author} {\bibfnamefont {T.~D.~P.}\
  \bibnamefont {Edwards}}, \bibinfo {author} {\bibfnamefont {K.~W.~K.}\
  \bibnamefont {Wong}}, \bibinfo {author} {\bibfnamefont {K.~K.~H.}\
  \bibnamefont {Lam}}, \bibinfo {author} {\bibfnamefont {A.}~\bibnamefont
  {Coogan}}, \bibinfo {author} {\bibfnamefont {D.}~\bibnamefont
  {Foreman-Mackey}}, \bibinfo {author} {\bibfnamefont {M.}~\bibnamefont {Isi}},
  \ and\ \bibinfo {author} {\bibfnamefont {A.}~\bibnamefont {Zimmerman}},\
  }\href {\doibase 10.1103/PhysRevD.110.064028} {\bibfield  {journal} {\bibinfo
   {journal} {Phys. Rev. D}\ }\textbf {\bibinfo {volume} {110}},\ \bibinfo
  {pages} {064028} (\bibinfo {year} {2024})},\ \Eprint
  {http://arxiv.org/abs/2302.05329} {arXiv:2302.05329 [astro-ph.IM]}
  \BibitemShut {NoStop}%
\bibitem [{\citenamefont {Chan}\ \emph {et~al.}(2026)\citenamefont {Chan} \emph
  {et~al.}}]{Chan:2026tlx}%
  \BibitemOpen
  \bibfield  {author} {\bibinfo {author} {\bibfnamefont {R.}~\bibnamefont
  {Chan}} \emph {et~al.},\ }\href@noop {} {\  (\bibinfo {year} {2026})},\
  \Eprint {http://arxiv.org/abs/2612.26995} {arXiv:2612.26995 [gr-qc]}
  \BibitemShut {NoStop}%
\bibitem [{\citenamefont {Wong}\ \emph {et~al.}(2023)\citenamefont {Wong},
  \citenamefont {Isi},\ and\ \citenamefont {Edwards}}]{Wong:2023lgb}%
  \BibitemOpen
  \bibfield  {author} {\bibinfo {author} {\bibfnamefont {K.~W.~K.}\
  \bibnamefont {Wong}}, \bibinfo {author} {\bibfnamefont {M.}~\bibnamefont
  {Isi}}, \ and\ \bibinfo {author} {\bibfnamefont {T.~D.~P.}\ \bibnamefont
  {Edwards}},\ }\href {\doibase 10.3847/1538-4357/acf5cd} {\bibfield  {journal}
  {\bibinfo  {journal} {Astrophys. J.}\ }\textbf {\bibinfo {volume} {958}},\
  \bibinfo {pages} {129} (\bibinfo {year} {2023})},\ \Eprint
  {http://arxiv.org/abs/2302.05333} {arXiv:2302.05333 [astro-ph.IM]}
  \BibitemShut {NoStop}%
\bibitem [{\citenamefont {Wouters}\ \emph {et~al.}(2024)\citenamefont
  {Wouters}, \citenamefont {Pang}, \citenamefont {Dietrich},\ and\
  \citenamefont {Van Den~Broeck}}]{Wouters:2024oxj}%
  \BibitemOpen
  \bibfield  {author} {\bibinfo {author} {\bibfnamefont {T.}~\bibnamefont
  {Wouters}}, \bibinfo {author} {\bibfnamefont {P.~T.~H.}\ \bibnamefont
  {Pang}}, \bibinfo {author} {\bibfnamefont {T.}~\bibnamefont {Dietrich}}, \
  and\ \bibinfo {author} {\bibfnamefont {C.}~\bibnamefont {Van Den~Broeck}},\
  }\href {\doibase 10.1103/PhysRevD.110.083033} {\bibfield  {journal} {\bibinfo
   {journal} {Phys. Rev. D}\ }\textbf {\bibinfo {volume} {110}},\ \bibinfo
  {pages} {083033} (\bibinfo {year} {2024})},\ \Eprint
  {http://arxiv.org/abs/2404.11397} {arXiv:2404.11397 [astro-ph.IM]}
  \BibitemShut {NoStop}%
\bibitem [{\citenamefont {Prathaban}\ \emph
  {et~al.}(2025{\natexlab{a}})\citenamefont {Prathaban}, \citenamefont
  {Yallup}, \citenamefont {Alvey}, \citenamefont {Yang}, \citenamefont
  {Templeton},\ and\ \citenamefont {Handley}}]{Prathaban:2025qgg}%
  \BibitemOpen
  \bibfield  {author} {\bibinfo {author} {\bibfnamefont {M.}~\bibnamefont
  {Prathaban}}, \bibinfo {author} {\bibfnamefont {D.}~\bibnamefont {Yallup}},
  \bibinfo {author} {\bibfnamefont {J.}~\bibnamefont {Alvey}}, \bibinfo
  {author} {\bibfnamefont {M.}~\bibnamefont {Yang}}, \bibinfo {author}
  {\bibfnamefont {W.}~\bibnamefont {Templeton}}, \ and\ \bibinfo {author}
  {\bibfnamefont {W.}~\bibnamefont {Handley}},\ }\href@noop {} {\  (\bibinfo
  {year} {2025}{\natexlab{a}})},\ \Eprint {http://arxiv.org/abs/2509.04336}
  {arXiv:2509.04336 [gr-qc]} \BibitemShut {NoStop}%
\bibitem [{\citenamefont {Lin}\ \emph {et~al.}(2026)\citenamefont {Lin},
  \citenamefont {Heynen}, \citenamefont {Wright}, \citenamefont {Ng},
  \citenamefont {Van Den~Broeck},\ and\ \citenamefont
  {Janquart}}]{Lin:2026igb}%
  \BibitemOpen
  \bibfield  {author} {\bibinfo {author} {\bibfnamefont {Z.}~\bibnamefont
  {Lin}}, \bibinfo {author} {\bibfnamefont {J.}~\bibnamefont {Heynen}},
  \bibinfo {author} {\bibfnamefont {M.}~\bibnamefont {Wright}}, \bibinfo
  {author} {\bibfnamefont {T.~C.~K.}\ \bibnamefont {Ng}}, \bibinfo {author}
  {\bibfnamefont {C.}~\bibnamefont {Van Den~Broeck}}, \ and\ \bibinfo {author}
  {\bibfnamefont {J.}~\bibnamefont {Janquart}},\ }\href@noop {} {\  (\bibinfo
  {year} {2026})},\ \Eprint {http://arxiv.org/abs/2610.26619} {arXiv:2610.26619
  [gr-qc]} \BibitemShut {NoStop}%
\bibitem [{\citenamefont {Yallup}\ \emph
  {et~al.}(2026{\natexlab{a}})\citenamefont {Yallup}, \citenamefont {Kroupa},\
  and\ \citenamefont {Handley}}]{Yallup:2026wnr}%
  \BibitemOpen
  \bibfield  {author} {\bibinfo {author} {\bibfnamefont {D.}~\bibnamefont
  {Yallup}}, \bibinfo {author} {\bibfnamefont {N.}~\bibnamefont {Kroupa}}, \
  and\ \bibinfo {author} {\bibfnamefont {W.}~\bibnamefont {Handley}},\
  }\href@noop {} {\  (\bibinfo {year} {2026}{\natexlab{a}})},\ \Eprint
  {http://arxiv.org/abs/2601.23252} {arXiv:2601.23252 [stat.CO]} \BibitemShut
  {NoStop}%
\bibitem [{\citenamefont {P{\"u}rrer}\ \emph {et~al.}(2026)\citenamefont
  {P{\"u}rrer}, \citenamefont {Girish}, \citenamefont {Thomas}, \citenamefont
  {Field},\ and\ \citenamefont {Varma}}]{Purrer:2026wgp}%
  \BibitemOpen
  \bibfield  {author} {\bibinfo {author} {\bibfnamefont {M.}~\bibnamefont
  {P{\"u}rrer}}, \bibinfo {author} {\bibfnamefont {A.}~\bibnamefont {Girish}},
  \bibinfo {author} {\bibfnamefont {L.~M.}\ \bibnamefont {Thomas}}, \bibinfo
  {author} {\bibfnamefont {S.~E.}\ \bibnamefont {Field}}, \ and\ \bibinfo
  {author} {\bibfnamefont {V.}~\bibnamefont {Varma}},\ }\href@noop {} {\
  (\bibinfo {year} {2026})},\ \Eprint {http://arxiv.org/abs/2607.24960}
  {arXiv:2607.24960 [gr-qc]} \BibitemShut {NoStop}%
\bibitem [{\citenamefont {Mascioli}\ \emph {et~al.}(2026)\citenamefont
  {Mascioli} \emph {et~al.}}]{Mascioli:2026uzi}%
  \BibitemOpen
  \bibfield  {author} {\bibinfo {author} {\bibfnamefont {A.~F.}\ \bibnamefont
  {Mascioli}} \emph {et~al.},\ }\href@noop {} {\  (\bibinfo {year} {2026})},\
  \Eprint {http://arxiv.org/abs/2609.31118} {arXiv:2609.31118 [gr-qc]}
  \BibitemShut {NoStop}%
\bibitem [{\citenamefont {Ng}\ \emph {et~al.}(2026)\citenamefont {Ng} \emph
  {et~al.}}]{Ng:2026msf}%
  \BibitemOpen
  \bibfield  {author} {\bibinfo {author} {\bibfnamefont {T.~C.~K.}\
  \bibnamefont {Ng}} \emph {et~al.},\ }\href@noop {} {\  (\bibinfo {year}
  {2026})},\ \Eprint {http://arxiv.org/abs/2612.06190} {arXiv:2612.06190
  [gr-qc]} \BibitemShut {NoStop}%
\bibitem [{\citenamefont {Prathaban}\ \emph
  {et~al.}(2025{\natexlab{b}})\citenamefont {Prathaban}, \citenamefont
  {Bevins},\ and\ \citenamefont {Handley}}]{Prathaban:2024rmu}%
  \BibitemOpen
  \bibfield  {author} {\bibinfo {author} {\bibfnamefont {M.}~\bibnamefont
  {Prathaban}}, \bibinfo {author} {\bibfnamefont {H.}~\bibnamefont {Bevins}}, \
  and\ \bibinfo {author} {\bibfnamefont {W.}~\bibnamefont {Handley}},\ }\href
  {\doibase 10.1093/mnras/staf962} {\bibfield  {journal} {\bibinfo  {journal}
  {Mon. Not. Roy. Astron. Soc.}\ }\textbf {\bibinfo {volume} {541}},\ \bibinfo
  {pages} {200} (\bibinfo {year} {2025}{\natexlab{b}})},\ \Eprint
  {http://arxiv.org/abs/2411.17663} {arXiv:2411.17663 [astro-ph.IM]}
  \BibitemShut {NoStop}%
\bibitem [{\citenamefont {Williams}\ \emph {et~al.}(2025)\citenamefont
  {Williams}, \citenamefont {Karamanis}, \citenamefont {Luo},\ and\
  \citenamefont {Seljak}}]{Williams:2025szm}%
  \BibitemOpen
  \bibfield  {author} {\bibinfo {author} {\bibfnamefont {M.~J.}\ \bibnamefont
  {Williams}}, \bibinfo {author} {\bibfnamefont {M.}~\bibnamefont {Karamanis}},
  \bibinfo {author} {\bibfnamefont {Y.}~\bibnamefont {Luo}}, \ and\ \bibinfo
  {author} {\bibfnamefont {U.}~\bibnamefont {Seljak}},\ }\href {\doibase
  10.1093/mnras/staf1458} {\bibfield  {journal} {\bibinfo  {journal} {Mon. Not.
  Roy. Astron. Soc.}\ }\textbf {\bibinfo {volume} {543}},\ \bibinfo {pages}
  {1479} (\bibinfo {year} {2025})},\ \Eprint {http://arxiv.org/abs/2506.18977}
  {arXiv:2506.18977 [astro-ph.IM]} \BibitemShut {NoStop}%
\bibitem [{\citenamefont {Prathaban}\ \emph {et~al.}(2026)\citenamefont
  {Prathaban}, \citenamefont {Hoy},\ and\ \citenamefont
  {Williams}}]{Prathaban:2026kft}%
  \BibitemOpen
  \bibfield  {author} {\bibinfo {author} {\bibfnamefont {M.}~\bibnamefont
  {Prathaban}}, \bibinfo {author} {\bibfnamefont {C.}~\bibnamefont {Hoy}}, \
  and\ \bibinfo {author} {\bibfnamefont {M.~J.}\ \bibnamefont {Williams}},\
  }\href {\doibase 10.1103/pncs-9zd5} {\bibfield  {journal} {\bibinfo
  {journal} {Phys. Rev. D}\ }\textbf {\bibinfo {volume} {114}},\ \bibinfo
  {pages} {063034} (\bibinfo {year} {2026})},\ \Eprint
  {http://arxiv.org/abs/2601.21630} {arXiv:2601.21630 [gr-qc]} \BibitemShut
  {NoStop}%
\bibitem [{\citenamefont {Demasi}\ \emph {et~al.}(2026)\citenamefont {Demasi}
  \emph {et~al.}}]{Demasi:2026ltw}%
  \BibitemOpen
  \bibfield  {author} {\bibinfo {author} {\bibfnamefont {G.}~\bibnamefont
  {Demasi}} \emph {et~al.},\ }\href {\doibase 10.1140/epjc/s10052-026-15840-8}
  {\bibfield  {journal} {\bibinfo  {journal} {Eur. Phys. J. C}\ }\textbf
  {\bibinfo {volume} {86}},\ \bibinfo {pages} {686} (\bibinfo {year} {2026})},\
  \Eprint {http://arxiv.org/abs/2601.02336} {arXiv:2601.02336 [gr-qc]}
  \BibitemShut {NoStop}%
\bibitem [{\citenamefont {Yallup}(2026)}]{Yallup2026swig}%
  \BibitemOpen
  \bibfield  {author} {\bibinfo {author} {\bibfnamefont {D.}~\bibnamefont
  {Yallup}},\ }\href@noop {} {\enquote {\bibinfo {title} {{Nested Sampling with
  Slice-within-Gibbs: Efficient Evidence Calculation for Hierarchical Bayesian
  Models}},}\ } (\bibinfo {year} {2026}),\ \Eprint
  {http://arxiv.org/abs/2602.17414} {arXiv:2602.17414 [stat.CO]} \BibitemShut
  {NoStop}%
\bibitem [{\citenamefont {Yallup}\ \emph
  {et~al.}(2026{\natexlab{b}})\citenamefont {Yallup}, \citenamefont
  {Prathaban}, \citenamefont {Alvey}, \citenamefont {Ng}, \citenamefont
  {Wouters}, \citenamefont {Sarin},\ and\ \citenamefont
  {Handley}}]{Yallup:2026nqc}%
  \BibitemOpen
  \bibfield  {author} {\bibinfo {author} {\bibfnamefont {D.}~\bibnamefont
  {Yallup}}, \bibinfo {author} {\bibfnamefont {M.}~\bibnamefont {Prathaban}},
  \bibinfo {author} {\bibfnamefont {J.}~\bibnamefont {Alvey}}, \bibinfo
  {author} {\bibfnamefont {T.~C.~K.}\ \bibnamefont {Ng}}, \bibinfo {author}
  {\bibfnamefont {T.}~\bibnamefont {Wouters}}, \bibinfo {author} {\bibfnamefont
  {N.}~\bibnamefont {Sarin}}, \ and\ \bibinfo {author} {\bibfnamefont
  {W.}~\bibnamefont {Handley}},\ }\href@noop {} {\  (\bibinfo {year}
  {2026}{\natexlab{b}})},\ \Eprint {http://arxiv.org/abs/2607.28265}
  {arXiv:2607.28265 [gr-qc]} \BibitemShut {NoStop}%
\bibitem [{\citenamefont {Roulet}\ \emph {et~al.}(2022)\citenamefont {Roulet},
  \citenamefont {Olsen}, \citenamefont {Mushkin}, \citenamefont {Islam},
  \citenamefont {Venumadhav}, \citenamefont {Zackay},\ and\ \citenamefont
  {Zaldarriaga}}]{Roulet:2022kot}%
  \BibitemOpen
  \bibfield  {author} {\bibinfo {author} {\bibfnamefont {J.}~\bibnamefont
  {Roulet}}, \bibinfo {author} {\bibfnamefont {S.}~\bibnamefont {Olsen}},
  \bibinfo {author} {\bibfnamefont {J.}~\bibnamefont {Mushkin}}, \bibinfo
  {author} {\bibfnamefont {T.}~\bibnamefont {Islam}}, \bibinfo {author}
  {\bibfnamefont {T.}~\bibnamefont {Venumadhav}}, \bibinfo {author}
  {\bibfnamefont {B.}~\bibnamefont {Zackay}}, \ and\ \bibinfo {author}
  {\bibfnamefont {M.}~\bibnamefont {Zaldarriaga}},\ }\href {\doibase
  10.1103/PhysRevD.106.123015} {\bibfield  {journal} {\bibinfo  {journal}
  {Phys. Rev. D}\ }\textbf {\bibinfo {volume} {106}},\ \bibinfo {pages}
  {123015} (\bibinfo {year} {2022})},\ \Eprint
  {http://arxiv.org/abs/2207.03508} {arXiv:2207.03508 [gr-qc]} \BibitemShut
  {NoStop}%
\bibitem [{\citenamefont {Amdahl}(1967)}]{Amdahl:1967validity}%
  \BibitemOpen
  \bibfield  {author} {\bibinfo {author} {\bibfnamefont {G.~M.}\ \bibnamefont
  {Amdahl}},\ }in\ \href {\doibase 10.1145/1465482.1465560} {\emph {\bibinfo
  {booktitle} {Proceedings of the April 18-20, 1967, spring joint computer
  conference on - AFIPS ’67 (Spring)}}},\ \bibinfo {series and number} {AFIPS
  ’67 (Spring)}\ (\bibinfo  {publisher} {ACM Press},\ \bibinfo {year}
  {1967})\ p.\ \bibinfo {pages} {483}\BibitemShut {NoStop}%
\bibitem [{\citenamefont {Husa}\ \emph {et~al.}(2016)\citenamefont {Husa},
  \citenamefont {Khan}, \citenamefont {Hannam}, \citenamefont {P{\"u}rrer},
  \citenamefont {Ohme}, \citenamefont {Jim{\'e}nez~Forteza},\ and\
  \citenamefont {Boh{\'e}}}]{Husa:2015iqa}%
  \BibitemOpen
  \bibfield  {author} {\bibinfo {author} {\bibfnamefont {S.}~\bibnamefont
  {Husa}}, \bibinfo {author} {\bibfnamefont {S.}~\bibnamefont {Khan}}, \bibinfo
  {author} {\bibfnamefont {M.}~\bibnamefont {Hannam}}, \bibinfo {author}
  {\bibfnamefont {M.}~\bibnamefont {P{\"u}rrer}}, \bibinfo {author}
  {\bibfnamefont {F.}~\bibnamefont {Ohme}}, \bibinfo {author} {\bibfnamefont
  {X.}~\bibnamefont {Jim{\'e}nez~Forteza}}, \ and\ \bibinfo {author}
  {\bibfnamefont {A.}~\bibnamefont {Boh{\'e}}},\ }\href {\doibase
  10.1103/PhysRevD.93.044006} {\bibfield  {journal} {\bibinfo  {journal} {Phys.
  Rev. D}\ }\textbf {\bibinfo {volume} {93}},\ \bibinfo {pages} {044006}
  (\bibinfo {year} {2016})},\ \Eprint {http://arxiv.org/abs/1508.07250}
  {arXiv:1508.07250 [gr-qc]} \BibitemShut {NoStop}%
\bibitem [{\citenamefont {Khan}\ \emph {et~al.}(2016)\citenamefont {Khan},
  \citenamefont {Husa}, \citenamefont {Hannam}, \citenamefont {Ohme},
  \citenamefont {P{\"u}rrer}, \citenamefont {Jim{\'e}nez~Forteza},\ and\
  \citenamefont {Boh{\'e}}}]{Khan:2015jqa}%
  \BibitemOpen
  \bibfield  {author} {\bibinfo {author} {\bibfnamefont {S.}~\bibnamefont
  {Khan}}, \bibinfo {author} {\bibfnamefont {S.}~\bibnamefont {Husa}}, \bibinfo
  {author} {\bibfnamefont {M.}~\bibnamefont {Hannam}}, \bibinfo {author}
  {\bibfnamefont {F.}~\bibnamefont {Ohme}}, \bibinfo {author} {\bibfnamefont
  {M.}~\bibnamefont {P{\"u}rrer}}, \bibinfo {author} {\bibfnamefont
  {X.}~\bibnamefont {Jim{\'e}nez~Forteza}}, \ and\ \bibinfo {author}
  {\bibfnamefont {A.}~\bibnamefont {Boh{\'e}}},\ }\href {\doibase
  10.1103/PhysRevD.93.044007} {\bibfield  {journal} {\bibinfo  {journal} {Phys.
  Rev. D}\ }\textbf {\bibinfo {volume} {93}},\ \bibinfo {pages} {044007}
  (\bibinfo {year} {2016})},\ \Eprint {http://arxiv.org/abs/1508.07253}
  {arXiv:1508.07253 [gr-qc]} \BibitemShut {NoStop}%
\bibitem [{\citenamefont {Pratten}\ \emph {et~al.}(2020)\citenamefont
  {Pratten}, \citenamefont {Husa}, \citenamefont {Garcia-Quiros}, \citenamefont
  {Colleoni}, \citenamefont {Ramos-Buades}, \citenamefont {Estelles},\ and\
  \citenamefont {Jaume}}]{Pratten:2020fqn}%
  \BibitemOpen
  \bibfield  {author} {\bibinfo {author} {\bibfnamefont {G.}~\bibnamefont
  {Pratten}}, \bibinfo {author} {\bibfnamefont {S.}~\bibnamefont {Husa}},
  \bibinfo {author} {\bibfnamefont {C.}~\bibnamefont {Garcia-Quiros}}, \bibinfo
  {author} {\bibfnamefont {M.}~\bibnamefont {Colleoni}}, \bibinfo {author}
  {\bibfnamefont {A.}~\bibnamefont {Ramos-Buades}}, \bibinfo {author}
  {\bibfnamefont {H.}~\bibnamefont {Estelles}}, \ and\ \bibinfo {author}
  {\bibfnamefont {R.}~\bibnamefont {Jaume}},\ }\href {\doibase
  10.1103/PhysRevD.102.064001} {\bibfield  {journal} {\bibinfo  {journal}
  {Phys. Rev. D}\ }\textbf {\bibinfo {volume} {102}},\ \bibinfo {pages}
  {064001} (\bibinfo {year} {2020})},\ \Eprint
  {http://arxiv.org/abs/2001.11412} {arXiv:2001.11412 [gr-qc]} \BibitemShut
  {NoStop}%
\bibitem [{\citenamefont {Garc{\'\i}a-Quir{\'o}s}\ \emph
  {et~al.}(2020)\citenamefont {Garc{\'\i}a-Quir{\'o}s}, \citenamefont
  {Colleoni}, \citenamefont {Husa}, \citenamefont {Estell{\'e}s}, \citenamefont
  {Pratten}, \citenamefont {Ramos-Buades}, \citenamefont {Mateu-Lucena},\ and\
  \citenamefont {Jaume}}]{Garcia-Quiros:2020qpx}%
  \BibitemOpen
  \bibfield  {author} {\bibinfo {author} {\bibfnamefont {C.}~\bibnamefont
  {Garc{\'\i}a-Quir{\'o}s}}, \bibinfo {author} {\bibfnamefont {M.}~\bibnamefont
  {Colleoni}}, \bibinfo {author} {\bibfnamefont {S.}~\bibnamefont {Husa}},
  \bibinfo {author} {\bibfnamefont {H.}~\bibnamefont {Estell{\'e}s}}, \bibinfo
  {author} {\bibfnamefont {G.}~\bibnamefont {Pratten}}, \bibinfo {author}
  {\bibfnamefont {A.}~\bibnamefont {Ramos-Buades}}, \bibinfo {author}
  {\bibfnamefont {M.}~\bibnamefont {Mateu-Lucena}}, \ and\ \bibinfo {author}
  {\bibfnamefont {R.}~\bibnamefont {Jaume}},\ }\href {\doibase
  10.1103/PhysRevD.102.064002} {\bibfield  {journal} {\bibinfo  {journal}
  {Phys. Rev. D}\ }\textbf {\bibinfo {volume} {102}},\ \bibinfo {pages}
  {064002} (\bibinfo {year} {2020})},\ \Eprint
  {http://arxiv.org/abs/2001.10914} {arXiv:2001.10914 [gr-qc]} \BibitemShut
  {NoStop}%
\bibitem [{\citenamefont {Pratten}\ \emph {et~al.}(2021)\citenamefont {Pratten}
  \emph {et~al.}}]{Pratten:2020ceb}%
  \BibitemOpen
  \bibfield  {author} {\bibinfo {author} {\bibfnamefont {G.}~\bibnamefont
  {Pratten}} \emph {et~al.},\ }\href {\doibase 10.1103/PhysRevD.103.104056}
  {\bibfield  {journal} {\bibinfo  {journal} {Phys. Rev. D}\ }\textbf {\bibinfo
  {volume} {103}},\ \bibinfo {pages} {104056} (\bibinfo {year} {2021})},\
  \Eprint {http://arxiv.org/abs/2004.06503} {arXiv:2004.06503 [gr-qc]}
  \BibitemShut {NoStop}%
\bibitem [{\citenamefont {Tamogashev}\ \emph {et~al.}(2026)\citenamefont
  {Tamogashev}, \citenamefont {Choi}, \citenamefont {Carter}, \citenamefont
  {Elvira}, \citenamefont {Beaupr{\'e}},\ and\ \citenamefont
  {Whitammer}}]{tamogashev2026generalised}%
  \BibitemOpen
  \bibfield  {author} {\bibinfo {author} {\bibfnamefont {K.}~\bibnamefont
  {Tamogashev}}, \bibinfo {author} {\bibfnamefont {S.}~\bibnamefont {Choi}},
  \bibinfo {author} {\bibfnamefont {A.}~\bibnamefont {Carter}}, \bibinfo
  {author} {\bibfnamefont {V.}~\bibnamefont {Elvira}}, \bibinfo {author}
  {\bibfnamefont {A.~D.}\ \bibnamefont {Beaupr{\'e}}}, \ and\ \bibinfo {author}
  {\bibfnamefont {E.~S.}\ \bibnamefont {Whitammer}},\ }in\ \href
  {https://openreview.net/forum?id=9d4AhuXMQz} {\emph {\bibinfo {booktitle}
  {ICML 2026 Workshop on Structured Probabilistic Inference {\&} Generative
  Modeling}}}\ (\bibinfo {year} {2026})\BibitemShut {NoStop}%
\bibitem [{\citenamefont {Sarin}\ and\ \citenamefont
  {Alvey}(2026)}]{Sarin:2026ytb}%
  \BibitemOpen
  \bibfield  {author} {\bibinfo {author} {\bibfnamefont {N.}~\bibnamefont
  {Sarin}}\ and\ \bibinfo {author} {\bibfnamefont {J.}~\bibnamefont {Alvey}},\
  }\href@noop {} {\  (\bibinfo {year} {2026})},\ \Eprint
  {http://arxiv.org/abs/2612.25627} {arXiv:2612.25627 [gr-qc]} \BibitemShut
  {NoStop}%
\bibitem [{\citenamefont {Neal}(2003)}]{Neal2003_slice}%
  \BibitemOpen
  \bibfield  {author} {\bibinfo {author} {\bibfnamefont {R.~M.}\ \bibnamefont
  {Neal}},\ }\href {\doibase 10.1214/aos/1056562461} {\bibfield  {journal}
  {\bibinfo  {journal} {The Annals of Statistics}\ }\textbf {\bibinfo {volume}
  {31}},\ \bibinfo {pages} {705–767} (\bibinfo {year} {2003})}\BibitemShut
  {NoStop}%
\bibitem [{\citenamefont {Dance}\ \emph {et~al.}(2025)\citenamefont {Dance},
  \citenamefont {Glaser}, \citenamefont {Orbanz},\ and\ \citenamefont
  {Adams}}]{Dance:2025efficiently}%
  \BibitemOpen
  \bibfield  {author} {\bibinfo {author} {\bibfnamefont {H.}~\bibnamefont
  {Dance}}, \bibinfo {author} {\bibfnamefont {P.}~\bibnamefont {Glaser}},
  \bibinfo {author} {\bibfnamefont {P.}~\bibnamefont {Orbanz}}, \ and\ \bibinfo
  {author} {\bibfnamefont {R.}~\bibnamefont {Adams}},\ }\href@noop {} {\enquote
  {\bibinfo {title} {{Efficiently Vectorized MCMC on Modern Accelerators}},}\ }
  (\bibinfo {year} {2025}),\ \Eprint {http://arxiv.org/abs/2503.17405}
  {arXiv:2503.17405 [cs.MS]} \BibitemShut {NoStop}%
\bibitem [{\citenamefont {Brockwell}(2006)}]{Brockwell:2006parallel}%
  \BibitemOpen
  \bibfield  {author} {\bibinfo {author} {\bibfnamefont {A.~E.}\ \bibnamefont
  {Brockwell}},\ }\href {\doibase 10.1198/106186006x100579} {\bibfield
  {journal} {\bibinfo  {journal} {Journal of Computational and Graphical
  Statistics}\ }\textbf {\bibinfo {volume} {15}},\ \bibinfo {pages} {246–261}
  (\bibinfo {year} {2006})}\BibitemShut {NoStop}%
\bibitem [{\citenamefont {Leviathan}\ \emph {et~al.}(2022)\citenamefont
  {Leviathan}, \citenamefont {Kalman},\ and\ \citenamefont
  {Matias}}]{Leviathan:2022fast}%
  \BibitemOpen
  \bibfield  {author} {\bibinfo {author} {\bibfnamefont {Y.}~\bibnamefont
  {Leviathan}}, \bibinfo {author} {\bibfnamefont {M.}~\bibnamefont {Kalman}}, \
  and\ \bibinfo {author} {\bibfnamefont {Y.}~\bibnamefont {Matias}},\
  }\href@noop {} {\enquote {\bibinfo {title} {{Fast Inference from Transformers
  via Speculative Decoding}},}\ } (\bibinfo {year} {2022}),\ \Eprint
  {http://arxiv.org/abs/2211.17192} {arXiv:2211.17192 [cs.LG]} \BibitemShut
  {NoStop}%
\bibitem [{\citenamefont {Berry}\ \emph {et~al.}(2026)\citenamefont {Berry},
  \citenamefont {Handley}, \citenamefont {Hahn},\ and\ \citenamefont
  {Sch{\"o}neberg}}]{Berry:2026dzf}%
  \BibitemOpen
  \bibfield  {author} {\bibinfo {author} {\bibfnamefont {L.}~\bibnamefont
  {Berry}}, \bibinfo {author} {\bibfnamefont {W.}~\bibnamefont {Handley}},
  \bibinfo {author} {\bibfnamefont {O.}~\bibnamefont {Hahn}}, \ and\ \bibinfo
  {author} {\bibfnamefont {N.}~\bibnamefont {Sch{\"o}neberg}},\ }\href@noop {}
  {\  (\bibinfo {year} {2026})},\ \Eprint {http://arxiv.org/abs/2609.35661}
  {arXiv:2609.35661 [astro-ph.IM]} \BibitemShut {NoStop}%
\bibitem [{\citenamefont {Katz}\ \emph {et~al.}(2025)\citenamefont {Katz},
  \citenamefont {Karnesis}, \citenamefont {Korsakova}, \citenamefont {Gair},\
  and\ \citenamefont {Stergioulas}}]{Katz:2024oqg}%
  \BibitemOpen
  \bibfield  {author} {\bibinfo {author} {\bibfnamefont {M.~L.}\ \bibnamefont
  {Katz}}, \bibinfo {author} {\bibfnamefont {N.}~\bibnamefont {Karnesis}},
  \bibinfo {author} {\bibfnamefont {N.}~\bibnamefont {Korsakova}}, \bibinfo
  {author} {\bibfnamefont {J.~R.}\ \bibnamefont {Gair}}, \ and\ \bibinfo
  {author} {\bibfnamefont {N.}~\bibnamefont {Stergioulas}},\ }\href {\doibase
  10.1103/PhysRevD.111.024060} {\bibfield  {journal} {\bibinfo  {journal}
  {Phys. Rev. D}\ }\textbf {\bibinfo {volume} {111}},\ \bibinfo {pages}
  {024060} (\bibinfo {year} {2025})},\ \Eprint
  {http://arxiv.org/abs/2405.04690} {arXiv:2405.04690 [gr-qc]} \BibitemShut
  {NoStop}%
\bibitem [{\citenamefont {Abbott}\ \emph
  {et~al.}(2016{\natexlab{c}})\citenamefont {Abbott} \emph
  {et~al.}}]{LIGOScientific:2016aoc}%
  \BibitemOpen
  \bibfield  {author} {\bibinfo {author} {\bibfnamefont {B.~P.}\ \bibnamefont
  {Abbott}} \emph {et~al.} (\bibinfo {collaboration} {LIGO Scientific,
  Virgo}),\ }\href {\doibase 10.1103/PhysRevLett.116.061102} {\bibfield
  {journal} {\bibinfo  {journal} {Phys. Rev. Lett.}\ }\textbf {\bibinfo
  {volume} {116}},\ \bibinfo {pages} {061102} (\bibinfo {year}
  {2016}{\natexlab{c}})},\ \Eprint {http://arxiv.org/abs/1602.03837}
  {arXiv:1602.03837 [gr-qc]} \BibitemShut {NoStop}%
\bibitem [{\citenamefont {Abbott}\ \emph
  {et~al.}(2016{\natexlab{d}})\citenamefont {Abbott} \emph
  {et~al.}}]{LIGOScientific:2016vlm}%
  \BibitemOpen
  \bibfield  {author} {\bibinfo {author} {\bibfnamefont {B.~P.}\ \bibnamefont
  {Abbott}} \emph {et~al.} (\bibinfo {collaboration} {LIGO Scientific,
  Virgo}),\ }\href {\doibase 10.1103/PhysRevLett.116.241102} {\bibfield
  {journal} {\bibinfo  {journal} {Phys. Rev. Lett.}\ }\textbf {\bibinfo
  {volume} {116}},\ \bibinfo {pages} {241102} (\bibinfo {year}
  {2016}{\natexlab{d}})},\ \Eprint {http://arxiv.org/abs/1602.03840}
  {arXiv:1602.03840 [gr-qc]} \BibitemShut {NoStop}%
\bibitem [{\citenamefont {Dietrich}\ \emph {et~al.}(2019)\citenamefont
  {Dietrich}, \citenamefont {Samajdar}, \citenamefont {Khan}, \citenamefont
  {Johnson-McDaniel}, \citenamefont {Dudi},\ and\ \citenamefont
  {Tichy}}]{Dietrich:2019kaq}%
  \BibitemOpen
  \bibfield  {author} {\bibinfo {author} {\bibfnamefont {T.}~\bibnamefont
  {Dietrich}}, \bibinfo {author} {\bibfnamefont {A.}~\bibnamefont {Samajdar}},
  \bibinfo {author} {\bibfnamefont {S.}~\bibnamefont {Khan}}, \bibinfo {author}
  {\bibfnamefont {N.~K.}\ \bibnamefont {Johnson-McDaniel}}, \bibinfo {author}
  {\bibfnamefont {R.}~\bibnamefont {Dudi}}, \ and\ \bibinfo {author}
  {\bibfnamefont {W.}~\bibnamefont {Tichy}},\ }\href {\doibase
  10.1103/PhysRevD.100.044003} {\bibfield  {journal} {\bibinfo  {journal}
  {Phys. Rev. D}\ }\textbf {\bibinfo {volume} {100}},\ \bibinfo {pages}
  {044003} (\bibinfo {year} {2019})},\ \Eprint
  {http://arxiv.org/abs/1905.06011} {arXiv:1905.06011 [gr-qc]} \BibitemShut
  {NoStop}%
\bibitem [{\citenamefont {Abbott}\ \emph
  {et~al.}(2017{\natexlab{b}})\citenamefont {Abbott} \emph
  {et~al.}}]{LIGOScientific:2017vwq}%
  \BibitemOpen
  \bibfield  {author} {\bibinfo {author} {\bibfnamefont {B.~P.}\ \bibnamefont
  {Abbott}} \emph {et~al.} (\bibinfo {collaboration} {LIGO Scientific,
  Virgo}),\ }\href {\doibase 10.1103/PhysRevLett.119.161101} {\bibfield
  {journal} {\bibinfo  {journal} {Phys. Rev. Lett.}\ }\textbf {\bibinfo
  {volume} {119}},\ \bibinfo {pages} {161101} (\bibinfo {year}
  {2017}{\natexlab{b}})},\ \Eprint {http://arxiv.org/abs/1710.05832}
  {arXiv:1710.05832 [gr-qc]} \BibitemShut {NoStop}%
\bibitem [{\citenamefont {Bradbury}\ \emph {et~al.}(2018)\citenamefont
  {Bradbury}, \citenamefont {Frostig}, \citenamefont {Hawkins}, \citenamefont
  {Johnson}, \citenamefont {Leary}, \citenamefont {Maclaurin}, \citenamefont
  {Necula}, \citenamefont {Paszke}, \citenamefont {Vander{P}las}, \citenamefont
  {Wanderman-{M}ilne},\ and\ \citenamefont {Zhang}}]{jax2018github}%
  \BibitemOpen
  \bibfield  {author} {\bibinfo {author} {\bibfnamefont {J.}~\bibnamefont
  {Bradbury}}, \bibinfo {author} {\bibfnamefont {R.}~\bibnamefont {Frostig}},
  \bibinfo {author} {\bibfnamefont {P.}~\bibnamefont {Hawkins}}, \bibinfo
  {author} {\bibfnamefont {M.~J.}\ \bibnamefont {Johnson}}, \bibinfo {author}
  {\bibfnamefont {C.}~\bibnamefont {Leary}}, \bibinfo {author} {\bibfnamefont
  {D.}~\bibnamefont {Maclaurin}}, \bibinfo {author} {\bibfnamefont
  {G.}~\bibnamefont {Necula}}, \bibinfo {author} {\bibfnamefont
  {A.}~\bibnamefont {Paszke}}, \bibinfo {author} {\bibfnamefont
  {J.}~\bibnamefont {Vander{P}las}}, \bibinfo {author} {\bibfnamefont
  {S.}~\bibnamefont {Wanderman-{M}ilne}}, \ and\ \bibinfo {author}
  {\bibfnamefont {Q.}~\bibnamefont {Zhang}},\ }\href
  {http://github.com/google/jax} {\enquote {\bibinfo {title} {{JAX}: composable
  transformations of {P}ython+{N}um{P}y programs},}\ } (\bibinfo {year}
  {2018})\BibitemShut {NoStop}%
\bibitem [{\citenamefont {Cabezas}\ \emph {et~al.}(2024)\citenamefont
  {Cabezas}, \citenamefont {Corenflos}, \citenamefont {Lao}, \citenamefont
  {Louf}, \citenamefont {Carnec}, \citenamefont {Chaudhari}, \citenamefont
  {Cohn-Gordon}, \citenamefont {Coullon}, \citenamefont {Deng}, \citenamefont
  {Duffield}, \citenamefont {Durán-Martín}, \citenamefont {Elantkowski},
  \citenamefont {Foreman-Mackey}, \citenamefont {Gregori}, \citenamefont
  {Iguaran}, \citenamefont {Kumar}, \citenamefont {Lysy}, \citenamefont
  {Murphy}, \citenamefont {Orduz}, \citenamefont {Patel}, \citenamefont
  {Wang},\ and\ \citenamefont {Zinkov}}]{cabezas2024blackjax}%
  \BibitemOpen
  \bibfield  {author} {\bibinfo {author} {\bibfnamefont {A.}~\bibnamefont
  {Cabezas}}, \bibinfo {author} {\bibfnamefont {A.}~\bibnamefont {Corenflos}},
  \bibinfo {author} {\bibfnamefont {J.}~\bibnamefont {Lao}}, \bibinfo {author}
  {\bibfnamefont {R.}~\bibnamefont {Louf}}, \bibinfo {author} {\bibfnamefont
  {A.}~\bibnamefont {Carnec}}, \bibinfo {author} {\bibfnamefont
  {K.}~\bibnamefont {Chaudhari}}, \bibinfo {author} {\bibfnamefont
  {R.}~\bibnamefont {Cohn-Gordon}}, \bibinfo {author} {\bibfnamefont
  {J.}~\bibnamefont {Coullon}}, \bibinfo {author} {\bibfnamefont
  {W.}~\bibnamefont {Deng}}, \bibinfo {author} {\bibfnamefont {S.}~\bibnamefont
  {Duffield}}, \bibinfo {author} {\bibfnamefont {G.}~\bibnamefont
  {Durán-Martín}}, \bibinfo {author} {\bibfnamefont {M.}~\bibnamefont
  {Elantkowski}}, \bibinfo {author} {\bibfnamefont {D.}~\bibnamefont
  {Foreman-Mackey}}, \bibinfo {author} {\bibfnamefont {M.}~\bibnamefont
  {Gregori}}, \bibinfo {author} {\bibfnamefont {C.}~\bibnamefont {Iguaran}},
  \bibinfo {author} {\bibfnamefont {R.}~\bibnamefont {Kumar}}, \bibinfo
  {author} {\bibfnamefont {M.}~\bibnamefont {Lysy}}, \bibinfo {author}
  {\bibfnamefont {K.}~\bibnamefont {Murphy}}, \bibinfo {author} {\bibfnamefont
  {J.~C.}\ \bibnamefont {Orduz}}, \bibinfo {author} {\bibfnamefont
  {K.}~\bibnamefont {Patel}}, \bibinfo {author} {\bibfnamefont
  {X.}~\bibnamefont {Wang}}, \ and\ \bibinfo {author} {\bibfnamefont
  {R.}~\bibnamefont {Zinkov}},\ }\href@noop {} {\enquote {\bibinfo {title}
  {{BlackJAX: Composable Bayesian inference in JAX}},}\ } (\bibinfo {year}
  {2024}),\ \Eprint {http://arxiv.org/abs/2402.10797} {arXiv:2402.10797
  [cs.MS]} \BibitemShut {NoStop}%
\bibitem [{\citenamefont {Yallup}\ \emph {et~al.}(2025)\citenamefont {Yallup},
  \citenamefont {Prathaban}, \citenamefont {Alvey},\ and\ \citenamefont
  {Handley}}]{Yallup:2025sty}%
  \BibitemOpen
  \bibfield  {author} {\bibinfo {author} {\bibfnamefont {D.}~\bibnamefont
  {Yallup}}, \bibinfo {author} {\bibfnamefont {M.}~\bibnamefont {Prathaban}},
  \bibinfo {author} {\bibfnamefont {J.}~\bibnamefont {Alvey}}, \ and\ \bibinfo
  {author} {\bibfnamefont {W.}~\bibnamefont {Handley}},\ }in\ \href@noop {}
  {\emph {\bibinfo {booktitle} {{2nd European AI for Fundamental Physics
  Conference}}}}\ (\bibinfo {year} {2025})\ \Eprint
  {http://arxiv.org/abs/2509.24949} {arXiv:2509.24949 [astro-ph.IM]}
  \BibitemShut {NoStop}%
\bibitem [{\citenamefont {Storn}\ and\ \citenamefont
  {Price}(1997)}]{Storn:1997uea}%
  \BibitemOpen
  \bibfield  {author} {\bibinfo {author} {\bibfnamefont {R.}~\bibnamefont
  {Storn}}\ and\ \bibinfo {author} {\bibfnamefont {K.}~\bibnamefont {Price}},\
  }\href {\doibase 10.1023/A:1008202821328} {\bibfield  {journal} {\bibinfo
  {journal} {J. Global Optim.}\ }\textbf {\bibinfo {volume} {11}},\ \bibinfo
  {pages} {341} (\bibinfo {year} {1997})}\BibitemShut {NoStop}%
\bibitem [{\citenamefont {Braak}(2006)}]{DE2}%
  \BibitemOpen
  \bibfield  {author} {\bibinfo {author} {\bibfnamefont {C.~J. F.~T.}\
  \bibnamefont {Braak}},\ }\href {\doibase 10.1007/s11222-006-8769-1}
  {\bibfield  {journal} {\bibinfo  {journal} {Statistics and Computing}\
  }\textbf {\bibinfo {volume} {16}},\ \bibinfo {pages} {239–249} (\bibinfo
  {year} {2006})}\BibitemShut {NoStop}%
\bibitem [{\citenamefont {Alvey}\ \emph {et~al.}(2026)\citenamefont {Alvey},
  \citenamefont {Cecchini},\ and\ \citenamefont {Pieroni}}]{PH:nestde}%
  \BibitemOpen
  \bibfield  {author} {\bibinfo {author} {\bibfnamefont {J.}~\bibnamefont
  {Alvey}}, \bibinfo {author} {\bibfnamefont {C.}~\bibnamefont {Cecchini}}, \
  and\ \bibinfo {author} {\bibfnamefont {M.}~\bibnamefont {Pieroni}},\
  }\href@noop {} {\  (\bibinfo {year} {2026})},\ \bibinfo {note} {in
  preparation}\BibitemShut {NoStop}%
\bibitem [{\citenamefont {Cook}\ \emph {et~al.}(2006)\citenamefont {Cook},
  \citenamefont {Gelman},\ and\ \citenamefont {Rubin}}]{cook2006validation}%
  \BibitemOpen
  \bibfield  {author} {\bibinfo {author} {\bibfnamefont {S.~R.}\ \bibnamefont
  {Cook}}, \bibinfo {author} {\bibfnamefont {A.}~\bibnamefont {Gelman}}, \ and\
  \bibinfo {author} {\bibfnamefont {D.~B.}\ \bibnamefont {Rubin}},\ }\href
  {\doibase 10.1198/106186006x136976} {\bibfield  {journal} {\bibinfo
  {journal} {Journal of Computational and Graphical Statistics}\ }\textbf
  {\bibinfo {volume} {15}},\ \bibinfo {pages} {675–692} (\bibinfo {year}
  {2006})}\BibitemShut {NoStop}%
\bibitem [{\citenamefont {Talts}\ \emph {et~al.}(2018)\citenamefont {Talts},
  \citenamefont {Betancourt}, \citenamefont {Simpson}, \citenamefont
  {Vehtari},\ and\ \citenamefont {Gelman}}]{Talts:2018zdk}%
  \BibitemOpen
  \bibfield  {author} {\bibinfo {author} {\bibfnamefont {S.}~\bibnamefont
  {Talts}}, \bibinfo {author} {\bibfnamefont {M.}~\bibnamefont {Betancourt}},
  \bibinfo {author} {\bibfnamefont {D.}~\bibnamefont {Simpson}}, \bibinfo
  {author} {\bibfnamefont {A.}~\bibnamefont {Vehtari}}, \ and\ \bibinfo
  {author} {\bibfnamefont {A.}~\bibnamefont {Gelman}},\ }\href@noop {} {\
  (\bibinfo {year} {2018})},\ \Eprint {http://arxiv.org/abs/1804.06788}
  {arXiv:1804.06788 [stat.ME]} \BibitemShut {NoStop}%
\bibitem [{\citenamefont {Vitale}\ \emph {et~al.}(2012)\citenamefont {Vitale},
  \citenamefont {Del~Pozzo}, \citenamefont {Li}, \citenamefont {Van
  Den~Broeck}, \citenamefont {Mandel}, \citenamefont {Aylott},\ and\
  \citenamefont {Veitch}}]{Vitale:2011wu}%
  \BibitemOpen
  \bibfield  {author} {\bibinfo {author} {\bibfnamefont {S.}~\bibnamefont
  {Vitale}}, \bibinfo {author} {\bibfnamefont {W.}~\bibnamefont {Del~Pozzo}},
  \bibinfo {author} {\bibfnamefont {T.~G.~F.}\ \bibnamefont {Li}}, \bibinfo
  {author} {\bibfnamefont {C.}~\bibnamefont {Van Den~Broeck}}, \bibinfo
  {author} {\bibfnamefont {I.}~\bibnamefont {Mandel}}, \bibinfo {author}
  {\bibfnamefont {B.}~\bibnamefont {Aylott}}, \ and\ \bibinfo {author}
  {\bibfnamefont {J.}~\bibnamefont {Veitch}},\ }\href {\doibase
  10.1103/PhysRevD.85.064034} {\bibfield  {journal} {\bibinfo  {journal} {Phys.
  Rev. D}\ }\textbf {\bibinfo {volume} {85}},\ \bibinfo {pages} {064034}
  (\bibinfo {year} {2012})},\ \Eprint {http://arxiv.org/abs/1111.3044}
  {arXiv:1111.3044 [gr-qc]} \BibitemShut {NoStop}%
\bibitem [{\citenamefont {Sun}\ \emph {et~al.}(2020)\citenamefont {Sun} \emph
  {et~al.}}]{Sun:2020wke}%
  \BibitemOpen
  \bibfield  {author} {\bibinfo {author} {\bibfnamefont {L.}~\bibnamefont
  {Sun}} \emph {et~al.},\ }\href {\doibase 10.1088/1361-6382/abb14e} {\bibfield
   {journal} {\bibinfo  {journal} {Class. Quant. Grav.}\ }\textbf {\bibinfo
  {volume} {37}},\ \bibinfo {pages} {225008} (\bibinfo {year} {2020})},\
  \Eprint {http://arxiv.org/abs/2005.02531} {arXiv:2005.02531 [astro-ph.IM]}
  \BibitemShut {NoStop}%
\bibitem [{\citenamefont {Essick}(2022)}]{Essick:2022vzl}%
  \BibitemOpen
  \bibfield  {author} {\bibinfo {author} {\bibfnamefont {R.}~\bibnamefont
  {Essick}},\ }\href {\doibase 10.1103/PhysRevD.105.082002} {\bibfield
  {journal} {\bibinfo  {journal} {Phys. Rev. D}\ }\textbf {\bibinfo {volume}
  {105}},\ \bibinfo {pages} {082002} (\bibinfo {year} {2022})},\ \Eprint
  {http://arxiv.org/abs/2202.00823} {arXiv:2202.00823 [astro-ph.IM]}
  \BibitemShut {NoStop}%
\bibitem [{\citenamefont {Dzingeleski}\ and\ \citenamefont
  {Zimmerman}(2026)}]{Dzingeleski:2026emj}%
  \BibitemOpen
  \bibfield  {author} {\bibinfo {author} {\bibfnamefont {D.}~\bibnamefont
  {Dzingeleski}}\ and\ \bibinfo {author} {\bibfnamefont {A.}~\bibnamefont
  {Zimmerman}},\ }\href@noop {} {\  (\bibinfo {year} {2026})},\ \Eprint
  {http://arxiv.org/abs/2611.07023} {arXiv:2611.07023 [gr-qc]} \BibitemShut
  {NoStop}%
\bibitem [{\citenamefont {Abbott}\ \emph
  {et~al.}(2024{\natexlab{a}})\citenamefont {Abbott} \emph
  {et~al.}}]{LIGOScientific:2021usb}%
  \BibitemOpen
  \bibfield  {author} {\bibinfo {author} {\bibfnamefont {R.}~\bibnamefont
  {Abbott}} \emph {et~al.} (\bibinfo {collaboration} {LIGO Scientific,
  Virgo}),\ }\href {\doibase 10.1103/PhysRevD.109.022001} {\bibfield  {journal}
  {\bibinfo  {journal} {Phys. Rev. D}\ }\textbf {\bibinfo {volume} {109}},\
  \bibinfo {pages} {022001} (\bibinfo {year} {2024}{\natexlab{a}})},\ \Eprint
  {http://arxiv.org/abs/2108.01045} {arXiv:2108.01045 [gr-qc]} \BibitemShut
  {NoStop}%
\bibitem [{\citenamefont {Abbott}\ \emph
  {et~al.}(2021{\natexlab{b}})\citenamefont {Abbott} \emph
  {et~al.}}]{LIGOScientific:2019lzm}%
  \BibitemOpen
  \bibfield  {author} {\bibinfo {author} {\bibfnamefont {R.}~\bibnamefont
  {Abbott}} \emph {et~al.} (\bibinfo {collaboration} {LIGO Scientific,
  Virgo}),\ }\href {\doibase 10.1016/j.softx.2021.100658} {\bibfield  {journal}
  {\bibinfo  {journal} {SoftwareX}\ }\textbf {\bibinfo {volume} {13}},\
  \bibinfo {pages} {100658} (\bibinfo {year} {2021}{\natexlab{b}})},\ \Eprint
  {http://arxiv.org/abs/1912.11716} {arXiv:1912.11716 [gr-qc]} \BibitemShut
  {NoStop}%
\bibitem [{\citenamefont {Abbott}\ \emph
  {et~al.}(2023{\natexlab{b}})\citenamefont {Abbott} \emph
  {et~al.}}]{KAGRA:2023pio}%
  \BibitemOpen
  \bibfield  {author} {\bibinfo {author} {\bibfnamefont {R.}~\bibnamefont
  {Abbott}} \emph {et~al.} (\bibinfo {collaboration} {KAGRA, Virgo, LIGO
  Scientific}),\ }\href {\doibase 10.3847/1538-4365/acdc9f} {\bibfield
  {journal} {\bibinfo  {journal} {Astrophys. J. Suppl.}\ }\textbf {\bibinfo
  {volume} {267}},\ \bibinfo {pages} {29} (\bibinfo {year}
  {2023}{\natexlab{b}})},\ \Eprint {http://arxiv.org/abs/2302.03676}
  {arXiv:2302.03676 [gr-qc]} \BibitemShut {NoStop}%
\bibitem [{\citenamefont {Abac}\ \emph
  {et~al.}(2026{\natexlab{h}})\citenamefont {Abac} \emph
  {et~al.}}]{LIGOScientific:2025snk}%
  \BibitemOpen
  \bibfield  {author} {\bibinfo {author} {\bibfnamefont {A.~G.}\ \bibnamefont
  {Abac}} \emph {et~al.} (\bibinfo {collaboration} {LIGO Scientific, Virgo,
  KAGRA}),\ }\href {\doibase 10.3847/1538-4357/ae211e} {\bibfield  {journal}
  {\bibinfo  {journal} {Astrophys. J.}\ }\textbf {\bibinfo {volume} {1004}},\
  \bibinfo {pages} {232} (\bibinfo {year} {2026}{\natexlab{h}})},\ \Eprint
  {http://arxiv.org/abs/2508.18079} {arXiv:2508.18079 [gr-qc]} \BibitemShut
  {NoStop}%
\bibitem [{\citenamefont {Abac}\ \emph
  {et~al.}(2026{\natexlab{i}})\citenamefont {Abac} \emph
  {et~al.}}]{LIGOScientific:2026jgl}%
  \BibitemOpen
  \bibfield  {author} {\bibinfo {author} {\bibfnamefont {A.~G.}\ \bibnamefont
  {Abac}} \emph {et~al.} (\bibinfo {collaboration} {LIGO Scientific, Virgo,
  KAGRA}),\ }\href@noop {} {\  (\bibinfo {year} {2026}{\natexlab{i}})},\
  \Eprint {http://arxiv.org/abs/2605.27090} {arXiv:2605.27090 [gr-qc]}
  \BibitemShut {NoStop}%
\bibitem [{\citenamefont {Aasi}\ \emph {et~al.}(2015)\citenamefont {Aasi} \emph
  {et~al.}}]{LIGOScientific:2014pky}%
  \BibitemOpen
  \bibfield  {author} {\bibinfo {author} {\bibfnamefont {J.}~\bibnamefont
  {Aasi}} \emph {et~al.} (\bibinfo {collaboration} {LIGO Scientific}),\ }\href
  {\doibase 10.1088/0264-9381/32/7/074001} {\bibfield  {journal} {\bibinfo
  {journal} {Class. Quant. Grav.}\ }\textbf {\bibinfo {volume} {32}},\ \bibinfo
  {pages} {074001} (\bibinfo {year} {2015})},\ \Eprint
  {http://arxiv.org/abs/1411.4547} {arXiv:1411.4547 [gr-qc]} \BibitemShut
  {NoStop}%
\bibitem [{\citenamefont {Capote}\ \emph {et~al.}(2025)\citenamefont {Capote}
  \emph {et~al.}}]{Capote:2024rmo}%
  \BibitemOpen
  \bibfield  {author} {\bibinfo {author} {\bibfnamefont {E.}~\bibnamefont
  {Capote}} \emph {et~al.},\ }\href {\doibase 10.1103/PhysRevD.111.062002}
  {\bibfield  {journal} {\bibinfo  {journal} {Phys. Rev. D}\ }\textbf {\bibinfo
  {volume} {111}},\ \bibinfo {pages} {062002} (\bibinfo {year} {2025})},\
  \Eprint {http://arxiv.org/abs/2411.14607} {arXiv:2411.14607 [gr-qc]}
  \BibitemShut {NoStop}%
\bibitem [{\citenamefont {Acernese}\ \emph {et~al.}(2015)\citenamefont
  {Acernese} \emph {et~al.}}]{VIRGO:2014yos}%
  \BibitemOpen
  \bibfield  {author} {\bibinfo {author} {\bibfnamefont {F.}~\bibnamefont
  {Acernese}} \emph {et~al.} (\bibinfo {collaboration} {Virgo}),\ }\href
  {\doibase 10.1088/0264-9381/32/2/024001} {\bibfield  {journal} {\bibinfo
  {journal} {Class. Quant. Grav.}\ }\textbf {\bibinfo {volume} {32}},\ \bibinfo
  {pages} {024001} (\bibinfo {year} {2015})},\ \Eprint
  {http://arxiv.org/abs/1408.3978} {arXiv:1408.3978 [gr-qc]} \BibitemShut
  {NoStop}%
\bibitem [{\citenamefont {Acernese}\ \emph {et~al.}(2026)\citenamefont
  {Acernese} \emph {et~al.}}]{VIRGO:2026okv}%
  \BibitemOpen
  \bibfield  {author} {\bibinfo {author} {\bibfnamefont {F.}~\bibnamefont
  {Acernese}} \emph {et~al.} (\bibinfo {collaboration} {Virgo}),\ }\href@noop
  {} {\  (\bibinfo {year} {2026})},\ \Eprint {http://arxiv.org/abs/2607.26872}
  {arXiv:2607.26872 [gr-qc]} \BibitemShut {NoStop}%
\bibitem [{\citenamefont {Colleoni}\ \emph {et~al.}(2025)\citenamefont
  {Colleoni}, \citenamefont {Vidal}, \citenamefont {Garc{\'\i}a-Quir{\'o}s},
  \citenamefont {Ak{\c{c}}ay},\ and\ \citenamefont {Bera}}]{Colleoni:2024knd}%
  \BibitemOpen
  \bibfield  {author} {\bibinfo {author} {\bibfnamefont {M.}~\bibnamefont
  {Colleoni}}, \bibinfo {author} {\bibfnamefont {F.~A.~R.}\ \bibnamefont
  {Vidal}}, \bibinfo {author} {\bibfnamefont {C.}~\bibnamefont
  {Garc{\'\i}a-Quir{\'o}s}}, \bibinfo {author} {\bibfnamefont {S.}~\bibnamefont
  {Ak{\c{c}}ay}}, \ and\ \bibinfo {author} {\bibfnamefont {S.}~\bibnamefont
  {Bera}},\ }\href {\doibase 10.1103/PhysRevD.111.104019} {\bibfield  {journal}
  {\bibinfo  {journal} {Phys. Rev. D}\ }\textbf {\bibinfo {volume} {111}},\
  \bibinfo {pages} {104019} (\bibinfo {year} {2025})},\ \Eprint
  {http://arxiv.org/abs/2412.16721} {arXiv:2412.16721 [gr-qc]} \BibitemShut
  {NoStop}%
\bibitem [{\citenamefont {Abac}\ \emph
  {et~al.}(2026{\natexlab{j}})\citenamefont {Abac} \emph
  {et~al.}}]{LIGOScientific:2025zdk}%
  \BibitemOpen
  \bibfield  {author} {\bibinfo {author} {\bibfnamefont {A.~G.}\ \bibnamefont
  {Abac}} \emph {et~al.} (\bibinfo {collaboration} {LIGO Scientific, Virgo,
  KAGRA}),\ }\href {\doibase 10.3847/2041-8213/ae447b} {\bibfield  {journal}
  {\bibinfo  {journal} {Astrophys. J. Lett.}\ }\textbf {\bibinfo {volume}
  {1004}},\ \bibinfo {pages} {L21} (\bibinfo {year} {2026}{\natexlab{j}})},\
  \Eprint {http://arxiv.org/abs/2508.18081} {arXiv:2508.18081 [gr-qc]}
  \BibitemShut {NoStop}%
\bibitem [{\citenamefont {Thrane}\ and\ \citenamefont
  {Talbot}(2019)}]{Thrane:2018qnx}%
  \BibitemOpen
  \bibfield  {author} {\bibinfo {author} {\bibfnamefont {E.}~\bibnamefont
  {Thrane}}\ and\ \bibinfo {author} {\bibfnamefont {C.}~\bibnamefont
  {Talbot}},\ }\href {\doibase 10.1017/pasa.2019.2} {\bibfield  {journal}
  {\bibinfo  {journal} {Publ. Astron. Soc. Austral.}\ }\textbf {\bibinfo
  {volume} {36}},\ \bibinfo {pages} {e010} (\bibinfo {year} {2019})},\ \bibinfo
  {note} {[Erratum: Publ.Astron.Soc.Austral. 37, e036 (2020)]},\ \Eprint
  {http://arxiv.org/abs/1809.02293} {arXiv:1809.02293 [astro-ph.IM]}
  \BibitemShut {NoStop}%
\bibitem [{\citenamefont {Payne}\ \emph {et~al.}(2019)\citenamefont {Payne},
  \citenamefont {Talbot},\ and\ \citenamefont {Thrane}}]{Payne:2019wmy}%
  \BibitemOpen
  \bibfield  {author} {\bibinfo {author} {\bibfnamefont {E.}~\bibnamefont
  {Payne}}, \bibinfo {author} {\bibfnamefont {C.}~\bibnamefont {Talbot}}, \
  and\ \bibinfo {author} {\bibfnamefont {E.}~\bibnamefont {Thrane}},\ }\href
  {\doibase 10.1103/PhysRevD.100.123017} {\bibfield  {journal} {\bibinfo
  {journal} {Phys. Rev. D}\ }\textbf {\bibinfo {volume} {100}},\ \bibinfo
  {pages} {123017} (\bibinfo {year} {2019})},\ \Eprint
  {http://arxiv.org/abs/1905.05477} {arXiv:1905.05477 [astro-ph.IM]}
  \BibitemShut {NoStop}%
\bibitem [{\citenamefont {Abac}\ \emph {et~al.}(2025)\citenamefont {Abac} \emph
  {et~al.}}]{LIGOScientific:2025rsn}%
  \BibitemOpen
  \bibfield  {author} {\bibinfo {author} {\bibfnamefont {A.~G.}\ \bibnamefont
  {Abac}} \emph {et~al.} (\bibinfo {collaboration} {LIGO Scientific, Virgo,
  KAGRA}),\ }\href {\doibase 10.3847/2041-8213/ae0c9c} {\bibfield  {journal}
  {\bibinfo  {journal} {Astrophys. J. Lett.}\ }\textbf {\bibinfo {volume}
  {993}},\ \bibinfo {pages} {L25} (\bibinfo {year} {2025})},\ \Eprint
  {http://arxiv.org/abs/2507.08219} {arXiv:2507.08219 [astro-ph.HE]}
  \BibitemShut {NoStop}%
\bibitem [{\citenamefont {Chatziioannou}\ \emph {et~al.}(2017)\citenamefont
  {Chatziioannou}, \citenamefont {Klein}, \citenamefont {Yunes},\ and\
  \citenamefont {Cornish}}]{Chatziioannou:2017tdw}%
  \BibitemOpen
  \bibfield  {author} {\bibinfo {author} {\bibfnamefont {K.}~\bibnamefont
  {Chatziioannou}}, \bibinfo {author} {\bibfnamefont {A.}~\bibnamefont
  {Klein}}, \bibinfo {author} {\bibfnamefont {N.}~\bibnamefont {Yunes}}, \ and\
  \bibinfo {author} {\bibfnamefont {N.}~\bibnamefont {Cornish}},\ }\href
  {\doibase 10.1103/PhysRevD.95.104004} {\bibfield  {journal} {\bibinfo
  {journal} {Phys. Rev. D}\ }\textbf {\bibinfo {volume} {95}},\ \bibinfo
  {pages} {104004} (\bibinfo {year} {2017})},\ \Eprint
  {http://arxiv.org/abs/1703.03967} {arXiv:1703.03967 [gr-qc]} \BibitemShut
  {NoStop}%
\bibitem [{\citenamefont {Fernando}\ \emph {et~al.}(2025)\citenamefont
  {Fernando}, \citenamefont {O'Shaughnessy},\ and\ \citenamefont
  {Williams}}]{Fernando:2024zcd}%
  \BibitemOpen
  \bibfield  {author} {\bibinfo {author} {\bibfnamefont {D.}~\bibnamefont
  {Fernando}}, \bibinfo {author} {\bibfnamefont {R.}~\bibnamefont
  {O'Shaughnessy}}, \ and\ \bibinfo {author} {\bibfnamefont {D.}~\bibnamefont
  {Williams}},\ }\href {\doibase 10.1103/ryf3-v63j} {\bibfield  {journal}
  {\bibinfo  {journal} {Phys. Rev. D}\ }\textbf {\bibinfo {volume} {112}},\
  \bibinfo {pages} {084004} (\bibinfo {year} {2025})},\ \Eprint
  {http://arxiv.org/abs/2412.02999} {arXiv:2412.02999 [astro-ph.HE]}
  \BibitemShut {NoStop}%
\bibitem [{\citenamefont {Xu}\ \emph {et~al.}(2026)\citenamefont {Xu} \emph
  {et~al.}}]{Xu:2025ajj}%
  \BibitemOpen
  \bibfield  {author} {\bibinfo {author} {\bibfnamefont {Y.}~\bibnamefont {Xu}}
  \emph {et~al.},\ }\href {\doibase 10.1103/w6vy-v8vz} {\bibfield  {journal}
  {\bibinfo  {journal} {Phys. Rev. D}\ }\textbf {\bibinfo {volume} {113}},\
  \bibinfo {pages} {083001} (\bibinfo {year} {2026})},\ \Eprint
  {http://arxiv.org/abs/2512.19513} {arXiv:2512.19513 [gr-qc]} \BibitemShut
  {NoStop}%
\bibitem [{\citenamefont {Williams}(2026)}]{Williams:2025aar}%
  \BibitemOpen
  \bibfield  {author} {\bibinfo {author} {\bibfnamefont {M.~J.}\ \bibnamefont
  {Williams}},\ }\href {\doibase 10.1103/5hvn-3lmh} {\bibfield  {journal}
  {\bibinfo  {journal} {Phys. Rev. Lett.}\ }\textbf {\bibinfo {volume} {137}},\
  \bibinfo {pages} {021410} (\bibinfo {year} {2026})},\ \Eprint
  {http://arxiv.org/abs/2511.04218} {arXiv:2511.04218 [hep-ex]} \BibitemShut
  {NoStop}%
\bibitem [{\citenamefont {Higson}\ \emph {et~al.}(2018)\citenamefont {Higson},
  \citenamefont {Handley}, \citenamefont {Hobson},\ and\ \citenamefont
  {Lasenby}}]{Higson_Errors}%
  \BibitemOpen
  \bibfield  {author} {\bibinfo {author} {\bibfnamefont {E.}~\bibnamefont
  {Higson}}, \bibinfo {author} {\bibfnamefont {W.}~\bibnamefont {Handley}},
  \bibinfo {author} {\bibfnamefont {M.}~\bibnamefont {Hobson}}, \ and\ \bibinfo
  {author} {\bibfnamefont {A.}~\bibnamefont {Lasenby}},\ }\href {\doibase
  10.1214/17-ba1075} {\bibfield  {journal} {\bibinfo  {journal} {Bayesian
  Analysis}\ }\textbf {\bibinfo {volume} {13}},\ \bibinfo {pages} {873–896}
  (\bibinfo {year} {2018})}\BibitemShut {NoStop}%
\bibitem [{\citenamefont {Fowlie}\ \emph {et~al.}(2020)\citenamefont {Fowlie},
  \citenamefont {Handley},\ and\ \citenamefont {Su}}]{Fowlie:2020mzs}%
  \BibitemOpen
  \bibfield  {author} {\bibinfo {author} {\bibfnamefont {A.}~\bibnamefont
  {Fowlie}}, \bibinfo {author} {\bibfnamefont {W.}~\bibnamefont {Handley}}, \
  and\ \bibinfo {author} {\bibfnamefont {L.}~\bibnamefont {Su}},\ }\href
  {\doibase 10.1093/mnras/staa2345} {\bibfield  {journal} {\bibinfo  {journal}
  {Mon. Not. Roy. Astron. Soc.}\ }\textbf {\bibinfo {volume} {497}},\ \bibinfo
  {pages} {5256} (\bibinfo {year} {2020})},\ \Eprint
  {http://arxiv.org/abs/2006.03371} {arXiv:2006.03371 [stat.CO]} \BibitemShut
  {NoStop}%
\bibitem [{\citenamefont {Klinger}\ and\ \citenamefont
  {Agathos}(2024)}]{Klinger:2022yzm}%
  \BibitemOpen
  \bibfield  {author} {\bibinfo {author} {\bibfnamefont {T.}~\bibnamefont
  {Klinger}}\ and\ \bibinfo {author} {\bibfnamefont {M.}~\bibnamefont
  {Agathos}},\ }\href {\doibase 10.1002/andp.202200271} {\bibfield  {journal}
  {\bibinfo  {journal} {Annalen Phys.}\ }\textbf {\bibinfo {volume} {536}},\
  \bibinfo {pages} {2200271} (\bibinfo {year} {2024})},\ \Eprint
  {http://arxiv.org/abs/2210.00110} {arXiv:2210.00110 [gr-qc]} \BibitemShut
  {NoStop}%
\bibitem [{\citenamefont {Agathos}\ \emph {et~al.}(2014)\citenamefont
  {Agathos}, \citenamefont {Del~Pozzo}, \citenamefont {Li}, \citenamefont {Van
  Den~Broeck}, \citenamefont {Veitch},\ and\ \citenamefont
  {Vitale}}]{Agathos:2013upa}%
  \BibitemOpen
  \bibfield  {author} {\bibinfo {author} {\bibfnamefont {M.}~\bibnamefont
  {Agathos}}, \bibinfo {author} {\bibfnamefont {W.}~\bibnamefont {Del~Pozzo}},
  \bibinfo {author} {\bibfnamefont {T.~G.~F.}\ \bibnamefont {Li}}, \bibinfo
  {author} {\bibfnamefont {C.}~\bibnamefont {Van Den~Broeck}}, \bibinfo
  {author} {\bibfnamefont {J.}~\bibnamefont {Veitch}}, \ and\ \bibinfo {author}
  {\bibfnamefont {S.}~\bibnamefont {Vitale}},\ }\href {\doibase
  10.1103/PhysRevD.89.082001} {\bibfield  {journal} {\bibinfo  {journal} {Phys.
  Rev. D}\ }\textbf {\bibinfo {volume} {89}},\ \bibinfo {pages} {082001}
  (\bibinfo {year} {2014})},\ \Eprint {http://arxiv.org/abs/1311.0420}
  {arXiv:1311.0420 [gr-qc]} \BibitemShut {NoStop}%
\bibitem [{\citenamefont {Mehta}\ \emph {et~al.}(2023)\citenamefont {Mehta},
  \citenamefont {Buonanno}, \citenamefont {Cotesta}, \citenamefont {Ghosh},
  \citenamefont {Sennett},\ and\ \citenamefont {Steinhoff}}]{Mehta:2022pcn}%
  \BibitemOpen
  \bibfield  {author} {\bibinfo {author} {\bibfnamefont {A.~K.}\ \bibnamefont
  {Mehta}}, \bibinfo {author} {\bibfnamefont {A.}~\bibnamefont {Buonanno}},
  \bibinfo {author} {\bibfnamefont {R.}~\bibnamefont {Cotesta}}, \bibinfo
  {author} {\bibfnamefont {A.}~\bibnamefont {Ghosh}}, \bibinfo {author}
  {\bibfnamefont {N.}~\bibnamefont {Sennett}}, \ and\ \bibinfo {author}
  {\bibfnamefont {J.}~\bibnamefont {Steinhoff}},\ }\href {\doibase
  10.1103/PhysRevD.107.044020} {\bibfield  {journal} {\bibinfo  {journal}
  {Phys. Rev. D}\ }\textbf {\bibinfo {volume} {107}},\ \bibinfo {pages}
  {044020} (\bibinfo {year} {2023})},\ \Eprint
  {http://arxiv.org/abs/2203.13937} {arXiv:2203.13937 [gr-qc]} \BibitemShut
  {NoStop}%
\bibitem [{\citenamefont {Haris}\ \emph {et~al.}(2018)\citenamefont {Haris},
  \citenamefont {Mehta}, \citenamefont {Kumar}, \citenamefont {Venumadhav},\
  and\ \citenamefont {Ajith}}]{Haris:2018vmn}%
  \BibitemOpen
  \bibfield  {author} {\bibinfo {author} {\bibfnamefont {K.}~\bibnamefont
  {Haris}}, \bibinfo {author} {\bibfnamefont {A.~K.}\ \bibnamefont {Mehta}},
  \bibinfo {author} {\bibfnamefont {S.}~\bibnamefont {Kumar}}, \bibinfo
  {author} {\bibfnamefont {T.}~\bibnamefont {Venumadhav}}, \ and\ \bibinfo
  {author} {\bibfnamefont {P.}~\bibnamefont {Ajith}},\ }\href@noop {} {\
  (\bibinfo {year} {2018})},\ \Eprint {http://arxiv.org/abs/1807.07062}
  {arXiv:1807.07062 [gr-qc]} \BibitemShut {NoStop}%
\bibitem [{\citenamefont {Janquart}\ \emph {et~al.}(2021)\citenamefont
  {Janquart}, \citenamefont {Hannuksela}, \citenamefont {K.},\ and\
  \citenamefont {Van Den~Broeck}}]{Janquart:2021qov}%
  \BibitemOpen
  \bibfield  {author} {\bibinfo {author} {\bibfnamefont {J.}~\bibnamefont
  {Janquart}}, \bibinfo {author} {\bibfnamefont {O.~A.}\ \bibnamefont
  {Hannuksela}}, \bibinfo {author} {\bibfnamefont {H.}~\bibnamefont {K.}}, \
  and\ \bibinfo {author} {\bibfnamefont {C.}~\bibnamefont {Van Den~Broeck}},\
  }\href {\doibase 10.1093/mnras/stab1991} {\bibfield  {journal} {\bibinfo
  {journal} {Mon. Not. Roy. Astron. Soc.}\ }\textbf {\bibinfo {volume} {506}},\
  \bibinfo {pages} {5430} (\bibinfo {year} {2021})},\ \Eprint
  {http://arxiv.org/abs/2105.04536} {arXiv:2105.04536 [gr-qc]} \BibitemShut
  {NoStop}%
\bibitem [{\citenamefont {Ezquiaga}\ \emph {et~al.}(2023)\citenamefont
  {Ezquiaga}, \citenamefont {Hu},\ and\ \citenamefont {Lo}}]{Ezquiaga:2023xfe}%
  \BibitemOpen
  \bibfield  {author} {\bibinfo {author} {\bibfnamefont {J.~M.}\ \bibnamefont
  {Ezquiaga}}, \bibinfo {author} {\bibfnamefont {W.}~\bibnamefont {Hu}}, \ and\
  \bibinfo {author} {\bibfnamefont {R.~K.~L.}\ \bibnamefont {Lo}},\ }\href
  {\doibase 10.1103/PhysRevD.108.103520} {\bibfield  {journal} {\bibinfo
  {journal} {Phys. Rev. D}\ }\textbf {\bibinfo {volume} {108}},\ \bibinfo
  {pages} {103520} (\bibinfo {year} {2023})},\ \Eprint
  {http://arxiv.org/abs/2308.06616} {arXiv:2308.06616 [astro-ph.CO]}
  \BibitemShut {NoStop}%
\bibitem [{\citenamefont {Abbott}\ \emph
  {et~al.}(2024{\natexlab{b}})\citenamefont {Abbott} \emph
  {et~al.}}]{LIGOScientific:2023bwz}%
  \BibitemOpen
  \bibfield  {author} {\bibinfo {author} {\bibfnamefont {R.}~\bibnamefont
  {Abbott}} \emph {et~al.} (\bibinfo {collaboration} {LIGO Scientific, KAGRA,
  VIRGO}),\ }\href {\doibase 10.3847/1538-4357/ad3e83} {\bibfield  {journal}
  {\bibinfo  {journal} {Astrophys. J.}\ }\textbf {\bibinfo {volume} {970}},\
  \bibinfo {pages} {191} (\bibinfo {year} {2024}{\natexlab{b}})},\ \Eprint
  {http://arxiv.org/abs/2304.08393} {arXiv:2304.08393 [gr-qc]} \BibitemShut
  {NoStop}%
\bibitem [{\citenamefont {Janquart}\ \emph {et~al.}(2023)\citenamefont
  {Janquart}, \citenamefont {Baka}, \citenamefont {Samajdar}, \citenamefont
  {Dietrich},\ and\ \citenamefont {Van Den~Broeck}}]{Janquart:2022fzz}%
  \BibitemOpen
  \bibfield  {author} {\bibinfo {author} {\bibfnamefont {J.}~\bibnamefont
  {Janquart}}, \bibinfo {author} {\bibfnamefont {T.}~\bibnamefont {Baka}},
  \bibinfo {author} {\bibfnamefont {A.}~\bibnamefont {Samajdar}}, \bibinfo
  {author} {\bibfnamefont {T.}~\bibnamefont {Dietrich}}, \ and\ \bibinfo
  {author} {\bibfnamefont {C.}~\bibnamefont {Van Den~Broeck}},\ }\href
  {\doibase 10.1093/mnras/stad1542} {\bibfield  {journal} {\bibinfo  {journal}
  {Mon. Not. Roy. Astron. Soc.}\ }\textbf {\bibinfo {volume} {523}},\ \bibinfo
  {pages} {1699} (\bibinfo {year} {2023})},\ \Eprint
  {http://arxiv.org/abs/2211.01304} {arXiv:2211.01304 [gr-qc]} \BibitemShut
  {NoStop}%
\bibitem [{\citenamefont {Alvey}\ \emph {et~al.}(2023)\citenamefont {Alvey},
  \citenamefont {Bhardwaj}, \citenamefont {Nissanke},\ and\ \citenamefont
  {Weniger}}]{Alvey:2023naa}%
  \BibitemOpen
  \bibfield  {author} {\bibinfo {author} {\bibfnamefont {J.}~\bibnamefont
  {Alvey}}, \bibinfo {author} {\bibfnamefont {U.}~\bibnamefont {Bhardwaj}},
  \bibinfo {author} {\bibfnamefont {S.}~\bibnamefont {Nissanke}}, \ and\
  \bibinfo {author} {\bibfnamefont {C.}~\bibnamefont {Weniger}},\ }\href@noop
  {} {\  (\bibinfo {year} {2023})},\ \Eprint {http://arxiv.org/abs/2308.06318}
  {arXiv:2308.06318 [gr-qc]} \BibitemShut {NoStop}%
\bibitem [{\citenamefont {Hu}\ and\ \citenamefont {Veitch}(2025)}]{Hu:2024mvn}%
  \BibitemOpen
  \bibfield  {author} {\bibinfo {author} {\bibfnamefont {Q.}~\bibnamefont
  {Hu}}\ and\ \bibinfo {author} {\bibfnamefont {J.}~\bibnamefont {Veitch}},\
  }\href {\doibase 10.1103/dj7k-tk37} {\bibfield  {journal} {\bibinfo
  {journal} {Phys. Rev. D}\ }\textbf {\bibinfo {volume} {112}},\ \bibinfo
  {pages} {084039} (\bibinfo {year} {2025})},\ \Eprint
  {http://arxiv.org/abs/2412.02651} {arXiv:2412.02651 [gr-qc]} \BibitemShut
  {NoStop}%
\bibitem [{\citenamefont {Baker}\ \emph {et~al.}(2025)\citenamefont {Baker},
  \citenamefont {Lasky}, \citenamefont {Thrane},\ and\ \citenamefont
  {Golomb}}]{Baker:2025taj}%
  \BibitemOpen
  \bibfield  {author} {\bibinfo {author} {\bibfnamefont {A.~M.}\ \bibnamefont
  {Baker}}, \bibinfo {author} {\bibfnamefont {P.~D.}\ \bibnamefont {Lasky}},
  \bibinfo {author} {\bibfnamefont {E.}~\bibnamefont {Thrane}}, \ and\ \bibinfo
  {author} {\bibfnamefont {J.}~\bibnamefont {Golomb}},\ }\href {\doibase
  10.1103/n6t6-5wn3} {\bibfield  {journal} {\bibinfo  {journal} {Phys. Rev. D}\
  }\textbf {\bibinfo {volume} {112}},\ \bibinfo {pages} {102004} (\bibinfo
  {year} {2025})},\ \Eprint {http://arxiv.org/abs/2503.04073} {arXiv:2503.04073
  [gr-qc]} \BibitemShut {NoStop}%
\bibitem [{\citenamefont {Sengupta}(2026)}]{Sengupta:2026hif}%
  \BibitemOpen
  \bibfield  {author} {\bibinfo {author} {\bibfnamefont {A.~S.}\ \bibnamefont
  {Sengupta}},\ }\href@noop {} {\  (\bibinfo {year} {2026})},\ \Eprint
  {http://arxiv.org/abs/2609.05375} {arXiv:2609.05375 [gr-qc]} \BibitemShut
  {NoStop}%
\bibitem [{\citenamefont {Guttman}\ \emph {et~al.}(2026)\citenamefont
  {Guttman}, \citenamefont {Baker}, \citenamefont {Lasky},\ and\ \citenamefont
  {Thrane}}]{Guttman:2026fpc}%
  \BibitemOpen
  \bibfield  {author} {\bibinfo {author} {\bibfnamefont {N.}~\bibnamefont
  {Guttman}}, \bibinfo {author} {\bibfnamefont {A.~M.}\ \bibnamefont {Baker}},
  \bibinfo {author} {\bibfnamefont {P.~D.}\ \bibnamefont {Lasky}}, \ and\
  \bibinfo {author} {\bibfnamefont {E.}~\bibnamefont {Thrane}},\ }\href
  {\doibase 10.1103/95x8-csn6} {\bibfield  {journal} {\bibinfo  {journal}
  {Phys. Rev. D}\ }\textbf {\bibinfo {volume} {114}},\ \bibinfo {pages}
  {063035} (\bibinfo {year} {2026})},\ \Eprint
  {http://arxiv.org/abs/2606.14197} {arXiv:2606.14197 [astro-ph.HE]}
  \BibitemShut {NoStop}%
\bibitem [{\citenamefont {O'Shaughnessy}\ \emph {et~al.}(2026)\citenamefont
  {O'Shaughnessy}, \citenamefont {Jan}, \citenamefont {Lange},\ and\
  \citenamefont {Mechum}}]{OShaughnessy:2026kkf}%
  \BibitemOpen
  \bibfield  {author} {\bibinfo {author} {\bibfnamefont {R.}~\bibnamefont
  {O'Shaughnessy}}, \bibinfo {author} {\bibfnamefont {A.}~\bibnamefont {Jan}},
  \bibinfo {author} {\bibfnamefont {J.}~\bibnamefont {Lange}}, \ and\ \bibinfo
  {author} {\bibfnamefont {R.}~\bibnamefont {Mechum}},\ }\href@noop {} {\
  (\bibinfo {year} {2026})},\ \Eprint {http://arxiv.org/abs/2609.37393}
  {arXiv:2609.37393 [gr-qc]} \BibitemShut {NoStop}%
\bibitem [{\citenamefont {{LIGO Scientific, Virgo and KAGRA
  Collaborations}}(2018)}]{Collaboration:2018ligo}%
  \BibitemOpen
  \bibfield  {author} {\bibinfo {author} {\bibnamefont {{LIGO Scientific, Virgo
  and KAGRA Collaborations}}},\ }\href {\doibase 10.7935/GT1W-FZ16} {\enquote
  {\bibinfo {title} {{LVK Algorithm Library - LALSuite}},}\ } (\bibinfo {year}
  {2018}),\ \bibinfo {note} {free software (GPL)}\BibitemShut {NoStop}%
\bibitem [{\citenamefont {Cornish}\ and\ \citenamefont
  {Littenberg}(2015)}]{Cornish:2014kda}%
  \BibitemOpen
  \bibfield  {author} {\bibinfo {author} {\bibfnamefont {N.~J.}\ \bibnamefont
  {Cornish}}\ and\ \bibinfo {author} {\bibfnamefont {T.~B.}\ \bibnamefont
  {Littenberg}},\ }\href {\doibase 10.1088/0264-9381/32/13/135012} {\bibfield
  {journal} {\bibinfo  {journal} {Class. Quant. Grav.}\ }\textbf {\bibinfo
  {volume} {32}},\ \bibinfo {pages} {135012} (\bibinfo {year} {2015})},\
  \Eprint {http://arxiv.org/abs/1410.3835} {arXiv:1410.3835 [gr-qc]}
  \BibitemShut {NoStop}%
\bibitem [{\citenamefont {Davis}\ \emph {et~al.}(2022)\citenamefont {Davis},
  \citenamefont {Littenberg}, \citenamefont {Romero-Shaw}, \citenamefont
  {Millhouse}, \citenamefont {McIver}, \citenamefont {Di~Renzo},\ and\
  \citenamefont {Ashton}}]{Davis:2022ird}%
  \BibitemOpen
  \bibfield  {author} {\bibinfo {author} {\bibfnamefont {D.}~\bibnamefont
  {Davis}}, \bibinfo {author} {\bibfnamefont {T.~B.}\ \bibnamefont
  {Littenberg}}, \bibinfo {author} {\bibfnamefont {I.~M.}\ \bibnamefont
  {Romero-Shaw}}, \bibinfo {author} {\bibfnamefont {M.}~\bibnamefont
  {Millhouse}}, \bibinfo {author} {\bibfnamefont {J.}~\bibnamefont {McIver}},
  \bibinfo {author} {\bibfnamefont {F.}~\bibnamefont {Di~Renzo}}, \ and\
  \bibinfo {author} {\bibfnamefont {G.}~\bibnamefont {Ashton}},\ }\href
  {\doibase 10.1088/1361-6382/aca238} {\bibfield  {journal} {\bibinfo
  {journal} {Class. Quant. Grav.}\ }\textbf {\bibinfo {volume} {39}},\ \bibinfo
  {pages} {245013} (\bibinfo {year} {2022})},\ \Eprint
  {http://arxiv.org/abs/2207.03429} {arXiv:2207.03429 [astro-ph.IM]}
  \BibitemShut {NoStop}%
\bibitem [{\citenamefont {P{\"u}rrer}\ and\ \citenamefont
  {Haster}(2020)}]{Purrer:2019jcp}%
  \BibitemOpen
  \bibfield  {author} {\bibinfo {author} {\bibfnamefont {M.}~\bibnamefont
  {P{\"u}rrer}}\ and\ \bibinfo {author} {\bibfnamefont {C.-J.}\ \bibnamefont
  {Haster}},\ }\href {\doibase 10.1103/PhysRevResearch.2.023151} {\bibfield
  {journal} {\bibinfo  {journal} {Phys. Rev. Res.}\ }\textbf {\bibinfo {volume}
  {2}},\ \bibinfo {pages} {023151} (\bibinfo {year} {2020})},\ \Eprint
  {http://arxiv.org/abs/1912.10055} {arXiv:1912.10055 [gr-qc]} \BibitemShut
  {NoStop}%
\bibitem [{\citenamefont {Hamilton}\ \emph {et~al.}(2026)\citenamefont
  {Hamilton} \emph {et~al.}}]{Hamilton:2025xru}%
  \BibitemOpen
  \bibfield  {author} {\bibinfo {author} {\bibfnamefont {E.}~\bibnamefont
  {Hamilton}} \emph {et~al.},\ }\href {\doibase 10.1103/kxsf-23rr} {\bibfield
  {journal} {\bibinfo  {journal} {Phys. Rev. D}\ }\textbf {\bibinfo {volume}
  {113}},\ \bibinfo {pages} {084055} (\bibinfo {year} {2026})},\ \Eprint
  {http://arxiv.org/abs/2507.02604} {arXiv:2507.02604 [gr-qc]} \BibitemShut
  {NoStop}%
\bibitem [{\citenamefont {Davis}\ \emph {et~al.}(2021)\citenamefont {Davis}
  \emph {et~al.}}]{LIGO:2021ppb}%
  \BibitemOpen
  \bibfield  {author} {\bibinfo {author} {\bibfnamefont {D.}~\bibnamefont
  {Davis}} \emph {et~al.} (\bibinfo {collaboration} {LIGO}),\ }\href {\doibase
  10.1088/1361-6382/abfd85} {\bibfield  {journal} {\bibinfo  {journal} {Class.
  Quant. Grav.}\ }\textbf {\bibinfo {volume} {38}},\ \bibinfo {pages} {135014}
  (\bibinfo {year} {2021})},\ \Eprint {http://arxiv.org/abs/2101.11673}
  {arXiv:2101.11673 [astro-ph.IM]} \BibitemShut {NoStop}%
\bibitem [{\citenamefont {Acernese}\ \emph {et~al.}(2023)\citenamefont
  {Acernese} \emph {et~al.}}]{Virgo:2022ysc}%
  \BibitemOpen
  \bibfield  {author} {\bibinfo {author} {\bibfnamefont {F.}~\bibnamefont
  {Acernese}} \emph {et~al.} (\bibinfo {collaboration} {Virgo}),\ }\href
  {\doibase 10.1088/1361-6382/acd92d} {\bibfield  {journal} {\bibinfo
  {journal} {Class. Quant. Grav.}\ }\textbf {\bibinfo {volume} {40}},\ \bibinfo
  {pages} {185006} (\bibinfo {year} {2023})},\ \Eprint
  {http://arxiv.org/abs/2210.15633} {arXiv:2210.15633 [gr-qc]} \BibitemShut
  {NoStop}%
\bibitem [{\citenamefont {Soni}\ \emph {et~al.}(2025)\citenamefont {Soni} \emph
  {et~al.}}]{LIGO:2024kkz}%
  \BibitemOpen
  \bibfield  {author} {\bibinfo {author} {\bibfnamefont {S.}~\bibnamefont
  {Soni}} \emph {et~al.} (\bibinfo {collaboration} {LIGO}),\ }\href {\doibase
  10.1088/1361-6382/adc4b6} {\bibfield  {journal} {\bibinfo  {journal} {Class.
  Quant. Grav.}\ }\textbf {\bibinfo {volume} {42}},\ \bibinfo {pages} {085016}
  (\bibinfo {year} {2025})},\ \Eprint {http://arxiv.org/abs/2409.02831}
  {arXiv:2409.02831 [astro-ph.IM]} \BibitemShut {NoStop}%
\bibitem [{\citenamefont {Que}\ \emph {et~al.}(2021)\citenamefont {Que} \emph
  {et~al.}}]{Que:2021cqo}%
  \BibitemOpen
  \bibfield  {author} {\bibinfo {author} {\bibfnamefont {Z.}~\bibnamefont
  {Que}} \emph {et~al.},\ }in\ \href {\doibase 10.1109/ASAP52443.2021.00025}
  {\emph {\bibinfo {booktitle} {{32nd IEEE International Conference on
  Application-specific Systems, Architectures and Processors}}}}\ (\bibinfo
  {year} {2021})\ \Eprint {http://arxiv.org/abs/2106.14089} {arXiv:2106.14089
  [cs.LG]} \BibitemShut {NoStop}%
\bibitem [{\citenamefont {Martins}\ \emph {et~al.}(2025)\citenamefont
  {Martins}, \citenamefont {Lopez}, \citenamefont {Baltus}, \citenamefont
  {Meijer}, \citenamefont {van~der Sluys}, \citenamefont {Van Den~Broeck},\
  and\ \citenamefont {Caudill}}]{Martins:2024rsj}%
  \BibitemOpen
  \bibfield  {author} {\bibinfo {author} {\bibfnamefont {A.}~\bibnamefont
  {Martins}}, \bibinfo {author} {\bibfnamefont {M.}~\bibnamefont {Lopez}},
  \bibinfo {author} {\bibfnamefont {G.}~\bibnamefont {Baltus}}, \bibinfo
  {author} {\bibfnamefont {Q.}~\bibnamefont {Meijer}}, \bibinfo {author}
  {\bibfnamefont {M.}~\bibnamefont {van~der Sluys}}, \bibinfo {author}
  {\bibfnamefont {C.}~\bibnamefont {Van Den~Broeck}}, \ and\ \bibinfo {author}
  {\bibfnamefont {S.}~\bibnamefont {Caudill}},\ }\href {\doibase
  10.1088/2632-2153/adbf66} {\bibfield  {journal} {\bibinfo  {journal} {Mach.
  Learn. Sci. Tech.}\ }\textbf {\bibinfo {volume} {6}},\ \bibinfo {pages}
  {015072} (\bibinfo {year} {2025})},\ \Eprint
  {http://arxiv.org/abs/2409.05068} {arXiv:2409.05068 [astro-ph.IM]}
  \BibitemShut {NoStop}%
\bibitem [{\citenamefont {Barsotti}\ \emph {et~al.}(2018)\citenamefont
  {Barsotti}, \citenamefont {Gras}, \citenamefont {Evans},\ and\ \citenamefont
  {Fritschel}}]{aLIGO:T1800044}%
  \BibitemOpen
  \bibfield  {author} {\bibinfo {author} {\bibfnamefont {L.}~\bibnamefont
  {Barsotti}}, \bibinfo {author} {\bibfnamefont {S.}~\bibnamefont {Gras}},
  \bibinfo {author} {\bibfnamefont {M.}~\bibnamefont {Evans}}, \ and\ \bibinfo
  {author} {\bibfnamefont {P.}~\bibnamefont {Fritschel}},\ }\href
  {https://dcc.ligo.org/LIGO-T1800044/public} {\emph {\bibinfo {title} {{The
  updated Advanced LIGO design curve}}}},\ \bibinfo {type} {Tech. Rep.}\
  \bibinfo {number} {LIGO-T1800044-v5}\ (\bibinfo  {institution} {LIGO
  Laboratory},\ \bibinfo {year} {2018})\BibitemShut {NoStop}%
\bibitem [{\citenamefont {Farr}\ \emph {et~al.}(2015)\citenamefont {Farr},
  \citenamefont {Farr},\ and\ \citenamefont {Littenberg}}]{Farr:2014calib}%
  \BibitemOpen
  \bibfield  {author} {\bibinfo {author} {\bibfnamefont {W.~M.}\ \bibnamefont
  {Farr}}, \bibinfo {author} {\bibfnamefont {B.}~\bibnamefont {Farr}}, \ and\
  \bibinfo {author} {\bibfnamefont {T.}~\bibnamefont {Littenberg}},\ }\href
  {https://dcc.ligo.org/LIGO-T1400682/public} {\emph {\bibinfo {title}
  {{Modelling Calibration Errors in CBC Waveforms}}}},\ \bibinfo {type} {Tech.
  Rep.}\ \bibinfo {number} {LIGO-T1400682}\ (\bibinfo  {institution} {LIGO
  Scientific Collaboration},\ \bibinfo {year} {2015})\BibitemShut {NoStop}%
\bibitem [{\citenamefont {Varma}\ \emph {et~al.}(2019)\citenamefont {Varma},
  \citenamefont {Field}, \citenamefont {Scheel}, \citenamefont {Blackman},
  \citenamefont {Gerosa}, \citenamefont {Stein}, \citenamefont {Kidder},\ and\
  \citenamefont {Pfeiffer}}]{Varma:2019csw}%
  \BibitemOpen
  \bibfield  {author} {\bibinfo {author} {\bibfnamefont {V.}~\bibnamefont
  {Varma}}, \bibinfo {author} {\bibfnamefont {S.~E.}\ \bibnamefont {Field}},
  \bibinfo {author} {\bibfnamefont {M.~A.}\ \bibnamefont {Scheel}}, \bibinfo
  {author} {\bibfnamefont {J.}~\bibnamefont {Blackman}}, \bibinfo {author}
  {\bibfnamefont {D.}~\bibnamefont {Gerosa}}, \bibinfo {author} {\bibfnamefont
  {L.~C.}\ \bibnamefont {Stein}}, \bibinfo {author} {\bibfnamefont {L.~E.}\
  \bibnamefont {Kidder}}, \ and\ \bibinfo {author} {\bibfnamefont {H.~P.}\
  \bibnamefont {Pfeiffer}},\ }\href {\doibase 10.1103/PhysRevResearch.1.033015}
  {\bibfield  {journal} {\bibinfo  {journal} {Phys. Rev. Research.}\ }\textbf
  {\bibinfo {volume} {1}},\ \bibinfo {pages} {033015} (\bibinfo {year}
  {2019})},\ \Eprint {http://arxiv.org/abs/1905.09300} {arXiv:1905.09300
  [gr-qc]} \BibitemShut {NoStop}%
\bibitem [{\citenamefont {Salmon}\ \emph {et~al.}(2011)\citenamefont {Salmon},
  \citenamefont {Moraes}, \citenamefont {Dror},\ and\ \citenamefont
  {Shaw}}]{Salmon:2011parallel}%
  \BibitemOpen
  \bibfield  {author} {\bibinfo {author} {\bibfnamefont {J.~K.}\ \bibnamefont
  {Salmon}}, \bibinfo {author} {\bibfnamefont {M.~A.}\ \bibnamefont {Moraes}},
  \bibinfo {author} {\bibfnamefont {R.~O.}\ \bibnamefont {Dror}}, \ and\
  \bibinfo {author} {\bibfnamefont {D.~E.}\ \bibnamefont {Shaw}},\ }in\ \href
  {\doibase 10.1145/2063384.2063405} {\emph {\bibinfo {booktitle} {Proceedings
  of 2011 International Conference for High Performance Computing, Networking,
  Storage and Analysis}}},\ \bibinfo {series and number} {SC ’11}\ (\bibinfo
  {publisher} {ACM},\ \bibinfo {year} {2011})\ p.\ \bibinfo {pages}
  {1–12}\BibitemShut {NoStop}%
\end{thebibliography}%
\appendix
\setcounter{secnumdepth}{1}
\section{Priors and reference fit}\label{app:setup}

\begin{figure*}[t]
    \centering
    \includegraphics[width=\textwidth]{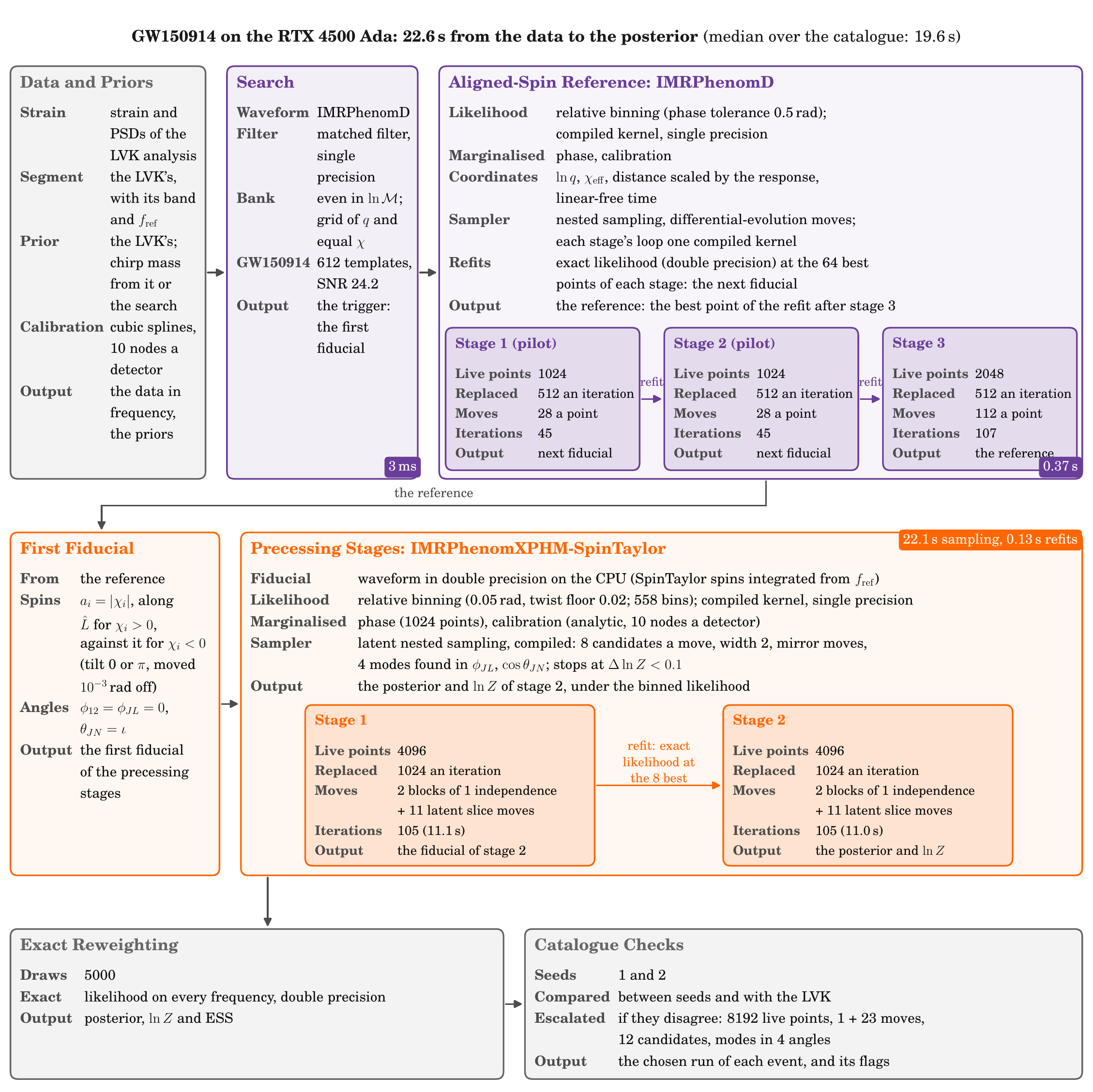}
    \caption{The final pipeline (rung 12) with \texttt{IMRPhenomXPHM-SpinTaylor}, as it is run on every event in the catalogue, shown for GW150914 on the RTX 4500 Ada, where it takes $22.6$\,s from the data to the posterior. Purple boxes show the reference fit to a template bank and the aligned-spin \texttt{IMRPhenomD} stages that find the reference waveform for relative binning, orange boxes the precessing stages, and grey boxes the inputs and what follows the sampling. Each box lists its main settings and its output, and the labels in the corners give the time spent in each part.}
    \label{fig:pipeline}
\end{figure*}

\begin{table*}[t]
    \centering
    \begin{tabular}{@{}llll@{}}
        \toprule
        Parameter & GW150914 ladders & GW170817 ladder & Catalogue (BBH) \\
        \midrule
        $\mathcal{M}_c$ [$M_\odot$] & uniform, $[21.4, 42.0]$ & $[1.18, 1.22]$, uniform in $m_1, m_2$ & uniform, bounds as the LVK analysis \\
        $q = m_2/m_1$ & uniform, $[0.125, 1]$ & $[0.125, 1]$, uniform in $m_1, m_2$ & uniform, $[q_\mathrm{min}, 1]$ \\
        Spins & \texttt{D}: aligned, $\chi_{1,2} \sim U[-0.99, 0.99]$ & aligned component of isotropic spins, & $a_{1,2} \sim U[0, a_\mathrm{max}]$, isotropic tilts, \\
         & \texttt{XPHM}: $a_{1,2} \sim U[0, 0.99]$, isotropic tilts, & $|a_{1,2}| \leq 0.05$ & $\phi_{12}, \phi_{JL} \sim U[0, 2\pi)$ \\
         & $\phi_{12}, \phi_{JL} \sim U[0, 2\pi)$ & & \\
        $\Lambda_{1,2}$ & -- & uniform, $[0, 5000]$ & -- \\
        $d_L$ [Mpc] & $\propto d_L^2$, $[10, 10^4]$ & $\propto d_L^2$, $[1, 75]$ & $\propto d_L^2$, bounds as the LVK analysis \\
        Orientation & isotropic & isotropic & isotropic \\
        Sky position & isotropic & fixed to NGC 4993 & isotropic \\
        $\psi$ & uniform, $[0, \pi)$ & uniform, $[0, \pi)$ & uniform, $[0, \pi)$ \\
        $t_c$ [s] & uniform, $\pm 0.1$ about the trigger & uniform, $\pm 0.1$ & uniform, $\pm 0.1$ \\
        $\phi$, calibration & marginalised & marginalised & marginalised \\
        \bottomrule
    \end{tabular}
    \caption{Priors used in this work, which are in every case those of the corresponding LVK analysis. All masses are in the detector frame, and isotropic means uniform in the cosine of the angle. The GW150914 chirp-mass range is the LVK's own GWTC-2.1 range for the event, and the GW170817 prior is the GWTC-1 low-spin prior. In the catalogue, $q_\mathrm{min}$, $a_\mathrm{max}$, the distance bounds and the chirp-mass range are taken from each event's LVK analysis; for six events whose release does not specify a chirp-mass prior, its range is set by our reference fit instead (see text).}
    \label{tab:priors}
\end{table*}

\begin{figure*}[t]
    \centering
    \includegraphics[width=\textwidth]{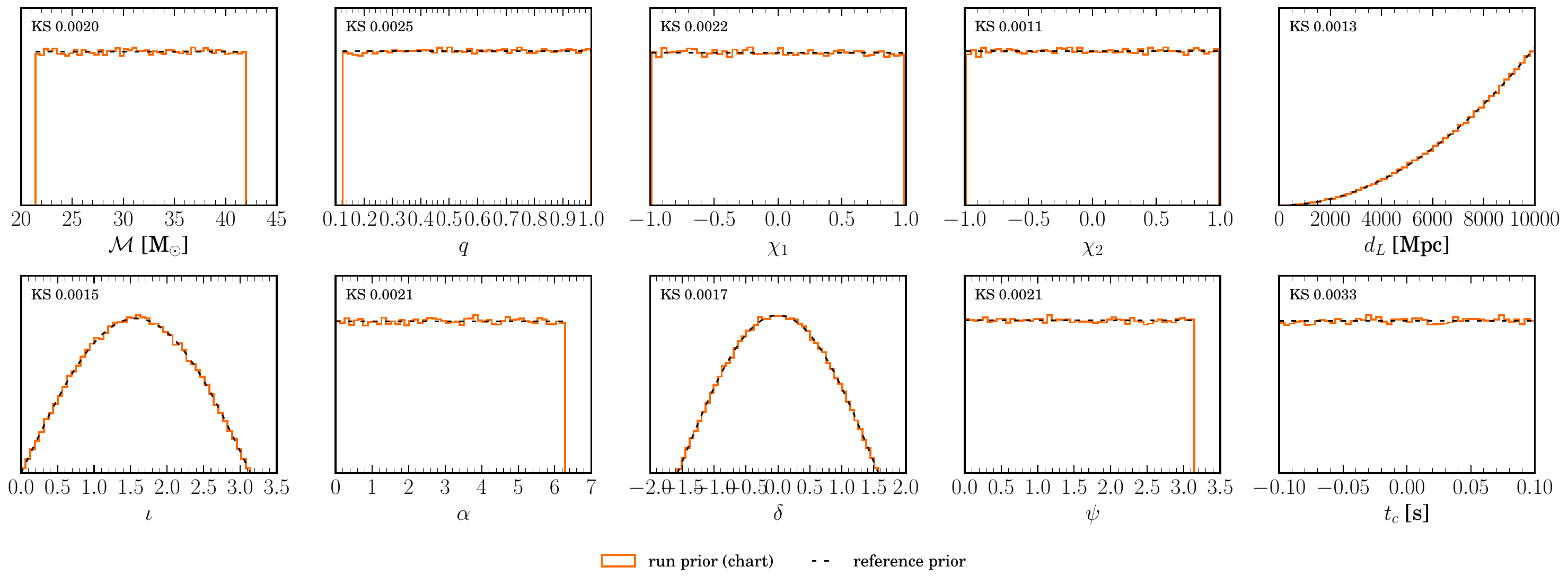}
    \caption{Check of the sampling coordinates for the \texttt{IMRPhenomD} analysis of GW150914: $2 \times 10^5$ draws from the prior as seen by the sampler, mapped back to the physical parameters (orange), against the reference prior of the \texttt{bilby} analysis (dashed), with the Kolmogorov--Smirnov distance per parameter.}
    \label{fig:prior_check}
\end{figure*}

\begin{figure*}[t]
    \centering
    \includegraphics[width=0.85\textwidth]{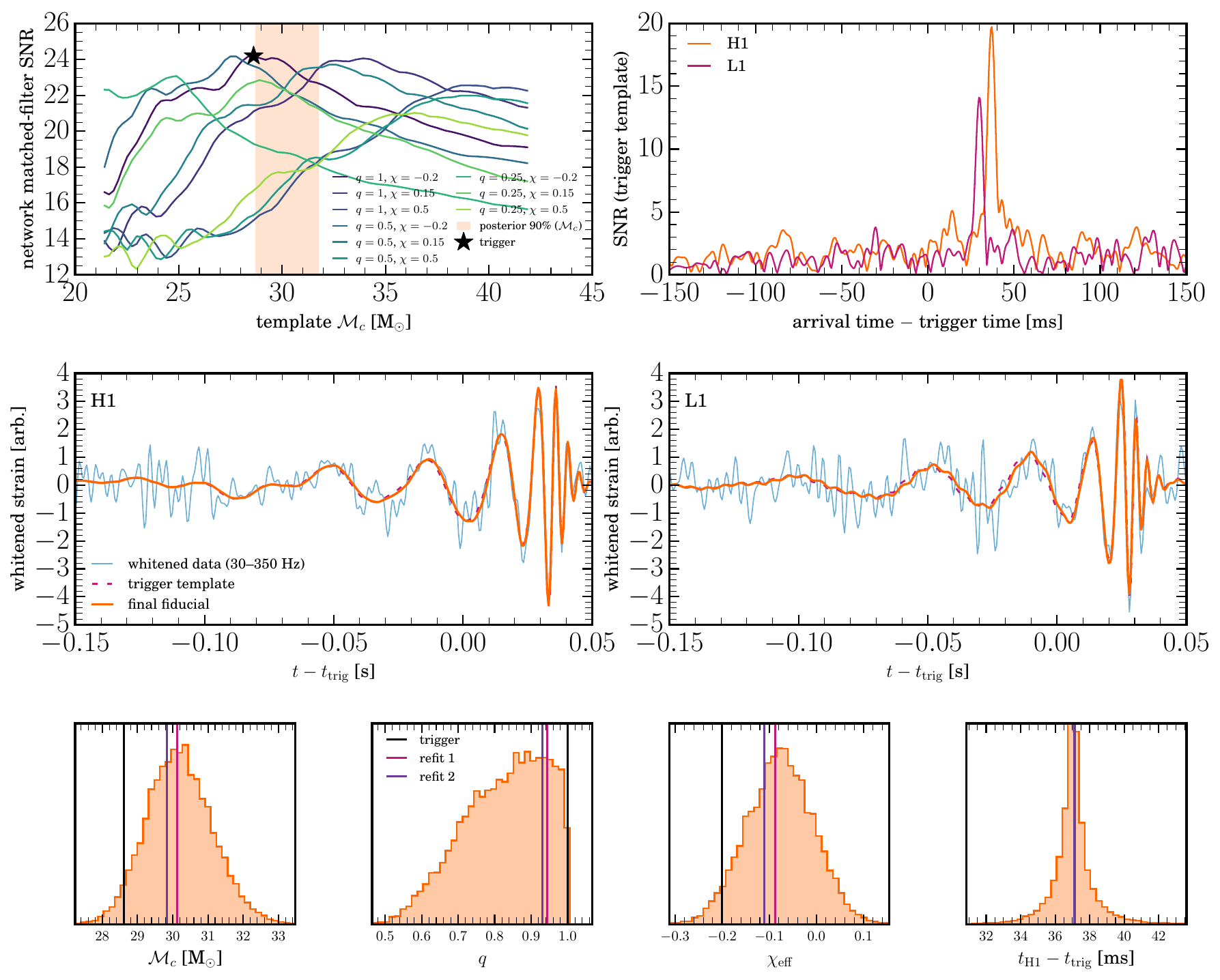}
    \caption{The reference fit for GW150914 with \texttt{IMRPhenomD} at rung 12. \emph{Top left:} network matched-filter signal-to-noise ratio across the template bank, for each mass ratio and spin, with the loudest template and the $90\%$ posterior range of the chirp mass. \emph{Top right:} signal-to-noise ratio time series of the loudest template in each detector. \emph{Middle:} whitened strain ($30$--$350$\,Hz) with the loudest template and the final reference waveform, each with the amplitude and phase that best fit each detector. \emph{Bottom:} parameters of the loudest template and of the refits after each stage, against the final posterior.}
    \label{fig:search}
\end{figure*}

\noindent In every analysis, both in the single-event ladders and in the catalogue, we use the LVK's own prior for the event, as summarised in Table~\ref{tab:priors}, with two small departures in form: the distance prior is always proportional to $d_L^2$ over the LVK's range, where the O4 analyses take it uniform in comoving volume and source-frame time, and the LVK's constraints on the component masses ($1 \leq m_2 \leq m_1 \leq 1000\,M_\odot$) are not applied. Both are accounted for by reweighting whenever we compare with the LVK posteriors (Appendix~\ref{app:catalogue}). The only departure in range is a fallback for six catalogue events (GW170608, GW190707\_093326, GW190720\_000836, GW190725\_174728, GW190728\_064510 and GW190924\_021846), whose LVK release does not specify a chirp-mass prior. For these, we set the range from our reference fit, taking every template within a network signal-to-noise ratio of $2$ of the loudest one, with chirp masses between $\mathcal{M}_\mathrm{lo}$ and $\mathcal{M}_\mathrm{hi}$, and using a prior uniform on
\begin{equation}
    \begin{gathered}
    \big[\mathcal{M}_\mathrm{lo}\,e^{-\delta_\mathrm{lo}},\ \mathcal{M}_\mathrm{hi}\,e^{\delta_\mathrm{hi}}\big]\,, \\
    \delta_\mathrm{lo} = \min(0.1 + 0.015\,\mathcal{M}_\mathrm{lo}, 1)\,, \\
    \delta_\mathrm{hi} = \min(0.2 + 0.03\,\mathcal{M}_\mathrm{hi}, 1.5)\,,
    \end{gathered}
\end{equation}
with $\mathcal{M}$ in solar masses. Fig.~\ref{fig:prior_check} confirms that the prior as seen by the sampler matches the intended prior in the physical parameters. The sampler works in essentially the coordinates of \texttt{cogwheel}~\cite{Roulet:2022kot}, with the Jacobians included: $\ln q$; for aligned spins, $\chi_\mathrm{eff}$ and the position along the line of constant $\chi_\mathrm{eff}$ within the prior; $\hat{d} = d_L / (\mathcal{M}_c^{5/6} R)$, with $R$ the response of the network, such that $\hat{d}$ is close to inversely proportional to the signal-to-noise ratio; the sky as a zenith and azimuth about the line joining two of the detectors (H1 and L1 for most events), such that the time delay between them depends on the zenith alone; and a linear-free arrival time. For the last, the difference between the phase of the $(2,2)$ mode at intrinsic parameters $\theta$ and that of the reference waveform, $\Psi_0(f)$, is fit by a straight line,
\begin{equation}
    \Psi(f; \theta) - \Psi_0(f) \simeq a(\theta) + 2\pi f\,\Delta t(\theta)\,,
\end{equation}
by least squares over the relative-binning bins, each weighted by its share of the signal-to-noise ratio squared of the reference waveform. We then sample $\tau = t - \Delta t(\theta)$ in place of the arrival time $t$ in the reference detector. At fixed $\tau$, a change of the masses and spins therefore no longer shifts the waveform in time, and since $\Delta t$ depends only on $\theta$, the map has a unit Jacobian. For the precessing models, $\Delta t$ is computed from \texttt{IMRPhenomD} at the aligned components of the spins, which carries the linear part of the phase at a fraction of the cost.

The reference fit uses an \texttt{IMRPhenomD} template bank, with a spacing of $0.01$ in $\ln\mathcal{M}_c$, $q \in \{1, 0.5, 0.25\}$ and equal aligned spins $\chi \in \{-0.2, 0.15, 0.5\}$, over the chirp-mass range of each event, giving, e.g., $612$ templates for GW150914. For each template and detector, the matched-filter signal-to-noise ratio time series is computed with a single inverse FFT, maximising over phase by taking the modulus. The network signal-to-noise ratio is formed by adding each detector's maximum within $0.15$\,s of the trigger time. For the six events whose chirp-mass range is set by the reference fit, we instead require the arrival times to be consistent with a single signal, adding to the reference detector's $\rho^2(t)$ the maximum of each other detector's $\rho^2$ within the light-travel time between them (plus $5$\,ms), since noise peaks at inconsistent times would otherwise widen the range. Fig.~\ref{fig:search} shows the result for GW150914. The loudest template defines the first reference waveform for relative binning and the arrival times, and the set of templates within a network signal-to-noise ratio of $2$ of it defines the chirp-mass range above, where it is needed. Between sampling stages, the reference waveform is refit by computing the exact likelihood, using all frequencies in double precision, at the $64$ live points with the highest posterior density ($8$ in the precessing stages), and taking the best one, which already lies in the bulk of the posterior after the first refit, as shown in the bottom row of Fig.~\ref{fig:search}. Neither the initial fit nor the refits enter the posterior or the evidence directly: they only set the reference waveform for relative binning, whose accuracy is checked by reweighting to the exact likelihood after every run, and, for the six catalogue events above, the chirp-mass range. For BNS signals, the bank uses a spacing of $10^{-4}$ in $\ln\mathcal{M}_c$, a single mass ratio of $0.9$ and zero spin. In the fastest \texttt{IMRPhenomD} and BNS pipelines, the template-bank fit runs in single precision, with the maxima accumulated in double precision, giving bit-identical posteriors.
\section{Analytic calibration marginalisation}\label{app:calibration}

\begin{figure*}[t]
    \centering
    \includegraphics[width=\textwidth]{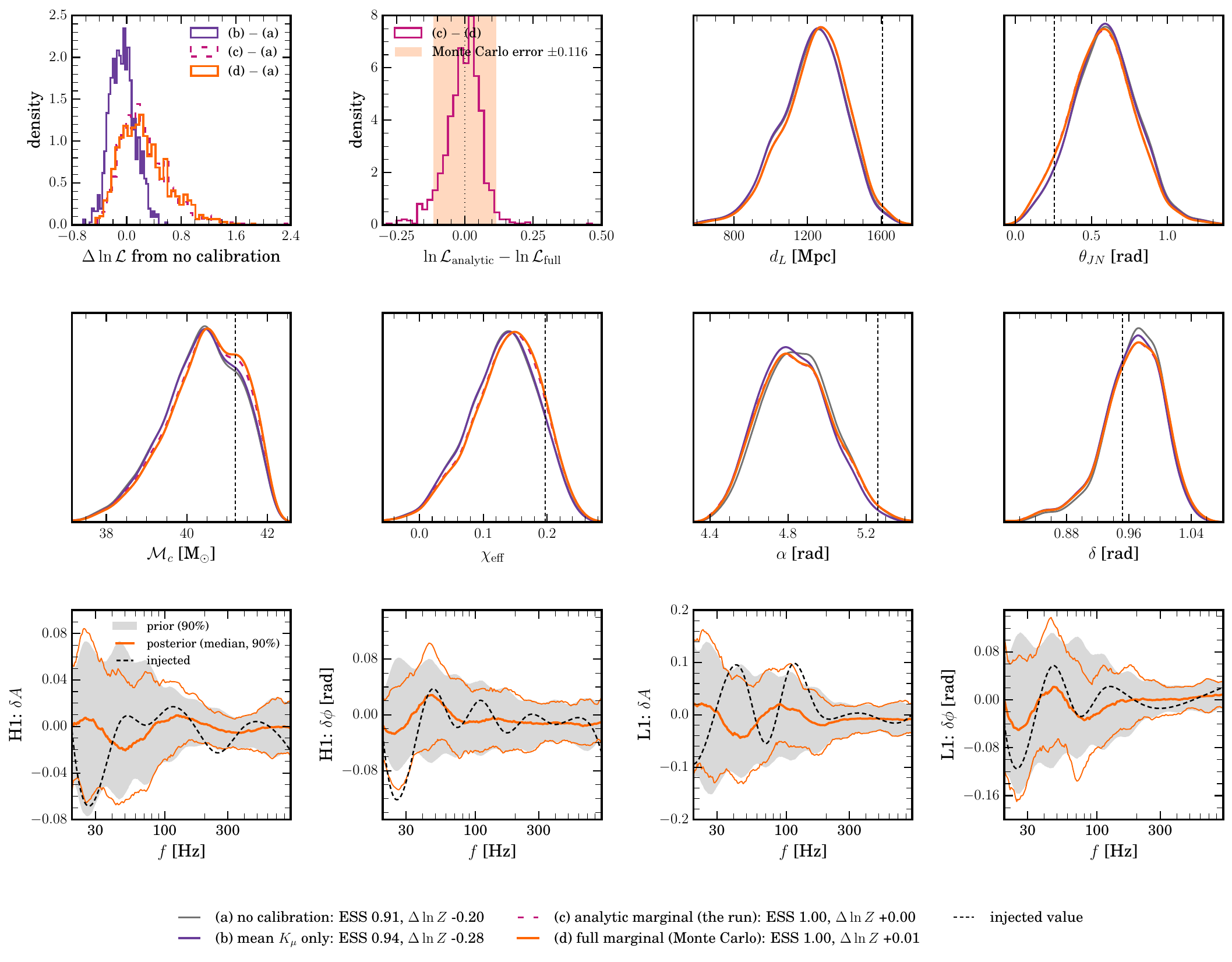}
    \caption{The effect of the calibration treatment for one \texttt{IMRPhenomXPHM-SpinTaylor} injection in design noise (optimal network signal-to-noise ratio $26.6$), with a calibration error drawn from the prior and analysed at rung 12, comparing four likelihoods evaluated at $1000$ posterior draws: (a) no calibration model, (b) the prior median correction only, (c) the analytic marginal used in our runs, and (d) the full calibration integral, computed by Monte Carlo over $500$ draws from the prior. \emph{Top left:} change in $\ln\mathcal{L}$ relative to (a), and the difference between (c) and (d), with the Monte Carlo error of (d). \emph{Top right and middle:} posteriors reweighted to each likelihood, with the injected values (dashed). \emph{Bottom:} calibration posterior per detector, against the prior and the injected curves. The legend gives the effective sample size and the change in $\ln Z$ of each reweighting.}
    \label{fig:calib}
\end{figure*}

\noindent We use the standard cubic-spline calibration model~\cite{Farr:2014calib,Vitale:2011wu}, in which the template in each detector is multiplied by
\begin{equation}
    K(f) = \big[1 + \delta A(f)\big]\,\frac{2 + i\,\delta\phi(f)}{2 - i\,\delta\phi(f)}\,,
    \label{eq:cal_model}
\end{equation}
with $\delta A(f) = \sum_k S_k(f)\,x^A_k$ and $\delta\phi(f) = \sum_k S_k(f)\,x^\phi_k$. Here, $S_k(f)$ is the cubic spline in $\log_{10} f$ written as a linear basis over $n = 10$ nodes, and the node values have independent Gaussian priors, $x_k \sim \mathcal{N}(\mu_k, \sigma_k^2)$, taken from the LVK release for each event~\cite{Sun:2020wke}. In the standard approach, the $2n$ node values per detector are sampled alongside the source parameters. Analytic treatments of this uncertainty have been developed before, by modelling the calibration error as a Gaussian process~\cite{Essick:2022vzl}, and, in the time domain, for ringdown analyses~\cite{Dzingeleski:2026emj}. Here, we need a form that applies to the full frequency-domain likelihood, including the marginalisation over the phase.

We instead marginalise over them in two steps. Firstly, the prior median $K_\mu \equiv K(x = \mu)$ is absorbed exactly by rescaling the data and the noise spectrum, $d \to d / K_\mu$ and $S_n \to S_n / |K_\mu|^2$. Secondly, the fluctuations $\epsilon = x - \mu$ enter the template at first order as $h K_\mu [1 + \sum_k S_k(\epsilon^A_k + i\,\epsilon^\phi_k)]$, such that the inner products become linear and quadratic in $\epsilon$. Defining the spline-weighted sums over the frequency bins,
\begin{equation}
    \begin{aligned}
    Y_k &= \sum_f S_k(f)\,z_f\,, \qquad G_k = \sum_f S_k(f)\,g_f\,, \\
    G_{kl} &= \sum_f S_k(f)\,S_l(f)\,g_f\,,
    \end{aligned}
\end{equation}
where $z_f$ and $g_f$ are the per-bin contributions to $\langle h | d \rangle$ and $\langle h | h \rangle$, we have $\langle h | d \rangle(\epsilon) = z_0 + \sum_k (\epsilon^A_k - i\,\epsilon^\phi_k)\,Y_k$, and similarly for $\langle h | h \rangle(\epsilon)$. Expanding the phase-marginalised log-likelihood, $\ln I_0(|z|) - \tfrac{1}{2}G$, to second order in $\epsilon$ gives $\ln\mathcal{L}(\epsilon) \simeq L_0 + \vec{g}\cdot\epsilon - \tfrac{1}{2}\epsilon^\mathsf{T} F \epsilon$, where the gradient $\vec{g}$ and curvature $F$ follow from $Y_k$, $G_k$, $G_{kl}$ and the Bessel-function ratio $I_1(|z_0|)/I_0(|z_0|)$. The Gaussian integral over the prior, with covariance $\Sigma = \mathrm{diag}(\sigma^2)$, can then be carried out in closed form,
\begin{equation}
    \begin{aligned}
    \ln\mathcal{L}_\mathrm{cal} = L_0 &+ \tfrac{1}{2}\,\vec{g}^{\,\mathsf{T}} \big(F + \Sigma^{-1}\big)^{-1} \vec{g} \\
    &- \tfrac{1}{2} \ln\det\big(1 + \Sigma F\big)\,.
    \end{aligned}
    \label{eq:cal_marginal}
\end{equation}
For two detectors, this is a $40 \times 40$ linear problem per likelihood call. Its structure, with one block per detector plus a rank-two coupling from the phase marginalisation, reduces it to a small Cholesky factorisation per block via the Woodbury identity, such that its cost is negligible compared to the waveform. For \texttt{IMRPhenomXPHM}, where the phase is marginalised numerically on a grid, there is no Bessel function, and the likelihood at each phase is exactly quadratic in $\epsilon$, such that Eq.~\eqref{eq:cal_marginal} is applied at each grid point before the phase marginalisation (see Appendix~\ref{app:phase}).

The only approximation is the first-order expansion of the template in $\epsilon$. Against a Monte Carlo marginalisation over $2 \times 10^4$ draws from the same calibration model, Eq.~\eqref{eq:cal_marginal} agrees to $0.004 \pm 0.015$, $0.002 \pm 0.003$ and $0.003 \pm 0.014$ in $\ln\mathcal{L}$ for \texttt{IMRPhenomD}, \texttt{IMRPhenomD\_NRTidalv2} and \texttt{IMRPhenomXPHM}, respectively, while the size of the correction itself is up to $\sim 0.3$. Finally, at fixed source parameters, the node posterior is Gaussian, $\mathcal{N}\big((F + \Sigma^{-1})^{-1}\vec{g},\,(F + \Sigma^{-1})^{-1}\big)$, such that the calibration posterior can be reconstructed from the posterior samples after the run.

Fig.~\ref{fig:calib} shows what this marginalisation does in practice, for an \texttt{IMRPhenomXPHM-SpinTaylor} injection with a network signal-to-noise ratio of $27$. Including the calibration model raises the log-likelihood by $0.26 \pm 0.36$, but the posterior hardly moves: compared with ignoring calibration entirely, the posterior means shift by at most $0.12$ standard deviations, and the widths change by at most $11\%$. Reweighting to no calibration, or to the prior median alone, changes $\ln Z$ by only $-0.20$ and $-0.28$, with effective sample sizes above $90\%$. The analytic marginal agrees with the full Monte Carlo integral to $-0.005 \pm 0.066$ in $\ln\mathcal{L}$, within the Monte Carlo error of the latter, and reweighting between the two has an effective sample size of $99.6\%$. The calibration posterior itself stays close to the prior, as expected at this signal-to-noise ratio.
\section{Phase marginalisation}\label{app:phase}

\begin{figure*}[t]
    \centering
    \includegraphics[width=\textwidth]{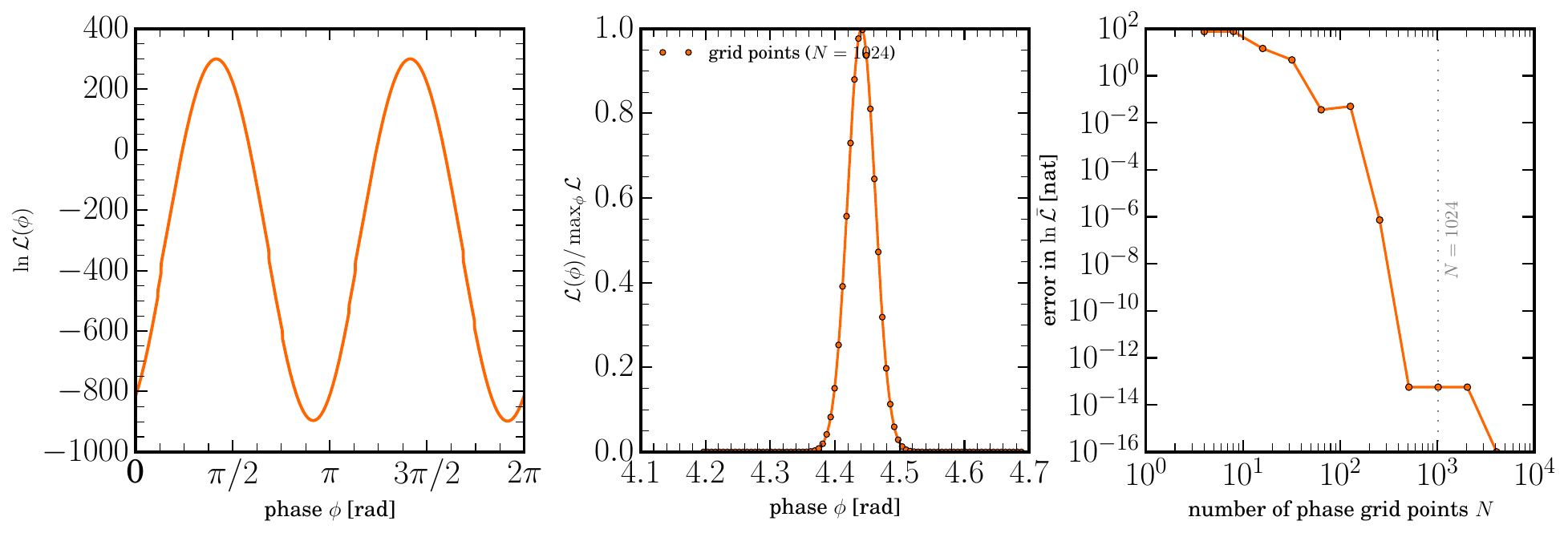}
    \caption{\emph{Left:} $\ln\mathcal{L}(\phi)$ for \texttt{IMRPhenomXPHM} at the highest-likelihood sample of the rung-12 posterior of GW150914, with the calibration marginalised. \emph{Centre:} $\mathcal{L}(\phi)$ around one of its two peaks, with the grid points used in our runs. \emph{Right:} error in the phase-marginalised log-likelihood against the number of grid points, for the same sample, measured against a grid of $65{,}536$ points, which reaches the floating-point floor by $N = 512$. The pipeline uses $N = 1024$ (dotted).}
    \label{fig:phase}
\end{figure*}

\noindent For waveforms with only the dominant $(2,2)$ mode, the reference phase enters as an overall factor $e^{i\phi}$, and the marginalisation over a uniform prior is analytic, $\ln\mathcal{L}_\phi = \ln I_0(|z|) - \tfrac{1}{2}G$, with $z = \sum \langle h | d \rangle$ and $G = \sum \langle h | h \rangle$ summed over detectors. With higher modes, this is no longer the case. Instead, we group the modes of \texttt{IMRPhenomXPHM} by the power $m'$ of $e^{i\phi}$ with which they enter the template, $h(\phi) = \sum_{m'} R_{m'}\,e^{im'\phi}$, with $m' = 1, \dots, 4$, such that
\begin{equation}
    \begin{aligned}
    \ln\mathcal{L}(\phi) = \mathrm{Re}&\sum_{m'} z_{m'}\,e^{-im'\phi} \\
    - \tfrac{1}{2}\,\mathrm{Re}&\sum_{m',m''} e^{-im'\phi}\,G_{m'm''}\,e^{im''\phi}\,,
    \end{aligned}
    \label{eq:lnl_phase}
\end{equation}
where $z_{m'} = \langle R_{m'} | d \rangle$ and $G_{m'm''} = \langle R_{m'} | R_{m''} \rangle$, with the complex inner product. For \texttt{IMRPhenomXPHM}, the expensive part, the sums over frequency, therefore reduces to four complex numbers and a $4 \times 4$ matrix per detector, and is done once per likelihood call. The same holds for any model in which the reference phase acts as a rotation about the orbital angular momentum, with one group per value of $m$, e.g. up to nine for a model with all modes up to $\ell = 4$, such as \texttt{NRSur7dq4}~\cite{Varma:2019csw}. After that, each value of the phase costs only a few tens of multiplications. We then evaluate Eq.~\eqref{eq:lnl_phase} on a uniform grid of $N = 1024$ phases, add the calibration term of Appendix~\ref{app:calibration} at each grid point, and average $\mathcal{L}$ over the grid.

This grid is far more accurate than its size might suggest. For a smooth periodic function, the average over an evenly spaced grid integrates every Fourier component exactly, except those with a frequency that is a multiple of $N$. Since the $m' = 2$ group dominates, $\ln\mathcal{L}(\phi) \approx \mathrm{const} + |z_2|\cos(2\phi - \arg z_2)$, and the Fourier coefficients of $\mathcal{L}$ are modified Bessel functions $I_k(|z_2|)$. The relative error of the grid average is then approximately
\begin{equation}
    2\,\frac{I_{N/2}(|z_2|)}{I_0(|z_2|)} \approx 2\exp\!\left[-\frac{(N/2)^2}{2|z_2|}\right],
\end{equation}
which falls exponentially with $N$, as shown in the right-hand panel of Fig.~\ref{fig:phase}. Since $|z_2|$ scales as the square of the signal-to-noise ratio, $1024$ points keep the error below $10^{-3}$ in $\ln\mathcal{L}$ up to a signal-to-noise ratio of around $130$. Against \texttt{bilby} with \texttt{LALSimulation} waveforms, the phase-marginalised likelihood agrees to within $0.012$ per draw.
\section{Batch scaling of the likelihood}\label{app:batch}

\begin{figure*}[t]
    \centering
    \includegraphics[width=\textwidth]{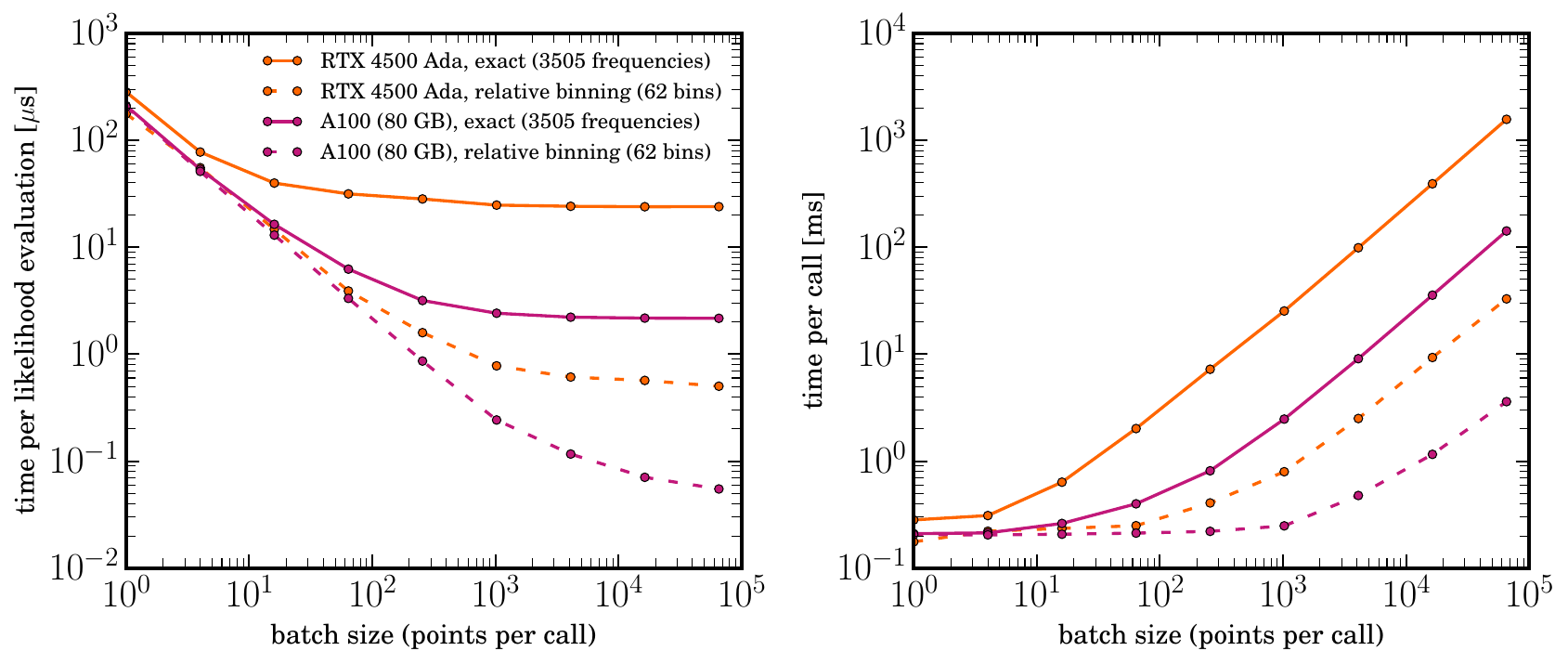}
    \caption{Cost of the \texttt{IMRPhenomD} likelihood for GW150914 in double precision against the number of points evaluated per call, for the exact likelihood ($3505$ frequency bins, solid) and relative binning ($62$ bins, dashed), on an RTX 4500 Ada and, measured with an earlier version of our code, an A100 (80\,GB). \emph{Left:} time per likelihood evaluation. \emph{Right:} time per call.}
    \label{fig:batch}
\end{figure*}

\noindent Fig.~\ref{fig:batch} shows how the cost of a likelihood call depends on the number of points that are evaluated together, for the \texttt{IMRPhenomD} likelihood of GW150914 in double precision, as at the start of the ladder. At a batch size of one, every configuration takes around $0.2$--$0.3$\,ms per call, independent of the likelihood and of the GPU. In this regime, the cost is set by launching the computation, rather than by the arithmetic, and relative binning gains only a factor of $1.4$ over the exact likelihood on the RTX 4500 Ada. Only once the batch contains thousands of points does each configuration reach its throughput limit. There, relative binning is around $50$ times cheaper per evaluation than the exact likelihood on the RTX 4500 Ada, and the A100 is around $10$ times faster than the RTX 4500 Ada for both, reflecting its much higher double-precision throughput. This illustrates two of the principles of the main text. The benefit of an optimisation can depend entirely on the shape of the workload, and a sampler that evaluates the likelihood one point at a time cannot exploit a faster likelihood at all.
\section{GPU and CPU implementations}\label{app:kernels}

\begin{table}[t]
    \centering
    \begin{tabular}{@{}lccc@{}}
        \toprule
        Device & \texttt{D} & \texttt{D\_NRTv2} & \texttt{XPHM-ST} \\
        \midrule
        RTX PRO 6000 Blackwell Max-Q & $0.17$\,s & $0.79$\,s & $11$\,s \\
        RTX 5080 & $0.17$\,s & $0.75$\,s & $17$\,s \\
        RTX 4500 Ada & $0.20$\,s & $1.2$\,s & $22$\,s \\
        H100 & $0.16$\,s & $0.99$\,s & $6.9$\,s \\
        CPU (i9-14900K, 8 threads) & $2.7$\,s & $18$\,s & $7.4$\,min \\
        \bottomrule
    \end{tabular}
    \caption{Run time at the top of the ladder (rung 12) on each device that we tested, from strain to posterior, excluding data loading and compilation: \texttt{IMRPhenomD} and \texttt{IMRPhenomXPHM} with \texttt{SpinTaylor} angles on GW150914, and \texttt{IMRPhenomD\_NRTidalv2} on GW170817. On the RTX 4500 Ada, the H100 and the CPU, the median over three seeds; elsewhere, a single run.}
    \label{tab:hardware}
\end{table}

\noindent A recurring lesson of this work is that the same mathematical problem, the same likelihood with the same sampler, can call for very different code depending on the model and the hardware. In this appendix, we summarise the implementations behind the results of the main text, and why they differ.

\emph{Whole-stage kernels.} For the (2,2)-only models, \texttt{IMRPhenomD} and \texttt{IMRPhenomD\_NRTidalv2}, the waveform, the relative-binning likelihood, the phase and calibration marginalisations, the prior and the differential evolution moves are all written by hand in CUDA, and an entire sampling stage runs as a single CUDA graph, with no return to the host. This removes the overhead of launching each step of the sampler from Python, which dominates once the likelihood itself costs microseconds.

\emph{Staged and ensemble kernels.} Within a whole-stage kernel, there is still a choice of how the work is laid out on the GPU. In the first version, each thread followed one walker through its entire chain of moves, which required more registers and memory than a multiprocessor provides, such that data spilled to slower memory. The staged form instead keeps a group of walkers resident on one multiprocessor and splits each likelihood into stages: a few warps compute the per-walker set-up of the waveform, then one warp per candidate evaluates the waveform and the likelihood contributions across the frequency bins, and finally a few warps solve the small calibration systems and update the walkers. For \texttt{IMRPhenomD}, this alone made each sampling stage $6$ times faster on an A100, but only $2.5$ times for the BNS model, whose larger number of bins and more expensive waveform shift the balance between the stages. An ensemble form reverses the loop order, such that every walker makes one move per sweep and a lane of the GPU corresponds to a walker, as in the batched \texttt{JAX} sampler. Which of these is fastest depends on the number of walkers, the cost of a single likelihood and the device. Importantly, each walker draws its random numbers from its own counter-based stream~\cite{Salmon:2011parallel}, such that its chain is identical in every layout, which makes the different kernels directly comparable, draw for draw.

\emph{Ported waveforms and mixed precision.} For \texttt{IMRPhenomXPHM}, the waveform is ported function by function from the \texttt{JAX} implementation~\cite{Edwards:2023sak,Chan:2026tlx} into CUDA, with a few steps rewritten in forms that give the same values with fewer transcendental functions or less loss of precision, such as the roots of the cubic behind the MSA angles. Since double-precision arithmetic runs at $1/64$ of the single-precision rate on the RTX 4500 Ada, the precision is then chosen step by step: the phases of the modes, which reach thousands of radians at low frequencies and must be found to a small fraction of a radian, stay in double precision, while the amplitudes, the rotations and the twist into the frame of the observer, whose values are of order one, run in single precision.

\emph{Hand-written solvers.} The \texttt{SpinTaylor} variant of \texttt{IMRPhenomXPHM} evolves the spins by integrating ordinary differential equations with an adaptive step size, whose number of steps depends on the source parameters. This kind of data-dependent control flow suits a GPU poorly, since neighbouring threads should follow the same path~\cite{Berry:2026dzf}, and these kernels are therefore split into stages: the set-up of each source, the adaptive solve, the tables of the precession angles, the modes at the bin edges, and the likelihood sums, with the solve and the waveform in double precision and the sums in single precision. Compared with the \texttt{JAX} implementation of the same model, this makes a full analysis of GW250114 $64$ times faster on the RTX 4500 Ada. The sampler is then fused with these kernels, such that each sampling stage again runs entirely on the device, mixing slice and independence moves.

\emph{CPU.} Finally, the CPU results use a \texttt{C++} port of the same \texttt{IMRPhenomD} kernel, with the same model, constants and random streams. Here, the layout is dictated by the vector units of the CPU instead: the per-walker set-up and the calibration solves run in double precision, while the loops over frequency bins run in single precision across eight vector lanes, and the walkers of each iteration are distributed over the CPU cores. Since the random streams are shared with the GPU kernels, the results do not depend on the number of threads, and can be compared directly with the GPU runs.

Table~\ref{tab:hardware} collects the final pipelines on every device that we tested. For the aligned-spin models, the three workstation and consumer cards and the H100 are all within a factor of two of each other, since the work of the final rung is almost entirely in single precision. For \texttt{IMRPhenomXPHM}, whose waveform and spin evolution remain partly in double precision, the H100, with its much higher double-precision throughput, is fastest at $6.9$\,s, and the other cards, which share the same reduced double-precision rate, follow their size, from $11$\,s on the RTX PRO 6000 to $22$\,s on the RTX 4500 Ada. Even on a desktop CPU, a full analysis takes seconds for \texttt{IMRPhenomD} and minutes for \texttt{IMRPhenomXPHM}.

The common thread is that each implementation is shaped by what limits it on a given device, whether that is register pressure, memory traffic, double-precision throughput, control flow or vector width, rather than by the mathematics, which is the same in every case. Equally, this specialisation comes at a cost in flexibility, as discussed in the code availability statement of the main text.
\section{Injection tests}\label{app:pp}

\begin{figure*}[t]
    \centering
    \includegraphics[width=\textwidth]{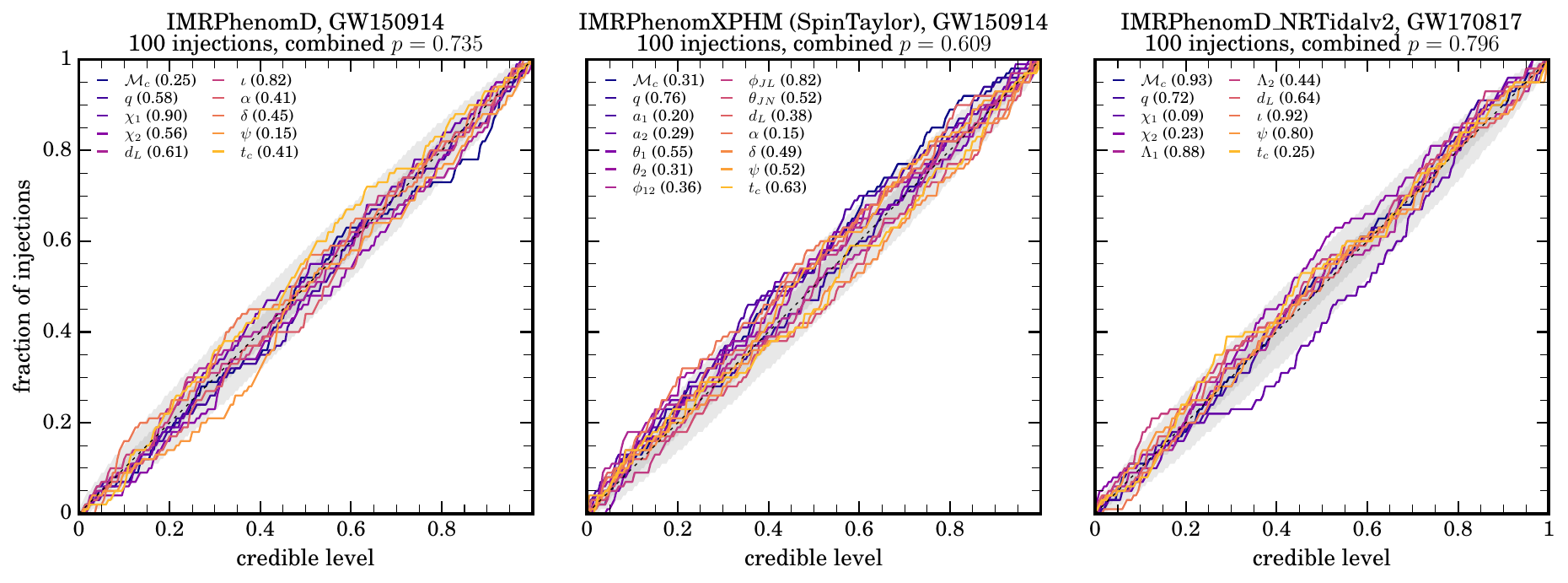}
    \caption{P--P plots for the final pipelines (rung 12) of \texttt{IMRPhenomD} on GW150914 (\emph{left}), \texttt{IMRPhenomXPHM-SpinTaylor} on GW150914 (\emph{centre}) and \texttt{IMRPhenomD\_NRTidalv2} on GW170817 (\emph{right}), each for $100$ injections analysed on the RTX 4500 Ada, except for \texttt{IMRPhenomXPHM-SpinTaylor}, which was analysed on an A100. Each line shows the fraction of injections whose true value lies below a given credible level for one parameter, with its Kolmogorov--Smirnov $p$-value in the legend. The grey bands show the $50\%$ and $90\%$ ranges expected for $100$ uniformly distributed levels, and each panel gives the Fisher-combined $p$-value over all parameters.}
    \label{fig:pp}
\end{figure*}

\noindent We test the calibration of the final pipelines with $100$ simulated signals per waveform model, drawn from the prior of the corresponding event analysis and injected into Gaussian noise coloured by the Advanced LIGO~\cite{aLIGO:T1800044} and Advanced Virgo~\cite{KAGRA:2013rdx} design sensitivity curves, keeping only draws with a network search signal-to-noise ratio of at least $12$. In each detector, the signal is multiplied by a calibration error drawn from the calibration prior of the event, i.e., the same spline model and prior over which the likelihood marginalises, such that the injections are draws from the prior that the analysis assumes. Apart from the data, each injection is analysed exactly as the event. The resulting P--P plots~\cite{cook2006validation,Talts:2018zdk} are shown in Fig.~\ref{fig:pp}, with Fisher-combined $p$-values of $0.74$, $0.61$ and $0.80$ for \texttt{IMRPhenomD}, \texttt{IMRPhenomXPHM-SpinTaylor} and \texttt{IMRPhenomD\_NRTidalv2}, and per-parameter Kolmogorov--Smirnov $p$-values between $0.09$ and $0.93$. Across all parameters of the three tests, the fraction of injections within the $50\%$ and $90\%$ credible intervals lies between $0.42$ and $0.56$, and between $0.84$ and $0.95$, respectively, i.e., within around $2\sigma$ of the expected values for $100$ injections.
\section{Catalogue results}\label{app:catalogue}

\begin{figure*}[t]
    \centering
    \includegraphics[width=\textwidth]{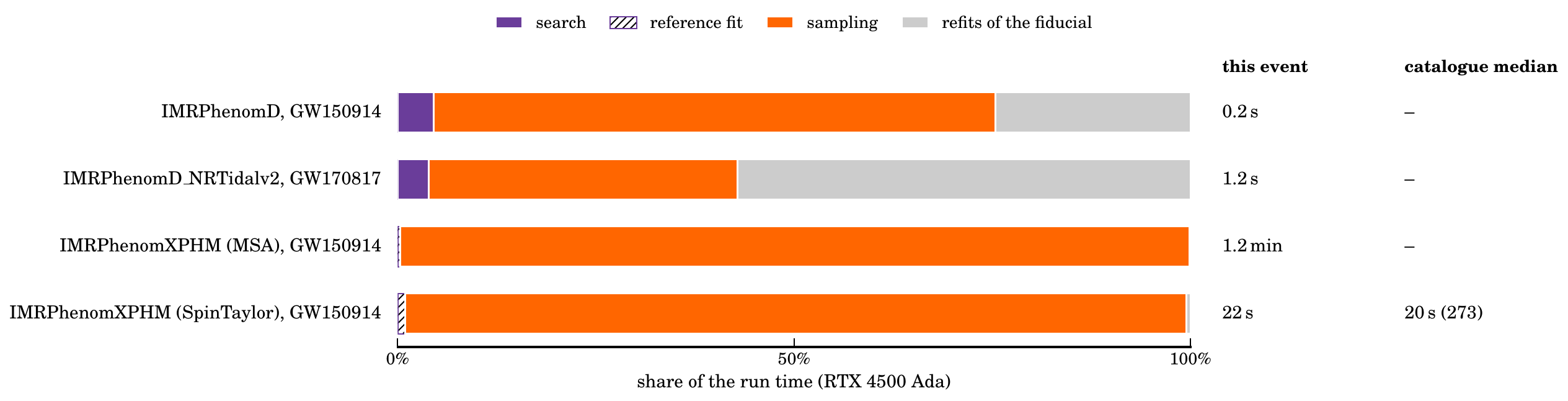}
    \caption{Where the run time goes at the top of the ladder (rung 12) on the RTX 4500 Ada, for each waveform model on its ladder event: the template-bank fit (labelled ``search''), the aligned-spin analysis that provides the first reference waveform of the precessing models (``reference fit''), the sampling, and the refits of the reference waveform between stages, each the median over seeds. The columns on the right give the total run time of the event and the median per event over the catalogue, with the number of events in brackets.}
    \label{fig:timing}
\end{figure*}

\noindent Fig.~\ref{fig:timing} shows where the run time goes at the top of the ladder. For the aligned-spin models, the sampling is now so fast that the template-bank fit and the refits of the reference waveform take a large share of each run, more than half for the BNS analysis, whereas for the precessing models almost all of the time is spent sampling, with the template-bank fit, the aligned-spin reference analysis and the refits together taking around $2\%$.

Throughout, we compare with the LVK posteriors after reweighting them to our prior~\cite{Thrane:2018qnx,Payne:2019wmy}, and with our own posteriors after reweighting them to the exact likelihood. While the ranges of the two priors are the same (except for the chirp mass of the six events of Appendix~\ref{app:setup}), their forms still differ for many events: for $190$ of the $273$ events, the LVK prior on the distance is uniform in comoving volume and source-frame time, where ours is proportional to $d_L^2$, and for $17$ events, the LVK's constraints on the component masses, which we do not apply, cut into the prior. The largest Jensen--Shannon divergence is taken over eight headline parameters: the chirp mass, the mass ratio, the effective and precession spins, the luminosity distance, the inclination and the sky position. The posterior samples, evidences and comparisons with the LVK release for every event, from every seed, are available on Hugging Face (see the data availability statement).

\section*{Author contributions}
\noindent JA conceived and led the project, developed the initial optimised pipelines and the ladder, carried out the catalogue analyses, and wrote the paper. IF developed the staged, ensemble and \texttt{SpinTaylor} CUDA kernels and the fused nested sampler, and contributed the development principles. TW carried out the H100 runs. RC, HN, TCKN, TW and ICFW developed the \texttt{ripple} waveforms and are core contributors to the \texttt{jim} library. CC and MP (Pieroni) developed \texttt{NestDE}. DY, MP (Prathaban) and WH developed the blackjax-enabled GPU-native nested sampling framework. FW contributed to the catalogue analyses in this work. TL was the first to include calibration in GPU-native sampling setups. IF and LB provided crucial expertise in CUDA programming and kernel implementation. NS developed the optimised GPU and CPU pipeline, performed catalogue and injection analyses, and contributed to the paper writing. All authors contributed to the interpretation of the results and commented on the manuscript.
\clearpage

\end{document}